\documentclass[10pt]{article}
\usepackage[letterpaper,textwidth=6.75in,textheight=9in,centering]{geometry}
\usepackage[T1]{fontenc}
\usepackage{lmodern}
\usepackage{amsmath,amssymb,amsthm}
\usepackage{array}
\usepackage{booktabs}
\usepackage{microtype}
\usepackage{url}
\usepackage{xcolor}
\usepackage{pgfplots}
\pgfplotsset{compat=1.18}
\pgfplotstableread{figure_cycle.dat}\cycletable
\pgfplotstableread{figure_ranking.dat}\rankingtable
\usepgfplotslibrary{fillbetween,groupplots}
\usetikzlibrary{calc}
\usepackage{algorithm}
\usepackage{algpseudocode}
\usepackage{placeins}
\definecolor{linknavy}{HTML}{27509B}
\usepackage[colorlinks,allcolors=linknavy,pdfauthor={Ilia Gradina},
  pdftitle={Fold Design for Cross-Fitting on Networks and Panels}]{hyperref}
\usepackage[style=authoryear,sortcites,backend=biber,maxbibnames=10,maxcitenames=2,uniquelist=false,uniquename=false,dashed=false]{biblatex}
\definecolor{stripesblue}{HTML}{2A78D6}
\definecolor{parityorange}{HTML}{EB6834}
\definecolor{contigaqua}{HTML}{1BAF7A}
\definecolor{ink}{HTML}{0B0B0B}
\definecolor{inksoft}{HTML}{52514E}

\newtheorem{theorem}{Theorem}
\newtheorem{proposition}[theorem]{Proposition}
\newtheorem{corollary}[theorem]{Corollary}
\newtheorem{lemma}{Lemma}
\newtheorem{alemma}{Lemma}[section]
\theoremstyle{definition}
\newtheorem{remark}{Remark}

\DeclareMathOperator{\tr}{tr}
\DeclareMathOperator{\cut}{cut}
\newcommand{\E}{\mathbb{E}}
\newcommand{\one}{\mathbf{1}}
\newcommand{\Fp}{\mathcal{F}}
\newcommand{\mass}[1]{M_{\Fp}(#1)}
\newcommand{\Ct}{\widetilde{C}}

\newcommand{\foldstrip}[2]{%
  \foreach \fsb [count=\i from 0] in {#2} {%
    \ifnum\fsb=1
      \fill[inksoft] ($(#1)+(\i*0.105,0)$) rectangle ++(0.085,0.13);
    \else
      \draw[inksoft, line width=0.3pt] ($(#1)+(\i*0.105,0)$) rectangle ++(0.085,0.13);
    \fi}}

\pdftrailerid{}

\title{Fold Design for Cross-Fitting on Networks and Panels}

\author{Ilia Gradina\thanks{Independent researcher.
    \href{mailto:ilia.gradina@gmail.com}{ilia.gradina@gmail.com}; ORCID
    \href{https://orcid.org/0009-0008-0911-8765}{0009-0008-0911-8765}.}}

\date{\today}

\begin{document}

\maketitle

\begin{abstract}
  Under suitable dependence conditions, cross-fitting keeps double machine learning valid with units
  split as if independent. Which valid split minimises the plug-in variance? With fold-mean nuisances
  and a regressor i.i.d.\ across units the variance functional is exactly affine in one partition
  statistic, the same-fold mass of the contracted outcome-noise covariance, with a positive slope for every fold count;
  for a linear smoother with a split-free kernel this holds to first order with a kernel-reweighted
  covariance. The fold design minimising this functional is a balanced maximum cut on any graph, not
  a neighbour-keeping minimum cut. On cycles under delayed network interference we prove an exact
  threshold law, find the optimal patterns through minimum-mean cycles of a de Bruijn graph, and
  compute the optimum by a dynamic program polynomial in the cycle length at fixed bandwidth. An
  exact identity bounds the fold-mean design effect by $O(1/g)$ for $g$ independent clusters of
  comparable size. Empirically, for a cross-fitted ridge-polynomial estimator on all 462 balanced splits of a 12-unit
  cycle, repeated in two clusters (1000 panels), the smoother-aware plug-in variance orders the Monte Carlo MSE with
  weighted rank correlation 0.87 to 0.98; its split lowers the error against the expected random
  split by 4 to 43\%, predicted within five percentage points, and nominal 95\% intervals, of
  near-nominal or conservative coverage, are up to 19\% shorter at an estimated noise covariance.
  Without cross-fitting, the ridge error is lower still.
  Neighbour-keeping splits raise the error by up to 42\%; both effects shrink with more clusters, the
  gain more slowly than under fold means. On six graphs, including a real social network, the
  designed split has a smaller fold-mean plug-in variance than all 20\,000 sampled random splits; on
  that network the smoother-aware split lowers the error by up to 18\%.
\end{abstract}

\section{Introduction}\label{sec:intro}

Double machine learning (DML) fits its nuisance functions on one part of the sample and evaluates
the orthogonal score on another \parencite{chernozhukov2018}. With independent units any balanced split
serves. Under network interference or spatial dependence the split is less innocent: a unit's noise
is shared with its neighbours, and a neighbour in the training fold carries part of that noise into
the nuisance fit that is then evaluated on the unit. Recent work gives conditions under which
cross-fitting stays \emph{valid} under dependence: \textcite{balkus2026} show that a random
split made as if units were independent keeps the empirical-process term negligible under a
dependent-data central limit theorem, and find in simulation that neighbour
exclusion \parencite{emmenegger2025} costs precision for no bias gain; other work drops cross-fitting or
excludes neighbours (\S\ref{sec:related}). These results address \emph{validity} (controlling the
empirical-process and bias terms under a given split, often finding a random split sufficient) rather
than \emph{variance-optimal partition design}: none characterises which valid balanced split
minimises the estimator's variance.

We ask exactly that: \emph{among valid balanced splits of whole units, which one has the smallest
plug-in variance, and how much does the choice matter?} For a linear-smoother nuisance, fixing the split
without the outcome noise preserves conditional centring; validity then follows from a central limit
theorem for the resulting linear form and negligible nuisance bias (Lemma~\ref{lem:valid}), and
Proposition~\ref{prop:inference} bounds that normal approximation at the selected split uniformly over
the rule that selects it. Practice answers by borrowing from
neighbouring problems, in two directions: keep neighbours together in one fold, as spatial
cross-validation does to keep prediction-error estimates honest \parencite{roberts2017}, or randomise
units as if they were independent. We show that, when neighbours' noise is positively correlated,
the first points the wrong way for the variance, that the second is the right default for fold
means when independent clusters are many, and that the split minimising the plug-in variance can be
computed, exactly on cycles and within a certified gap elsewhere, and is measurably better when
clusters are few, for a ridge smoother at strong persistence even at $32$ clusters.

\paragraph{Contributions.}
\begin{enumerate}
  \item \textbf{Fold design is a balanced maximum cut} (\S\ref{sec:reduction}). With fold-mean
    nuisances and a regressor $S = \sigma_{u}^{2}I_{n}\otimes T$ the cross-fit plug-in variance is
    exactly affine in the same-fold mass of the outcome-noise
    covariance, contracted against the regressor's serial covariance, with slope proportional to
    $r^{4}-1 > 0$, $r = K/(K-1)$ (Theorem~\ref{thm:reduction}). For a Gaussian regressor, the exact
    expected conditional variance $\bar V(\Fp)$ (the expectation of the ratio, not the ratio of
    expectations) satisfies the same affine reduction with a positive slope, and shares the exact same
    optimal designs at $T = I_{p}$ (Proposition~\ref{prop:expected}). For any linear smoother with a
    split-free kernel the reduction holds to first order on a kernel-reweighted covariance, with an
    explicit uniform remainder and suboptimality bound when the smoother is contractive
    (Proposition~\ref{prop:firstorder}). Minimising variance is therefore a
    maximum-weight balanced cut (Corollary~\ref{cor:cut}), a max-bisection at $K = 2$ and a
    max-$K$-section in general; keeping neighbours together minimises cut graph edges instead, which
    points the other way when the weight sits on near neighbours.
  \item \textbf{Exact structure on cycles} (\S\ref{sec:cycle}). Under delayed network interference
    the weight is a matrix of delay-weighted two-walks. On a cycle, minimising the mass is the
    ground-state problem of a binary chain, whose solutions are minimum-mean cycles of a de Bruijn
    graph \parencite{teubner1990}. We carry this to the finite ring and to balanced designs: a threshold law
    at one spillover shell (Theorem~\ref{thm:oneshell}), the minimum-cycle-mean bound on the ring and
    when a design attains it (Theorem~\ref{thm:debruijn}), an exact rational margin that settles the canonical two-shell
    case (Corollary~\ref{cor:twoshell}), and the optimum in $O(4^{B}m^{2})$ time at bandwidth $B$
    (Theorem~\ref{thm:dp}). Neither law ever selects contiguous blocks, nor does enumeration for even
    $m \in \{8, 10, 12, 14\}$ at the canonical weights.
  \item \textbf{How much it buys, and when} (\S\ref{sec:ceiling}--\S\ref{sec:empirics}). An exact
    identity bounds the fold-mean design effect by $O(1/g)$ in the number of independent clusters, and a
    bound extends it to clusters of unequal size and covariance (Theorem~\ref{thm:ceiling}). Against
    a cross-fitted ridge-polynomial DML estimator, over all 462 balanced splits of a 12-unit cycle
    observed in two clusters, the smoother-aware functional ranks the Monte Carlo mean squared error
    (MSE) with weighted rank correlation $0.87$ to $0.98$, and the split it selects
    lowers the MSE against the expected random split by $4$ to $43\%$; at $K = 3$ it selects a
    split within $0.4\%$ of the best of all $5775$. Empirically, both transfer
    to a random forest, and to an overfitting graph network only at high persistence. Algorithm~\ref{alg:diagnostic}
    turns this into a diagnostic for when to design folds.
\end{enumerate}
Appendix~\ref{app:proofs} lists where each assumption is used (Table~\ref{tab:assumptions}) and how the
results build on one another (Figure~\ref{fig:dependencies}); the fold-design solver, benchmark
scripts, computer-algebra derivations and Rocq proofs ship in the ancillary archive and in the
open-source repositories listed in Appendix~\ref{app:repro}.

\section{Setup}\label{sec:setup}

\paragraph{Estimator.} There are $n$ units observed over $p$ periods; a row is a unit-period pair
$(i,t)$. A design $\Fp$ partitions the units into $K$ folds of $n/K$ whole units each, and
$f(i)$ is the fold of unit $i$. In the partially linear model $Y = \theta D + h(X) + \varepsilon$ the
nuisances are cross-fitted by a linear smoother $P$ whose prediction for a row uses only rows of
other folds, $P_{(i,t),(j,s)} = 0$ whenever $f(i) = f(j)$, and $\hat\theta = \tilde D^{\top}\tilde
Y/\tilde D^{\top}\tilde D$ with $\tilde D = (I-P)D$, $\tilde Y = (I-P)Y$ \parencite{robinson1988,
chernozhukov2018}. When the smoother reproduces both nuisances, $(I-P)h = 0$ and
$(I-P)\E[D\mid X] = 0$, the error is $\hat\theta - \theta = u^{\top}R\varepsilon/u^{\top}Ru$ with
$u = D - \E[D\mid X]$ and $R = (I-P)^{\top}(I-P)$.

\paragraph{Design functional.} For centred, independent $u$ and $\varepsilon$ with covariances $S$ and
$C$, the object of study is the plug-in variance
\begin{equation}\label{eq:V}
  V(\Fp) \;=\; \frac{\tr(RCRS)}{\tr(RS)^{2}},
\end{equation}
a ratio of expectations; \S\ref{sec:reduction} and Appendix~\ref{app:moments} treat the exact expected conditional variance
$\bar V(\Fp) = \E[u^{\top}RCRu/(u^{\top}Ru)^{2}]$, and \S\ref{sec:empirics} evaluates the actual
finite-sample Monte Carlo MSE $\E[(\hat\theta_{j} - \theta_{j})^{2}]$ of trained learners.
Table~\ref{tab:quantities} summarises how these three quantities relate throughout the paper. The
design enters only through $P$.

\begin{table}[htbp]
  \caption{The three variance and risk quantities analysed in the paper and what each licenses.}
  \label{tab:quantities}
  \centering
  \small
  \begin{tabular}{lp{4.2cm}p{6.8cm}}
    \toprule
    quantity & what is averaged & scope and results in this paper \\
    \midrule
    $V(\Fp) = \tr(RCRS)/\tr(RS)^{2}$ &
      numerator and denominator expectations taken separately at fixed $R$ &
      plug-in design objective (\S\ref{sec:reduction}--\S\ref{sec:ceiling}); exact balanced max-cut
      reduction for fold means (Thm.~\ref{thm:reduction}), first-order max-cut for linear smoothers
      (Prop.~\ref{prop:firstorder}, Lemma~\ref{lem:perturb}), exact cycle laws and $O(1/g)$ ceiling (Thms.~\ref{thm:oneshell}--\ref{thm:ceiling});
      extended to $q$ regressors as $V_{P}$ in \S\ref{sec:empirics} \\
    \addlinespace
    $\bar V(\Fp) = \E\bigl[\frac{u^{\top}RCRu}{(u^{\top}Ru)^{2}}\bigr]$ &
      ratio taken for a realised regressor $u$, then averaged over $u$ &
      exact scalar variance under nuisance reproduction and independent noise; exact reweighted
      same-fold mass reduction for Gaussian $u$ (Prop.~\ref{prop:expected}, \S\ref{sec:reduction} and App.~\ref{app:moments}) \\
    \addlinespace
    $\E\bigl[(\hat\theta_{j} - \theta_{j})^{2}\bigr]$ &
      squared estimation error of the trained cross-fit estimator &
      includes finite-sample nuisance bias, estimation variance and random denominator; measured by
      Monte Carlo for ridge, random forest and graph network (\S\ref{sec:empirics}, Apps.~\ref{app:experiments},~\ref{app:inference}) \\
    \bottomrule
  \end{tabular}
\end{table}

\paragraph{Fold means.} The simplest cross-fit smoother predicts a row by the mean of the other folds'
units in the same period, $P = (rE - (r-1)F)\otimes I_{p}$ with $r = K/(K-1)$, $E = J/n$ the global
averager, $F = (K/n)F_{0}$ the fold averager and $F_{0}$ the $0/1$ same-fold indicator of units. It
reproduces a nuisance exactly when the nuisance is a period effect, a function of $t$ alone, and it is
the setting of the exact results.

\paragraph{Valid designs.} Call a design \emph{valid} when $\hat\theta$ is asymptotically normal and
centred at $\theta$, as for a random split \parencite{balkus2026}, and \emph{$V$-optimal}, or optimal
below, when it minimises $V$ over the set $\Fp_{\mathrm{valid}}$ of valid balanced designs;
\S\ref{sec:empirics} measures what that buys.

\begin{lemma}[Designs selected independently of the outcome noise]\label{lem:valid}
  Let $G$ denote the graph (if random), let $P$ be a function of $(X, G, \Fp)$, let $\varepsilon$ be
  centred with covariance $C$ and independent of the joint collection $(D, X, G)$, and let $\Fp$ be
  independent of $\varepsilon$ given $(D, X, G)$, with $\tilde D^{\top}\tilde D > 0$. Then
  $\hat\theta - \theta = b + e$ with $b = \tilde D^{\top}(I-P)h/\tilde D^{\top}\tilde D$ and
  $e = \tilde D^{\top}(I-P)\varepsilon/\tilde D^{\top}\tilde D$, and given $(D, X, G, \Fp)$, $e$ has mean
  $0$ and variance $\tilde D^{\top}(I-P)C(I-P)^{\top}\tilde D/(\tilde D^{\top}\tilde D)^{2}$, and is
  Gaussian if $\varepsilon$ is.
\end{lemma}

\begin{proof}
  $\tilde Y = \theta\tilde D + (I-P)(h + \varepsilon)$, and $\varepsilon$ is independent of
  $(D, X, G, \Fp)$, which fix $\tilde D$, $P$ and $b$ (Appendix~\ref{app:proofs}).
\end{proof}

Under reproduction $b = 0$ and $e = u^{\top}R\varepsilon/u^{\top}Ru$. The centring allows $\Fp$ to
depend on $(D, X)$; the plug-in $V$ for the variance of $e$ additionally treats $R$ as fixed relative
to $u$, which holds for the graph, moment and independent-pilot designs studied below. With a linear
smoother, a balanced design fixed without the noise is valid whenever its linear form in
$\varepsilon$ obeys a central limit theorem and $b$ is negligible against $e$;
Proposition~\ref{prop:inference} (\S\ref{sec:discussion}) bounds the distance from that limit
uniformly over the designs a rule can select, the limit being exact for Gaussian $\varepsilon$, and
studentising by the design's own variance makes its stabilisation unnecessary. A ridge smoother with fixed regularisation $\lambda$ satisfies Lemma~\ref{lem:valid}; tuning
$\lambda$ by outcome-based cross-validation introduces dependence on $\varepsilon$ unless done on
an independent split or treated as a nonlinear remainder. For fold means and period effects, the
exact results' setting, $b = 0$. For other learners validity is assumed.

\paragraph{Delayed network interference.} The units carry a graph, and $G_{d}$ is the $0/1$ indicator
of pairs at graph distance exactly $d$ ($G_{0} = I$), truncated at $d \le D$. A shell-$d$ neighbour's
shock reaches unit $i$ after $\delta d$ periods ($\delta \in \mathbb{N}$), and shocks are AR(1) in time with persistence
$\varphi \in [0, 1)$:
\begin{equation}\label{eq:C}
  C_{(i,t),(j,s)} = \sigma_{\varepsilon}^{2}\sum_{d,e=0}^{D}\gamma_{d}\gamma_{e}\,
    (G_{d}G_{e})_{ij}\,\varphi^{|t-s-\delta(d-e)|}.
\end{equation}
We write $x = \varphi^{\delta} \in [0, 1)$ for the \emph{delayed persistence} (extending continuously to
$x \in [0, 1]$ in the exact cycle laws of \S\ref{sec:cycle}).

\section{Fold design is a balanced maximum cut}\label{sec:reduction}

For an $n\times n$ weight $\Omega$ and a design $\Fp$, the \emph{same-fold mass} is
$\mass{\Omega} = \sum_{f\in\Fp}\one_{f}^{\top}\Omega\,\one_{f}$, the total weight on pairs of units in
the same fold.

\begin{theorem}[Exact reduction]\label{thm:reduction}
  Under fold means, with a regressor i.i.d. across units, $S = \sigma_{u}^{2}I_{n}\otimes T$ with
  $\sigma_{u}^{2}\tr T > 0$, and any symmetric $C$, let $\Ct_{ij} = \sum_{s,t}T_{st}C_{(i,t),(j,s)}$. Then
  \begin{equation*}
    V(\Fp) = \frac{\tr\Ct - r^{4}\one^{\top}\Ct\one/n + (r^{4}-1)\frac{K}{n}\mass{\Ct}}
      {\sigma_{u}^{2}(\tr T)^{2}(n + r)^{2}},
  \end{equation*}
  affine in $\mass{\Ct}$ with a slope proportional to
  $r^{4}-1 = (2K-1)(2K^{2}-2K+1)/(K-1)^{4} > 0$ for every $K \ge 2$.
\end{theorem}

\begin{proof}[Proof idea]
  The fold-mean residual $I - P_{u}$ removes the global mean, multiplies every between-fold contrast (a
  vector constant on folds and summing to zero) by $r$, and leaves every within-fold contrast unchanged.
  So $A = (I - P_{u})^{2}$, with $R = A\otimes I_{p}$, is $0$, $r^{2}$ and $1$ on these three subspaces,
  whose projections are $E$, $F - E$ and $I - F$, and
  $\tr(RCRS) = \sigma_{u}^{2}\tr(A^{2}\Ct) = \sigma_{u}^{2}\bigl(r^{4}\tr((F-E)\Ct) + \tr((I-F)\Ct)\bigr)$.
  The design decides only how $\Ct$ splits between the last two subspaces, through
  $\tr(F\Ct) = \frac{K}{n}\mass{\Ct}$, and the difference of the two weights is the slope $r^{4} - 1$.
  The denominator, $(\sigma_{u}^{2}\tr A\,\tr T)^{2}$ with $\tr A = n - K + r^{2}(K-1) = n + r$, counts
  eigenvalues and cannot see the design (Appendix~\ref{app:proofs}).
\end{proof}

Every other term is fixed by the data: $\one^{\top}\Ct\one$ does not depend on the design on any
graph, regular or not (Appendix~\ref{app:invariances}). Under~\eqref{eq:C} with a serially independent regressor ($T = I_{p}$),
$\Ct = p\,\sigma_{\varepsilon}^{2}\,Q(x)$ with
\begin{equation}\label{eq:Q}
  Q(x) = \sum_{d,e=0}^{D}\gamma_{d}\gamma_{e}\,x^{|d-e|}\,G_{d}G_{e},
\end{equation}
a matrix of delay-weighted two-walks. A persistent regressor changes only the weights: $x^{\ell}$
becomes $c_{\ell} = \sum_{s,t}T_{st}\varphi^{|t-s-\delta\ell|}/\sum_{s,t}T_{st}\varphi^{|t-s|}$, which
for $T_{st} = \varphi^{|s-t|}$, $\delta = 1$ and long panels is $c_{1} = 2\varphi/(1+\varphi^{2})$ and
$c_{2} = \varphi^{2}(3-\varphi^{2})/(1+\varphi^{2})$.

A general unit covariance, $S = S_{u}\otimes T$ with $S_{u}$ correlated or heteroskedastic across
units, is where the exact reduction to $\mass{\Ct}$ stops, with two clean boundary extensions
(Appendix~\ref{app:invariances}). First, since $A\one = 0$, adding any rank-two perturbation
$\one h^{\top} + h\one^{\top}$ to $S_{u}$ changes neither trace, so any positive semidefinite
$S_{u} = \sigma_{u}^{2}I + \one h^{\top} + h\one^{\top}$ (in particular $\sigma_{u}^{2}I + cJ$) still
gives Theorem~\ref{thm:reduction} verbatim for every $K \ge 2$. Second, for $K = 2$ and any
\emph{diagonal} (heteroskedastic, uncorrelated) $S_{u}$, the denominator remains design-free and
minimising $V$ is still an exact balanced maximum cut, now of the reweighted matrix
$W_{*} = \tfrac{b}{n}(\Ct H S_{u} + S_{u} H \Ct) + \tfrac{b^{2}}{n^{2}}(\tr S_{u})\Ct$ with
$H = I - E$ and $b = r^{2} - 1$. Beyond these cases---correlated $S_{u}$ in general, or
heteroskedastic diagonal $S_{u}$ at $K \ge 3$---the numerator gains $(r^{2}-1)^{2}\tr(FS_{u}F\Ct)$,
quadratic in $F_{0}$, and for correlated $S_{u}$ the denominator also moves with $\mass{S_{u}}$, so
minimising $V$ is no longer a single linear cut in general. The exposure of \S\ref{sec:empirics} is
such a spatially correlated regressor (Appendix~\ref{app:experiments}).

A natural objection to Theorem~\ref{thm:reduction} is that $V(\Fp)$ in~\eqref{eq:V} optimises a
ratio of expectations rather than the exact expected conditional variance
$\bar V(\Fp) = \E[u^{\top}RCRu/(u^{\top}Ru)^{2}]$. For a Gaussian regressor under fold means,
taking the expectation of the ratio preserves the same-fold-mass structure exactly.

\begin{proposition}[Expected ratio under fold means]\label{prop:expected}
  Under fold means, let $u \sim N(0, \sigma_{u}^{2}I_{n}\otimes T)$ with $T \succ 0$ be independent of
  $\varepsilon$, let $C$ be symmetric and $(n-1)p > 2$. Put
  $\Psi(\lambda) = \int_{0}^{\infty}s\det(I + 2s\,A\otimes T)^{-1/2}(1 + 2\lambda s)^{-1}\,ds$, which
  does not depend on $\Fp$, and $\chi(\lambda) = r^{4}\Psi(r^{2}\lambda) - \Psi(\lambda)$. Then
  $\chi > 0$ on $(0, \infty)$ and
  \begin{equation*}
    \sigma_{u}^{2}\,\bar V(\Fp) = \frac{K}{n}\,\mass{\Ct_{\chi}} + \mathrm{const},
  \end{equation*}
  where $\Ct_{\chi}$ is $\Ct$ of Theorem~\ref{thm:reduction} with $T$ replaced by
  $T_{\chi} = T\chi(T) \succ 0$, and the constant does not depend on $\Fp$. At $T = I_{p}$,
  \begin{equation*}
    \sigma_{u}^{2}\,\bar V(\Fp) = \Psi(1)\Bigl(\tr\Ct - \bar r^{4}\one^{\top}\Ct\one/n
      + (\bar r^{4}-1)\tfrac{K}{n}\mass{\Ct}\Bigr),\qquad
    \bar r^{4} = \frac{r^{4}\Psi(r^{2})}{\Psi(1)} \in (r^{2}, r^{4}),
  \end{equation*}
  the numerator of Theorem~\ref{thm:reduction} with $r^{4}$ replaced by $\bar r^{4}$.
\end{proposition}

At $T = I_{p}$ every term except $\mass{\Ct}$ is design-free and the slope is strictly positive, so
the designs minimising $\bar V$ coincide identically with those minimising $V$; every threshold and
cycle law of \S\ref{sec:cycle} holds verbatim for $\bar V$, Theorem~\ref{thm:ceiling} holds with
$\bar r^{4}$ in place of $r^{4}$, and for $C \succeq 0$ every variance ratio $\bar V_{1}/\bar V_{2}$
lies between $1$ and $V_{1}/V_{2}$ (the plug-in slightly overstates a design's gain and never reverses
it). The proof, the persistent-regressor reweighting $T_{\chi}$ and the multi-channel Ingham--Siegel
extension ($q \in \{2, 3\}$) are given in Appendix~\ref{app:moments}.

\begin{proposition}[Any linear smoother, first order and uniform remainder]\label{prop:firstorder}
  Let $S \succeq 0$ with $\tr S > 0$, let $C$ be symmetric with $\tr(CS) > 0$, and define
  $V_{0} = \tr(CS)/\tr(S)^{2}$, $W = (CS+SC)/\tr(CS) - 2S/\tr S$, and the first-order
  approximation $V^{(1)}(P) = V_{0} - \frac{2\tr(CS)}{\tr(S)^{2}}\tr(PW)$.
  \begin{enumerate}
    \item[(i)] Expanding around $P = 0$, $V(P) = V^{(1)}(P) + O(\|P\|^{2})$. If
      $P = \bar H\circ X_{\Fp}$, with $X_{\Fp}$ the $0/1$ indicator of row pairs in different folds
      and $\bar H$ a kernel that does not depend on $\Fp$, then
      \begin{equation*}
        V^{(1)}(P) = V_{0} - \frac{2\tr(CS)}{\tr(S)^{2}}\bigl(\tr(\bar HW) - \mass{\bar H\circ W}\bigr),
      \end{equation*}
      with the same-fold mass taken over rows; only the mass depends on $\Fp$.
    \item[(ii)] If $\kappa := \sup_{\Fp\in\mathcal{A}}\|P(\Fp)\|_{\mathrm{op}} < 1$ over a class
      $\mathcal{A}$ of balanced designs, then uniformly over $\Fp \in \mathcal{A}$,
      \begin{equation*}
        \bigl|V(\Fp) - V^{(1)}(\Fp)\bigr| \le \epsilon :=
          \frac{\|C\|_{\mathrm{op}}}{\tr S}\cdot
          \frac{36\kappa^{2} + 48\kappa^{3} + 34\kappa^{4} + 8\kappa^{5}}{(1 - \kappa)^{4}}.
      \end{equation*}
      Consequently, any design $\widehat{\Fp} \in \mathcal{A}$ with
      $V^{(1)}(\widehat{\Fp}) \le \min_{\Fp\in\mathcal{A}}V^{(1)}(\Fp) + \delta$ satisfies
      $V(\widehat{\Fp}) - \min_{\Fp\in\mathcal{A}}V(\Fp) \le 2\epsilon + \delta$.
  \end{enumerate}
\end{proposition}

The fold mean is $\bar H = \tfrac{K}{(K-1)n}J_{n}\otimes I_{p}$ exactly, and
Theorem~\ref{thm:reduction} is its exact version. A ridge smoother on features $\Phi$ has a
partition-free kernel once each training Gram matrix is replaced by its balanced average,
$\bar H = \Phi\bigl(\tfrac{K-1}{K}\Phi^{\top}\Phi + \lambda I\bigr)^{-1}\Phi^{\top}$. Part~(ii) gives a constructive suboptimality guarantee whenever the smoother is contractive ($\kappa < 1$, e.g.\ a heavily regularised ridge smoother $P = \bar H\circ X_{\Fp}$ at large $\lambda$). By contrast, a cross-fit smoother that reproduces constants has $\|P\|_{\mathrm{op}} \ge 1$, so part~(ii) does not apply; what the series expansion needs is the scale $\alpha$ of $P_{\alpha} = \alpha P$ to
be small against $(\tr S/\tr(P^{\top}PS))^{1/2}$, the guaranteed radius of convergence of the
Taylor series of $V(P_{\alpha})$ (which can converge further if poles cancel; Appendix~\ref{app:proofs}). That radius is $(n/r)^{1/2}$ for fold means and
lies between $1.6$ and $3.5$ for the ridge smoother of \S\ref{sec:empirics} on the splits we checked,
so the series converges at $\alpha = 1$, but its first term is not accurate: for fold means on $n = 12$
units the first-order slope in the mass is a factor $135/49 \approx 2.8$ below the exact slope of
Theorem~\ref{thm:reduction}, although both are affine in the same mass. The proposition therefore gives
the structure of the design problem, a same-fold mass of a reweighted covariance, rather than its
coefficients; we use it to rank and to search, and every predicted ratio in Table~\ref{tab:ranking} is
the full $V_{P}$. Along the path, $0 < \alpha \le 1$, the fold-mean $V$ stays exactly affine in
$\mass{\Ct}$ with positive slope; for the ridge smoother of \S\ref{sec:empirics}, the single-regressor $V$ ranks the splits as
the first-order objective does to weighted rank correlation at least $0.87$ and selects the same split
at each of the six scales $\alpha \in \{0.02, 0.1, 0.25, 0.5, 0.75, 1\}$ tested (Appendix~\ref{app:proofs}). With few clusters and strong
persistence the coefficients can fail outright: over $192$ cases (Appendix~\ref{app:experiments}) the
first-order variance is not positive in $17$, its ratio and $V_{P}$'s lead Algorithm~\ref{alg:diagnostic}
at $\tau = 0.02$ to different decisions in $26\%$, and its split measures worse than random in $6$ of $46$ cells with
an estimator MSE; the algorithm therefore takes $\rho$ from $V_{P}$ and refines the cut by swaps that
lower $V_{P}$.

For a real cross-fitted ridge smoother, $P_{\Fp}$ depends on $\Fp$ not only through the off-fold
mask $X_{\Fp}$ but also through the fold-specific training Gram matrices
$G_{-f} = \Phi_{-f}^{\top}\Phi_{-f} + \lambda I$. The next lemma controls the effect of replacing
$P_{\Fp}$ by a partition-free approximation $\tilde P_{\Fp} = \bar H\circ X_{\Fp}$ and links
the kernel-approximation error $\Delta_{\Fp} = P_{\Fp} - \tilde P_{\Fp}$ to the variance
functional $V$.

\begin{lemma}[Kernel perturbation stability and ridge approximation]\label{lem:perturb}
  Let $S \succeq 0$ with $\tr S > 0$, let $C$ be symmetric, and let $P, \tilde P$ be two smoothers
  with $R = (I-P)^{\top}(I-P)$, $\tilde R = (I-\tilde P)^{\top}(I-\tilde P)$,
  $L = \max\{\|I-P\|_{\mathrm{op}}, \|I-\tilde P\|_{\mathrm{op}}\}$, and
  $d = \min\{\tr(RS), \tr(\tilde RS)\}/\tr S > 0$. Then
  \begin{equation*}
    \bigl|V(P) - V(\tilde P)\bigr|
      \le \frac{4L^{3}\|C\|_{\mathrm{op}}}{d^{2}\tr S}\Bigl(1 + \frac{L^{2}}{d}\Bigr)
           \|P - \tilde P\|_{\mathrm{op}}.
  \end{equation*}
  In particular, let $\tilde P_{\Fp} = \bar H\circ X_{\Fp}$ approximate $P_{\Fp}$ over a class
  $\mathcal{A}$ of balanced designs with $\Delta_{\Fp} = P_{\Fp} - \tilde P_{\Fp}$, uniform
  constants $L$ and $d > 0$, and $\eta := \sup_{\Fp\in\mathcal{A}}\|\Delta_{\Fp}\|_{\mathrm{op}}$.
  Then $\sup_{\Fp\in\mathcal{A}}|V(P_{\Fp}) - V(\tilde P_{\Fp})| \le \epsilon_{\mathrm{ker}} :=
  \frac{4L^{3}\|C\|_{\mathrm{op}}}{d^{2}\tr S}(1 + L^{2}/d)\eta$. If additionally
  $\tr(CS) > 0$ (under which Proposition~\ref{prop:firstorder} normalises $W$ and defines
  $V^{(1)}$), $\tilde\kappa := \sup_{\Fp\in\mathcal{A}}\|\tilde P_{\Fp}\|_{\mathrm{op}} < 1$ and $\epsilon$ is
  the remainder bound of Proposition~\ref{prop:firstorder}(ii) at $\tilde\kappa$, then any
  $\delta$-optimal design $\widehat{\Fp} \in \mathcal{A}$ for the first-order balanced maximum-cut
  objective $V^{(1)}(\tilde P_{\Fp})$ satisfies
  \begin{equation*}
    V(P_{\widehat{\Fp}}) - \min_{\Fp\in\mathcal{A}}V(P_{\Fp})
      \le 2(\epsilon + \epsilon_{\mathrm{ker}}) + \delta.
  \end{equation*}
  For cross-fitted ridge regression on features $\Phi$ with training Gram matrices
  $G_{-f} = \Phi_{-f}^{\top}\Phi_{-f} + \lambda I$ ($\lambda > 0$) and balanced average
  $\bar G = \tfrac{K-1}{K}\Phi^{\top}\Phi + \lambda I$,
  \begin{equation*}
    \|\Delta_{\Fp}\|_{\mathrm{op}}
      \le \sqrt{K}\max_{f}\|\Phi_{f}\|_{\mathrm{op}}\|\Phi_{-f}\|_{\mathrm{op}}
           \|G_{-f}^{-1}\|_{\mathrm{op}}\|\bar G^{-1}\|_{\mathrm{op}}\|G_{-f} - \bar G\|_{\mathrm{op}}
      \le \frac{\sqrt{K}\,\|\Phi\|_{\mathrm{op}}^{2}}{\lambda^{2}}\max_{f}\|G_{-f} - \bar G\|_{\mathrm{op}}.
  \end{equation*}
\end{lemma}

The stability inequality requires no small-norm condition on $P$, only a uniform lower bound $d > 0$
on the normalised denominator (Appendix~\ref{app:proofs}); the combined suboptimality guarantee
$2(\epsilon + \epsilon_{\mathrm{ker}}) + \delta$ additionally requires $\tilde\kappa < 1$ and
therefore does not directly cover the weakly regularised ridge configurations studied in
\S\ref{sec:empirics}, whose optimisation performance is supported empirically.

\begin{remark}[Asymmetric smoothers and multi-regressor objectives]\label{rem:asymmetric}
  Two practical extensions of Proposition~\ref{prop:firstorder} deserve note. First, when the
  treatment and outcome nuisances use different linear smoothers $P_{D} \ne P_{Y}$ (e.g.\ distinct
  ridge penalties $\lambda_{D} \ne \lambda_{Y}$), setting $R_{D} = I - P_{D}$ and $R_{Y} = I - P_{Y}$
  gives $V(P_{D}, P_{Y}) = \tr(R_{D}^{\top}R_{Y}CR_{Y}^{\top}R_{D}S)/\tr(R_{D}^{\top}R_{D}S)^{2}$,
  whose first-order expansion around $(P_{D}, P_{Y}) = (0, 0)$ is
  \begin{equation*}
    V(P_{D}, P_{Y}) = V_{0}
      - \frac{2\tr(CS)}{\tr(S)^{2}}\bigl(\tr(P_{D}W_{D}) + \tr(P_{Y}W_{Y})\bigr)
      + O(\|P_{D}\|^{2} + \|P_{Y}\|^{2}),
  \end{equation*}
  with $W_{D} = SC/\tr(CS) - 2S/\tr S$ and $W_{Y} = CS/\tr(CS)$ (whose sum recovers $W$). When
  $P_{D} = \bar H_{D}\circ X_{\Fp}$ and $P_{Y} = \bar H_{Y}\circ X_{\Fp}$, the design enters to
  first order only through $\mass{\bar H_{D}\circ W_{D}^{\top} + \bar H_{Y}\circ W_{Y}^{\top}}$, so
  Corollary~\ref{cor:cut} holds verbatim. Note, however, that with asymmetric treatment and outcome
  smoothers ($P_{D} \ne P_{Y}$) the displayed functional $V(P_{D}, P_{Y})$ describes the noise
  variance component only: because
  $R_{Y}Y = \theta R_{D}D + \theta(P_{D} - P_{Y})D + R_{Y}(h + \varepsilon)$, the estimator may
  additionally incur a smoother-misalignment bias
  $b_{\mathrm{misalign}} = \theta\,D^{\top}R_{D}^{\top}(P_{D} - P_{Y})D/(D^{\top}R_{D}^{\top}R_{D}D)$
  even under exact nuisance reproduction, which must be controlled separately (it vanishes
  identically when $P_{D} = P_{Y}$, as in our experiments). Second, when $q > 1$ effects are estimated jointly (as in
  \S\ref{sec:empirics}, where $V_{P,j} = e_{j}^{\top}\mathcal{B}^{-1}\mathcal{M}\mathcal{B}^{-1}e_{j}$
  with $\mathcal{B}_{kl} = \tr(RS_{kl})$ and $\mathcal{M}_{kl} = \tr(RCRS_{kl})$), differentiating
  at $\alpha = 0$ with $v = \mathcal{B}^{-1}e_{j}$ gives
  \begin{equation*}
    V'_{P,j}(0) = v^{\top}\bigl(\mathcal{M}' - \mathcal{B}'\mathcal{B}^{-1}\mathcal{M}
      - \mathcal{M}\mathcal{B}^{-1}\mathcal{B}'\bigr)v,
  \end{equation*}
  which couples all $(k,l)$ blocks; in general, cross-regressor terms can reverse the sign relative to
  the single-regressor derivative for $S_{jj}$ alone. Algorithm~\ref{alg:diagnostic} therefore uses the
  scalar first-order cut only as a fast initialiser and evaluates, refines and gates using the full
  joint functional $V_{P}$ for the practitioner's target effect (or chosen scalar combination).
\end{remark}

\begin{corollary}[Maximum cut]\label{cor:cut}
  For any square $\Omega$, $\mass{\Omega} = \one^{\top}\Omega\one - 2\cut_{\Fp}(\Omega_{s})$ with
  $\Omega_{s} = (\Omega + \Omega^{\top})/2$, where
  $\cut_{\Fp}$ sums $(\Omega_{s})_{ij}$ once over each unordered pair $\{i, j\}$ in different folds. Minimising variance over balanced designs is
  therefore exactly (Theorem~\ref{thm:reduction} for $V$ with $\Omega = \Ct$, and
  Proposition~\ref{prop:expected} for the Gaussian expected ratio $\bar V$ with
  $\Omega = \Ct_{\chi}$, reducing to $\Ct$ at $T = I_{p}$), or to first order
  (Proposition~\ref{prop:firstorder}, $\Omega_{ij} = \sum_{s,t}(\bar H\circ W)_{(i,t),(j,s)}$), a
  maximum-weight balanced cut of $\Omega_{s}$: a max-bisection for $K = 2$ and a max-$K$-section in
  general.
\end{corollary}

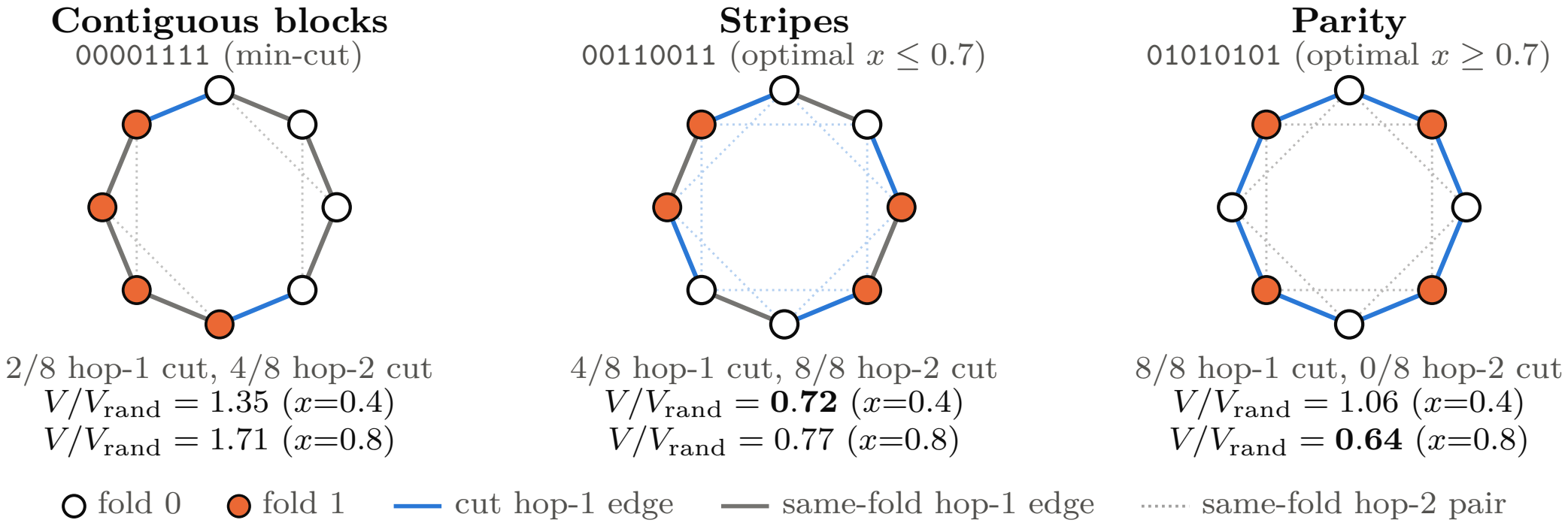
\begin{figure}[htbp]
  \centering
  \begin{tikzpicture}[scale=0.92]
    \newcommand{\ceightcoords}{%
      \foreach \i in {0,...,7}{%
        \coordinate (u\i) at ({90 - \i*45}:1.12);
      }%
    }
    \begin{scope}[xshift=-5.40cm]
      \ceightcoords
      \node[font=\small\bfseries, color=ink] at (0, 1.76) {Contiguous blocks};
      \node[font=\footnotesize, color=inksoft] at (0, 1.44) {\texttt{00001111} (min-cut)};
      \foreach \u/\v in {0/2,1/3,4/6,5/7}{%
        \draw[inksoft!35, densely dotted, line width=0.55pt] (u\u) -- (u\v);
      }
      \foreach \u/\v in {0/1,1/2,2/3,4/5,5/6,6/7}{%
        \draw[inksoft!80, line width=1.15pt] (u\u) -- (u\v);
      }
      \foreach \u/\v in {3/4,7/0}{%
        \draw[stripesblue, line width=1.15pt] (u\u) -- (u\v);
      }
      \foreach \u in {0,1,2,3}{%
        \filldraw[fill=white, draw=ink, line width=0.8pt] (u\u) circle (3.7pt);
      }
      \foreach \u in {4,5,6,7}{%
        \filldraw[fill=parityorange, draw=ink, line width=0.7pt] (u\u) circle (3.7pt);
      }
      \node[font=\footnotesize, color=inksoft, align=center] at (0, -1.56)
        {$2/8$ hop-1 cut,\ $4/8$ hop-2 cut};
      \node[font=\footnotesize, color=ink, align=center] at (0, -2.06)
        {$V/V_{\mathrm{rand}} = 1.35$ ($x{=}0.4$)\\
         $V/V_{\mathrm{rand}} = 1.71$ ($x{=}0.8$)};
    \end{scope}

    \begin{scope}[xshift=0cm]
      \ceightcoords
      \node[font=\small\bfseries, color=ink] at (0, 1.76) {Stripes};
      \node[font=\footnotesize, color=inksoft] at (0, 1.44) {\texttt{00110011} (optimal $x \le 0.7$)};
      \foreach \u/\v in {0/2,1/3,2/4,3/5,4/6,5/7,6/0,7/1}{%
        \draw[stripesblue!35, densely dotted, line width=0.55pt] (u\u) -- (u\v);
      }
      \foreach \u/\v in {0/1,2/3,4/5,6/7}{%
        \draw[inksoft!80, line width=1.15pt] (u\u) -- (u\v);
      }
      \foreach \u/\v in {1/2,3/4,5/6,7/0}{%
        \draw[stripesblue, line width=1.15pt] (u\u) -- (u\v);
      }
      \foreach \u in {0,1,4,5}{%
        \filldraw[fill=white, draw=ink, line width=0.8pt] (u\u) circle (3.7pt);
      }
      \foreach \u in {2,3,6,7}{%
        \filldraw[fill=parityorange, draw=ink, line width=0.7pt] (u\u) circle (3.7pt);
      }
      \node[font=\footnotesize, color=inksoft, align=center] at (0, -1.56)
        {$4/8$ hop-1 cut,\ $8/8$ hop-2 cut};
      \node[font=\footnotesize, color=ink, align=center] at (0, -2.06)
        {$V/V_{\mathrm{rand}} = \mathbf{0.72}$ ($x{=}0.4$)\\
         $V/V_{\mathrm{rand}} = 0.77$ ($x{=}0.8$)};
    \end{scope}

    \begin{scope}[xshift=5.40cm]
      \ceightcoords
      \node[font=\small\bfseries, color=ink] at (0, 1.76) {Parity};
      \node[font=\footnotesize, color=inksoft] at (0, 1.44) {\texttt{01010101} (optimal $x \ge 0.7$)};
      \foreach \u/\v in {0/2,1/3,2/4,3/5,4/6,5/7,6/0,7/1}{%
        \draw[inksoft!40, densely dotted, line width=0.55pt] (u\u) -- (u\v);
      }
      \foreach \u/\v in {0/1,1/2,2/3,3/4,4/5,5/6,6/7,7/0}{%
        \draw[stripesblue, line width=1.15pt] (u\u) -- (u\v);
      }
      \foreach \u in {0,2,4,6}{%
        \filldraw[fill=white, draw=ink, line width=0.8pt] (u\u) circle (3.7pt);
      }
      \foreach \u in {1,3,5,7}{%
        \filldraw[fill=parityorange, draw=ink, line width=0.7pt] (u\u) circle (3.7pt);
      }
      \node[font=\footnotesize, color=inksoft, align=center] at (0, -1.56)
        {$8/8$ hop-1 cut,\ $0/8$ hop-2 cut};
      \node[font=\footnotesize, color=ink, align=center] at (0, -2.06)
        {$V/V_{\mathrm{rand}} = 1.06$ ($x{=}0.4$)\\
         $V/V_{\mathrm{rand}} = \mathbf{0.64}$ ($x{=}0.8$)};
    \end{scope}

    \node[font=\footnotesize, anchor=north, color=inksoft] at (0, -2.58) {%
      \tikz[baseline=-0.5ex]{\filldraw[fill=white,draw=ink,line width=0.75pt] (0,0) circle (2.7pt);}\ fold 0 \quad
      \tikz[baseline=-0.5ex]{\filldraw[fill=parityorange,draw=ink,line width=0.65pt] (0,0) circle (2.7pt);}\ fold 1 \quad
      \tikz[baseline=-0.5ex]{\draw[stripesblue,line width=1.05pt] (0,0) -- (0.42,0);}\ cut hop-1 edge \quad
      \tikz[baseline=-0.5ex]{\draw[inksoft!80,line width=1.05pt] (0,0) -- (0.42,0);}\ same-fold hop-1 edge \quad
      \tikz[baseline=-0.5ex]{\draw[inksoft!55,densely dotted,line width=0.7pt] (0,0) -- (0.42,0);}\ same-fold hop-2 pair};
  \end{tikzpicture}
  \caption{Why fold design is a balanced maximum cut, illustrated on $C_{8}$ ($K = 2$, $g = 1$, one
    spillover shell $\gamma = (1,\,0.7)$, threshold $\gamma_{1}/\gamma_{0} = 0.7$ of
    Theorem~\ref{thm:oneshell}). Under fold means (Theorem~\ref{thm:reduction}), cross-fitting weights
    between-fold noise contrasts by $r^{4} = 16$ against $1$ within folds, so keeping correlated
    neighbours inside the same fold (left, contiguous blocks) inflates $V/V_{\mathrm{rand}}$ to
    $1.35$--$1.71$. Separating correlated pairs across folds lowers same-fold mass $\mass{Q(x)}$:
    stripes (centre) cut every hop-2 two-walk pair ($q_{2} = \gamma_{1}^{2}$) and win for
    $x \le 0.7$, whereas parity (right) cuts every hop-1 edge ($q_{1} = 2\gamma_{0}\gamma_{1}x$) and
    wins for $x \ge 0.7$.}
  \label{fig:mechanism}
\end{figure}

\paragraph{What can be guaranteed.} On general graphs, balanced maximum-weight cut is NP-hard already
for $K = 2$ (Appendix~\ref{app:certs}). Our polynomial-time exact solver (Theorem~\ref{thm:dp})
applies to the restricted class of cycles with bounded interaction bandwidth $B$; on general graphs
we rely on approximation and certified local search. Specifically, when the off-diagonal weights are
nonnegative, semidefinite rounding approximates the balanced maximum cut within a constant factor, an
additive guarantee on the mass (Appendix~\ref{app:certs}). Keeping neighbours
together solves a different problem, the minimum bisection of the graph's edges \parencite{racke2008}; when
the weight sits on adjacent pairs that is close to the minimum cut of $\Omega$, the worst design, but in
general the two differ (Appendices~\ref{app:proofs} and~\ref{app:thetastar}). A reweighted kernel
$\bar H\circ W$ can have negative entries, and then none of these guarantees applies; we solve such
weights exactly where possible (\S\ref{sec:cycle}) and otherwise by a spectral heuristic with local
swaps and a certificate (Appendix~\ref{app:certs}). Figure~\ref{fig:mechanism} illustrates the
geometry on an eight-unit cycle.

\section{Cycles: exact laws and an exact solver}\label{sec:cycle}

On the cycle $C_{m}$ with $K = 2$, a design is a balanced labelling $\ell \in \{0,1\}^{m}$. A circulant
weight of bandwidth $B$ has entry $q_{b}$ at circular offset $b \le B$ and $0$ beyond, and for
$m > 2B$
\begin{equation}\label{eq:offsets}
  M(\ell) = m\,q_{0} + 2\sum_{b=1}^{B}q_{b}N_{b},\; N_{b} = \#\{i : \ell_{i} = \ell_{i+b}\},
\end{equation}
indices modulo $m$. $Q(x)$ with $D$ shells has $B = 2D$. Three labellings recur: contiguous blocks
$0^{m/2}1^{m/2}$, parity $(01)^{m/2}$ and stripes $(0011)^{m/4}$. A circulant is diagonalised by the
Fourier basis, and the spectral relaxation of $\min M$ selects a single frequency; but a balanced
$\pm1$ vector cannot in general concentrate on one frequency, so the relaxed optimum is not a design.
The results below are about binary labellings directly.

\begin{theorem}[One spillover shell]\label{thm:oneshell}
  Let $D = 1$, so $q_{1} = 2\gamma_{0}\gamma_{1}x$ and $q_{2} = \gamma_{1}^{2}$, with
  $\gamma_{0},\gamma_{1} > 0$, $x \ge 0$, $4 \mid m$ and $m \ge 8$. Over all labellings, balanced or not,
  \begin{equation*}
    \min_{\ell}M(\ell) = m\,q_{0} + 2m\min(\gamma_{1}^{2},\,\gamma_{0}\gamma_{1}x),
  \end{equation*}
  attained by stripes for $x \le \gamma_{1}/\gamma_{0}$ and by parity for $x \ge \gamma_{1}/\gamma_{0}$,
  uniquely up to rotation (which includes the label swap) when $x \ne \gamma_{1}/\gamma_{0}$.
\end{theorem}

\begin{proof}
  If $\ell_{i} \ne \ell_{i+2}$, the binary label $\ell_{i+1}$ equals one of them, so
  $\one[\ell_{i}\ne\ell_{i+2}] \le \one[\ell_{i}=\ell_{i+1}] + \one[\ell_{i+1}=\ell_{i+2}]$. Summing
  over $i$ gives $N_{2} \ge m - 2N_{1}$, and by~\eqref{eq:offsets}
  $(M - mq_{0})/2 \ge 2\gamma_{0}\gamma_{1}x\,N_{1} + \gamma_{1}^{2}\max(0,\,m - 2N_{1})$. The right
  side is piecewise linear in $N_{1} \in [0,m]$, minimised at $N_{1} = m/2$ (at $x = 0$, at every
  $N_{1} \ge m/2$) with value
  $m\gamma_{0}\gamma_{1}x$ when $\gamma_{0}x \le \gamma_{1}$, and at $N_{1} = 0$ with value
  $m\gamma_{1}^{2}$ otherwise. Stripes have $(N_{1},N_{2}) = (m/2,0)$ and parity $(0,m)$. Off the
  threshold equality forces $N_{2} = 0$ below it (at $x = 0$ directly, as $M - mq_{0} = 2\gamma_{1}^{2}N_{2}$),
  so $\ell_{i+2} = 1-\ell_{i}$, a rotation of stripes,
  and $N_{1} = 0$ above it, which is parity.
\end{proof}

The bound holds over all labellings, so balance is not what selects stripes or parity. In words: the
mass charges $2q_{1}$ for each same-fold pair of neighbours and $2q_{2}$ for each same-fold pair at
distance two; parity separates every neighbour but keeps every second neighbour, stripes separate every
second neighbour but keep half the neighbours, and no labelling separates both, so the cheaper shell,
$\gamma_{1}^{2}$ against $\gamma_{0}\gamma_{1}x$, decides. Theorem~\ref{thm:oneshell} is the range-$2$
case, with the weights of $Q(x)$, of the transfer-graph view of one-dimensional lattice models: the
ground states of a binary chain with interactions of range $B$ are simple cycles of the graph below,
and those of two-body interactions are classified up to range $6$ \parencite{teubner1990}. For more shells
the same idea becomes a path problem.

\begin{theorem}[Minimum-mean de Bruijn cycles]\label{thm:debruijn}
  Let $m > 2B$, and let $\mathcal{D}_{B}$ be the de Bruijn digraph on binary words of length $B$, whose
  edges are the words $w = w_{0}\cdots w_{B}$ with cost $c(w) = \sum_{b=1}^{B}q_{b}\one[w_{0}=w_{b}]$.
  If $\mu^{*}$ is its minimum cycle mean, every labelling has $M(\ell) \ge m(q_{0} + 2\mu^{*})$, with
  equality exactly when the labelling's closed walk of windows splits into minimum-mean simple cycles,
  for instance for the $(m/L)$-fold repetition of a minimum-mean simple cycle of length $L \mid m$;
  designs attain it exactly when such a labelling is balanced.
  $\mu^{*}$ is computed in $O(4^{B})$ time \parencite{karp1978}.
\end{theorem}

The proof (Appendix~\ref{app:proofs}) reads a labelling as a closed walk of windows. For the infinite
chain the representation and the bound are due to \textcite{teubner1990}; the ring adds the condition
$m > 2B$, under which~\eqref{eq:offsets} charges every pair once, and a design adds balance.

\begin{corollary}[Canonical two-shell law]\label{cor:twoshell}
  Let $D = 2$ and $\gamma = (1,\,0.7,\,0.4)$, so $q_{1} = 1.96x$, $q_{2} = 0.49 + 0.8x^{2}$,
  $q_{3} = 0.56x$, $q_{4} = 0.16$. Stripes have mean cost $4/25 + 63x/50$ and parity
  $13/20 + 4x^{2}/5$, and each of the other $177$ simple cycles of $\mathcal{D}_{4}$ has mean at least
  $9/1600$ above the smaller of the two at every $x \in [0,1]$. For $4 \mid m$, $m \ge 12$ and
  $x \in [0,1]$, stripes are optimal on $[0, 7/10] \cup [7/8, 1]$ and parity on $[7/10, 7/8]$,
  uniquely off the two thresholds; contiguous blocks are never optimal.
\end{corollary}

The margin is computed in exact rational arithmetic over all $179$ simple cycles
(Appendix~\ref{app:proofs}), the $179$ candidate range-$4$ ground states of \textcite{teubner1990}; for generic
two-body weights the minimum-mean cycle is one of only $7$ of them up to the label swap, stripes, parity
and $00101101$ among them \parencite{teubner1990}. The law is a property of $\gamma$, not of cycles: with
$\gamma_{0} = 1$,
$\gamma_{1} = 0.7$ it holds for $\gamma_{2}$ up to about $0.413$, and at $\gamma_{2} = 0.6$ the
$8$-cycle $00101101$ is optimal for $x < 0.818$, stripes above, and parity nowhere;
Theorems~\ref{thm:debruijn} and~\ref{thm:dp} cover every $\gamma$. Where
Corollary~\ref{cor:twoshell} does not reach, enumeration certifies that contiguous blocks are never
optimal for even $m \in \{8, 10, 12, 14\}$ at the canonical weights; at other weights they can tie
(Appendix~\ref{app:certs}).

\begin{figure}[t]
  \centering
  \begin{tikzpicture}
    \begin{axis}[
      width=0.62\textwidth, height=5.1cm,
      xmin=0, xmax=1, ymin=0.58, ymax=2.35, ymode=log,
      ytick={0.6,0.8,1,1.25,1.6,2}, yticklabels={0.6,0.8,1,1.25,1.6,2},
      xtick={0,0.2,0.4,0.6,0.8,1},
      xlabel={delayed persistence $x = \varphi^{\delta}$},
      ylabel={$V$ / random split},
      tick label style={font=\scriptsize, color=inksoft},
      label style={font=\small},
      axis line style={inksoft}, tick style={inksoft},
      clip mode=individual,
    ]
      \fill[parityorange!13] (axis cs:0.7,0.58) rectangle (axis cs:0.875,2.35);
      \addplot[name path=lo, draw=none, forget plot] table[x=x, y=p10] {\cycletable};
      \addplot[name path=hi, draw=none, forget plot] table[x=x, y=p90] {\cycletable};
      \addplot[fill=black!13, draw=none, forget plot] fill between[of=lo and hi];
      \addplot[line width=4.2pt, black!27, forget plot] table[x=x, y=opt] {\cycletable};
      \addplot[stripesblue, line width=1.1pt, forget plot] table[x=x, y=stripes] {\cycletable};
      \addplot[parityorange, line width=1.1pt, dashed, forget plot]
        table[x=x, y=parity] {\cycletable};
      \addplot[contigaqua, line width=1.1pt, dash dot, forget plot]
        table[x=x, y=contiguous] {\cycletable};
      \draw[inksoft, densely dotted] (axis cs:0.7,0.58) -- (axis cs:0.7,2.35);
      \draw[inksoft, densely dotted] (axis cs:0.875,0.58) -- (axis cs:0.875,2.35);
      \node[font=\scriptsize, color=ink, anchor=south] at (axis cs:0.7,2.35) {$\tfrac{7}{10}$};
      \node[font=\scriptsize, color=ink, anchor=south] at (axis cs:0.875,2.35) {$\tfrac{7}{8}$};
      \node[font=\scriptsize, color=ink, anchor=south east] at (axis cs:0.47,1.62) {contiguous};
      \node[font=\scriptsize, color=ink, anchor=south west] at (axis cs:0.19,1.125) {parity};
      \node[font=\scriptsize, color=ink, anchor=north] at (axis cs:0.40,0.845) {stripes};
      \node[font=\scriptsize, color=inksoft] at (axis cs:0.53,1.04) {random 10--90\%};
      \node[font=\scriptsize, color=ink, anchor=south] at (axis cs:0.7875,2.35) {parity};
    \end{axis}
    \begin{scope}[shift={($(current axis.south west)+(0.05,-1.35)$)}, font=\scriptsize]
      \draw[stripesblue, line width=1.1pt] (0,0.065) -- (0.5,0.065);
      \node[anchor=west, color=ink] at (0.55,0.065) {stripes};
      \foldstrip{2.3,0}{0,0,1,1,0,0,1,1,0,0,1,1,0,0,1,1,0,0,1,1,0,0,1,1}
      \draw[parityorange, line width=1.1pt, dashed] (0,-0.285) -- (0.5,-0.285);
      \node[anchor=west, color=ink] at (0.55,-0.285) {parity};
      \foldstrip{2.3,-0.35}{0,1,0,1,0,1,0,1,0,1,0,1,0,1,0,1,0,1,0,1,0,1,0,1}
      \draw[contigaqua, line width=1.1pt, dash dot] (0,-0.635) -- (0.5,-0.635);
      \node[anchor=west, color=ink] at (0.55,-0.635) {contiguous};
      \foldstrip{2.3,-0.7}{0,0,0,0,0,0,0,0,0,0,0,0,1,1,1,1,1,1,1,1,1,1,1,1}
    \end{scope}
  \end{tikzpicture}
  \caption{The plug-in design functional $V$ on $C_{24}$ at two shells, $\gamma = (1,\,0.7,\,0.4)$,
    $K = 2$, $g = 1$, relative to the expected random balanced split (log scale). Thick grey: the exact optimum (dynamic
    program), which follows stripes outside and parity inside the shaded window, as
    Corollary~\ref{cor:twoshell} states; the expected ratio has the same optimum and window
    (Proposition~\ref{prop:expected}). Grey band: 10th--90th percentiles of 20\,000 random splits.
    Below: the labellings, one square per unit, filled and open for the two folds.}
  \label{fig:cycle}
\end{figure}
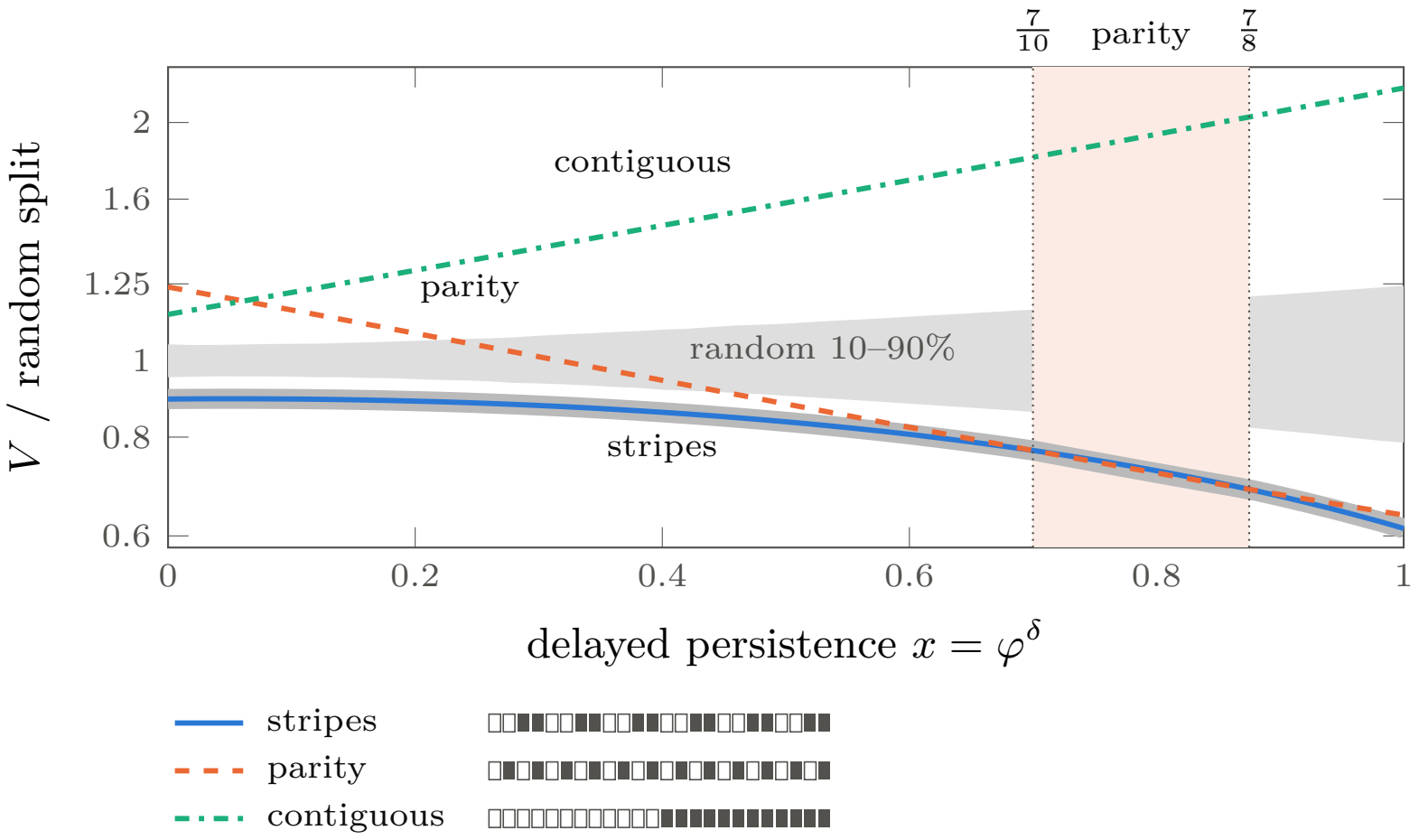

Figure~\ref{fig:cycle} shows the law on $C_{24}$: the optimum lies below the 10th percentile of random
splits at every $x$, and contiguous blocks above the 90th, rising from $1.14$ to $2.21$ times the
random split. Two cautions. The law's persistence is that of the \emph{weight}: a persistent regressor moves the offsets off the curve $(x, x^{2})$ to
$(c_{1}, c_{2})$ (\S\ref{sec:reduction}), and at $\varphi = 0.6$ over $16$ periods
$(c_{1}, c_{2}) = (0.87, 0.67)$, where enumeration makes parity the fold-mean optimum although
$x = 0.6$ is in the stripes regime; parity is also the best split for the estimator of
\S\ref{sec:empirics}. And the thresholds are not the plug-in's~\eqref{eq:V} alone: at $T = I_{p}$ the
exact expectation of the ratio has them too (Proposition~\ref{prop:expected}), and a regressor
correlated across units moves them for both (Appendix~\ref{app:moments}).

\begin{theorem}[Exact solver, bounded bandwidth]\label{thm:dp}
  For $K = 2$ and a circulant weight of bandwidth $B$ on $C_{m}$ with $m > 2B$, the minimum of $M$ over
  balanced labellings is computed exactly in $O(4^{B}m^{2})$ time.
\end{theorem}

The program fixes the first $B$ labels and scans the rest with state (last $B$ labels, number of
ones), charging the wrap-around pairs at the end; Appendix~\ref{app:proofs} gives the proof.
Max-bisection is exact in polynomial time at bounded treewidth, in $O(2^{k}n^{3})$ at treewidth
$k$ \parencite{jansen2005}; a circulant of bandwidth $B$ has pathwidth at most $2B$, and our program
is the direct one for this case, with $m^{2}$ in place of $m^{3}$. The bandwidth is set by the
spillover truncation, $B = 2D$, never by $m$. At $m = 240$, where
enumeration would face some $4.5\cdot10^{70}$ bisections, the program shows that a spectral heuristic
with local swaps falls $0.72$--$1.36\%$ short of the optimum ($0.58$--$1.36\%$ over rotations of its
first start), a shortfall the spectral (Ky Fan) bound
cannot separate from its own $0.7$--$2.6\%$ looseness (Appendix~\ref{app:certs}).

\section{What fold design can buy}\label{sec:ceiling}

\begin{theorem}[Finite-cluster identity]\label{thm:ceiling}
  Under fold means pooled over independent clusters, $S = \sigma_{u}^{2}I_{n}\otimes T$ and $w = K(r^{4}-1)$:
  (i) Let the $n$ units form $g$ clusters of $n_{c}$ units with identical contracted blocks,
  $\Ct = I_{g}\otimes\Sigma_{c}$, every cluster carrying the same balanced labels. Write
  $t_{c} = \tr\Sigma_{c}$, $v_{c} = \one^{\top}\Sigma_{c}\one$ and
  $\mathrm{base} = g\,n_{c}t_{c} - r^{4}v_{c}$. For two designs with within-cluster same-fold masses
  $s_{1} < s_{2}$,
  \begin{equation*}
    \frac{V_{1}}{V_{2}} - 1 = -\frac{w(s_{2}-s_{1})}{\mathrm{base} + w\,s_{2}}.
  \end{equation*}
  If $\Sigma_{c} \succeq 0$, $\Sigma_{c} \ne 0$ and $g > r^{4}$, then $\mathrm{base} \ge n_{c}t_{c}(g - r^{4}) > 0$ and
  $|V_{1}/V_{2} - 1| \le w(s_{2}-s_{1})/\bigl(n_{c}t_{c}(g - r^{4})\bigr) = O(1/g)$.
  (ii) If instead $\Ct$ is block diagonal over clusters of sizes $n_{c} \le n_{\max}$ with positive
  semidefinite blocks, $\tr\Ct > 0$ and $n > n_{\max}$, any two balanced designs have
  $|V_{1}/V_{2} - 1| \le w/(n/n_{\max} - 1)$.
\end{theorem}

Appendix~\ref{app:proofs} gives the proof. In words: the fold averager weights each pair by $K/n$, so
pooling $g$ independent clusters leaves the design's term at one cluster's same-fold mass while the
design-free trace grows with $g$. Four consequences. (a) Independent clusters are the lever: the fold-mean effect is $O(1/g)$ once $g > r^{4}$, the bound on
$\mathrm{base}$ is attained (Appendix~\ref{app:proofs}), and by part (ii) the effect is
$O(n_{\max}/n)$ for clusters of unequal size and covariance from two clusters onward ($n > n_{\max}$). This $O(1/g)$ rate relies on cluster independence (block-diagonal $\Ct$) and is not a universal rate for arbitrary spatial panels with cross-cluster correlation. (b) Panel length cancels: with $T = I$,
$\Ct = p\sigma_{\varepsilon}^{2}Q(x)$ and $p$ divides out of the ratio. (c) Larger sparse clusters also
shrink the fold-mean effect: when row sums are uniformly bounded,
$\sup_{i}\sum_{j}|(\Sigma_{c})_{ij}| = O(1)$ (which holds under bounded graph degree, bounded
covariance range and bounded entries) and $t_{c} = \Theta(n_{c})$, one has $s_{2} - s_{1} = O(n_{c})$
and $v_{c} = O(n_{c})$, so the effect is $O(1/(g\,n_{c}))$. Bounded range alone is not enough on
dense clusters: on two $(n_{c}/2)$-cliques linked by one edge with
$\Sigma_{c} = \mathrm{diag}(J_{n_{c}/2}, J_{n_{c}/2})$ (unit diagonal, range one), splitting each
clique versus separating the cliques gives $V_{1}/V_{2} = (g - 1/2)/(g + 7)$ at $K = 2$, independent
of $n_{c}$. (d) The bound falls with $K$, as
$w$ falls from $30$ towards $4$; the effect itself shrank with $K$ in every case we computed
(Table~\ref{tab:topology}), which the bound does not guarantee. Under fold means, fold design
is thus a small-sample instrument: it matters when independent clusters are few and small, and
otherwise the right default is a random split balanced within each cluster, the baseline of
Algorithm~\ref{alg:diagnostic}, or the as-independent split of \textcite{balkus2026} when the clusters are
not known. The ridge smoother of \S\ref{sec:empirics} keeps its gain longer, as $V_{P}$ predicts.

\section{Experiments}\label{sec:empirics}

\paragraph{Panel and estimator.} Each of $g$ independent clusters is a cycle of $m = 12$ units observed
for $p = 16$ periods. A confounder $z$ is AR(1) in time and averaged with its neighbours' mean, so it
is spatially smooth; the observed treatment is $D = -1.5z + \eta$ with $\eta$ unit-variance AR(1)
with persistence $\varphi$ and independent across units; the observed exposure is
$e_{i}(t) = \sum_{d\le 2}\gamma_{d}\sum_{j:\,\mathrm{dist}(i,j)=d}D_{j}(t-d)$ with
$\gamma = (1,\,0.7,\,0.4)$; and $Y = D + 0.6e + 2z + 0.5\zeta + \varepsilon$ with covariate $\zeta \sim N(0,1)$
and $\varepsilon$ an independent draw of the same propagated process, scaled by $2$, plus white noise.
The estimator is cross-fitted partially linear DML with $K = 2$: ridge ($\lambda = 1$) on degree-2
polynomials of the \emph{same-period} own and neighbour-mean covariates $X_{i}(t) = (\zeta_{i}(t), z_{i}(t), \bar\zeta_{N(i)}(t), \bar z_{N(i)}(t))$ for the three nuisances (excluding past lags of $z$), then least squares of the
outcome residual on the treatment and exposure residuals, for the direct ($1$) and spillover ($0.6$)
effects. Let $\mathcal{Z}$ denote the full covariate history of $(z, \zeta)$ across the panel (including past
periods $t-1, t-2$), whereas the ridge smoother sees only the same-period vector $X_{i}(t)$. Because
$z_{i}(t)$ lies in $X_{i}(t)$, the exogenous part of treatment is
$u = D - \E[D \mid X_{i}(t)] = D - \E[D \mid \mathcal{Z}] = \eta$. For exposure we write
$u_{e,i}(t) = \sum_{d\le 2}\gamma_{d}\sum_{j:\,\mathrm{dist}(i,j)=d}\eta_{j}(t-d) = e_{i}(t) - \E[e_{i}(t) \mid \mathcal{Z}]$
for the structural $\eta$-driven component relative to the full history $\mathcal{Z}$; this differs from
$e_{i}(t) - \E[e_{i}(t) \mid X_{i}(t)]$ because lagged values $z(t-d)$ are not observed in same-period
$X_{i}(t)$. Because the same linear smoother $P_{\Fp}$ is applied to the outcome and both regressors,
Lemma~\ref{lem:valid}'s conditional bias is $b_{\Fp} = (\tilde D^{\top}\tilde D)^{-1}\tilde D^{\top}(I - P_{\Fp})h$
(with $h = 2z + 0.5\zeta$ lying in the linear span of the features), so incomplete removal of lagged $z$
from $e$ affects $b_{\Fp}$ only through the residualised regressor $\tilde D$ (and makes
$S_{ee} = \operatorname{Cov}(u_{e})$ a structural-innovation approximation to the covariance of the
residualised exposure); direct per-panel evaluation across the five evaluated design strategies in
Appendix~\ref{app:inference} yields $\E[b_{\Fp,j}^{2}]/\mathrm{MSE}_{j} \le 0.073\%$. Every split below keeps each unit whole in one fold; the README of the supplement
(Appendix~\ref{app:repro}) gives the command that regenerates each table and figure.

\paragraph{All 462 splits.} $C_{12}$ has $462$ balanced bisections, $35$ classes under the cycle's
symmetries and the label swap; the panel's law is invariant under that group, so every split in a
class has the same expected error. Each class is estimated on the same $1000$ panels ($g = 2$; $400$
at $g = 8$), and a split's MSE below is its Monte Carlo mean squared error over them; ratios are
paired, with 95\% paired percentile bootstrap intervals over panels ($4000$ resamples). A random split is a uniformly random balanced bisection of the cycle, the same in
every cluster as in Theorem~\ref{thm:ceiling}, and the expected random split is the orbit-weighted
mean over all $462$; an as-independent split of all $gm$ units is a weaker baseline
(Appendix~\ref{app:experiments}).

\paragraph{Four functionals.} From coarse to fine: $Q(x)$, the fold mean with $T = I$
(eq.~\ref{eq:Q}); the fold mean of Theorem~\ref{thm:reduction} with the regressor's own serial
covariance $T$; the first-order objective of Proposition~\ref{prop:firstorder}, the same-fold mass of
$\bar H\circ W$ with the balanced-average ridge kernel on a draw's features and each coefficient's own
regressor covariance, which Algorithm~\ref{alg:diagnostic} maximises the cut of; and the
smoother-aware plug-in $V_{P} = \mathrm{diag}(\mathcal{B}^{-1}\mathcal{M}\mathcal{B}^{-1})$ with
$\mathcal{B}_{jk} = \tr(RS_{jk})$ and $\mathcal{M}_{jk} = \tr(RCRS_{jk})$, the two-regressor form
of~\eqref{eq:V}, in which $R$ is built from the estimator's own cross-fit ridge smoother on a draw's
features and $S_{jk}$ ($S_{uu}, S_{ue}, S_{ee}$) are the model covariances of the two regressors' exogenous parts $(u, u_{e})$, averaged
over $20$ feature draws ($6$ at $g = 8$), as is the first-order objective. All four use the model's
second moments, never an outcome.

\begin{table}[htbp]
  \caption{Ranking all 462 splits of $C_{12}$ against the Monte Carlo MSE of cross-fitted DML.
    $\rho_{w}$: Spearman rank correlation of each functional with the MSE across the 35 classes of
    splits, each class
    weighted by its number of splits (mid-ranks for ties; Appendix~\ref{app:experiments} gives two
    other conventions).
    Designed: the split $V_{P}$ selects, parity in every row, as does $\mass{\bar H\circ W}$, with its
    predicted and
    measured MSE relative to the expected random split and a 95\% paired bootstrap interval.
    Contiguous: blocks of six neighbours.}
  \label{tab:ranking}
  \centering
  \small
  \setlength{\tabcolsep}{3.5pt}
  \begin{tabular}{rrlrrrrrlrl}
    \toprule
    & & & \multicolumn{4}{c}{$\rho_{w}$ with Monte Carlo MSE} & \multicolumn{2}{c}{designed (parity)} &
      \multicolumn{2}{c}{contiguous blocks} \\
    \cmidrule(lr){4-7}\cmidrule(lr){8-9}\cmidrule(lr){10-11}
    $\varphi$ & $g$ & effect & $Q(x)$ & \begin{tabular}[b]{@{}r@{}}fold mean\\ with $T$\end{tabular} & $\mass{\bar H\circ W}$ & $V_{P}$ & predicted &
      measured [95\% CI] & predicted & measured [95\% CI] \\
    \midrule
    0.3 & 2 & direct    & 0.743 & 0.859 & 0.877 & 0.867 & 0.934 & 0.931 [0.879, 0.983] & 1.077 & 1.115 [1.055, 1.179] \\
        &   & spillover & 0.885 & 0.958 & 0.898 & 0.941 & 0.963 & 0.957 [0.919, 0.995] & 1.167 & 1.176 [1.124, 1.228] \\
    0.6 & 2 & direct    & 0.929 & 0.954 & 0.963 & 0.938 & 0.792 & 0.800 [0.753, 0.845] & 1.142 & 1.257 [1.188, 1.329] \\
        &   & spillover & 0.939 & 0.956 & 0.904 & 0.972 & 0.921 & 0.908 [0.876, 0.940] & 1.298 & 1.279 [1.221, 1.336] \\
    0.9 & 2 & direct    & 0.923 & 0.923 & 0.963 & 0.977 & 0.525 & 0.573 [0.526, 0.625] & 1.292 & 1.422 [1.278, 1.573] \\
        &   & spillover & 0.894 & 0.893 & 0.814 & 0.959 & 0.822 & 0.813 [0.782, 0.845] & 1.396 & 1.393 [1.317, 1.467] \\
    \midrule
    0.6 & 8 & direct    & 0.759 & 0.800 & 0.802 & 0.804 & 0.908 & 0.925 [0.874, 0.976] & 1.039 & 1.072 [1.003, 1.145] \\
        &   & spillover & 0.082 & 0.153 & 0.143 & 0.194 & 0.971 & 0.987 [0.953, 1.022] & 1.099 & 1.011 [0.964, 1.058] \\
    0.9 & 8 & direct    & 0.883 & 0.883 & 0.938 & 0.945 & 0.703 & 0.698 [0.637, 0.762] & 1.077 & 1.117 [1.012, 1.231] \\
        &   & spillover & 0.609 & 0.608 & 0.692 & 0.760 & 0.932 & 0.954 [0.918, 0.990] & 1.175 & 1.108 [1.047, 1.177] \\
    \bottomrule
  \end{tabular}
\end{table}

\begin{figure}[ht]
  \centering
  \begin{tikzpicture}
    \begin{groupplot}[
      group style={group size=2 by 1, horizontal sep=0.35cm, y descriptions at=edge left},
      scale only axis, width=0.3\textwidth, height=0.3\textwidth,
      xmin=0.48, xmax=1.48, ymin=0.48, ymax=1.48,
      xtick={0.6,0.8,1,1.2,1.4}, ytick={0.6,0.8,1,1.2,1.4},
      tick label style={font=\scriptsize, color=inksoft},
      label style={font=\small}, title style={font=\small, yshift=-4pt},
      axis line style={inksoft}, tick style={inksoft},
      xlabel={predicted, $V_{P}$},
    ]
      \nextgroupplot[title={direct effect}, ylabel={Monte Carlo MSE},
        legend style={font=\scriptsize, at={(0.03,0.97)}, anchor=north west, draw=none,
          fill=none, row sep=-2pt}, legend cell align=left]
      \addplot[inksoft, dashed, domain=0.48:1.48, forget plot] {x};
      \addplot[only marks, mark=o, stripesblue, mark size=1.5pt]
        table[x=pred_direct, y=meas_direct, restrict expr to domain={\thisrow{phi}}{0.29:0.31}]
        {\rankingtable};
      \addplot[only marks, mark=square, parityorange, mark size=1.4pt]
        table[x=pred_direct, y=meas_direct, restrict expr to domain={\thisrow{phi}}{0.59:0.61}]
        {\rankingtable};
      \addplot[only marks, mark=triangle, contigaqua, mark size=1.7pt]
        table[x=pred_direct, y=meas_direct, restrict expr to domain={\thisrow{phi}}{0.89:0.91}]
        {\rankingtable};
      \legend{$\varphi = 0.3$, $\varphi = 0.6$, $\varphi = 0.9$}
      \nextgroupplot[title={spillover effect}]
      \addplot[inksoft, dashed, domain=0.48:1.48, forget plot] {x};
      \addplot[only marks, mark=o, stripesblue, mark size=1.5pt]
        table[x=pred_spill, y=meas_spill, restrict expr to domain={\thisrow{phi}}{0.29:0.31}]
        {\rankingtable};
      \addplot[only marks, mark=square, parityorange, mark size=1.4pt]
        table[x=pred_spill, y=meas_spill, restrict expr to domain={\thisrow{phi}}{0.59:0.61}]
        {\rankingtable};
      \addplot[only marks, mark=triangle, contigaqua, mark size=1.7pt]
        table[x=pred_spill, y=meas_spill, restrict expr to domain={\thisrow{phi}}{0.89:0.91}]
        {\rankingtable};
    \end{groupplot}
  \end{tikzpicture}
  \caption{Predicted against Monte Carlo MSE, both relative to the expected random split, one point per
    class of the 462 bisections of $C_{12}$, $g = 2$, 1000 paired panels. Dashed: $y = x$. In each
    colour the leftmost point is parity and the topmost is contiguous blocks.}
  \label{fig:ranking}
\end{figure}
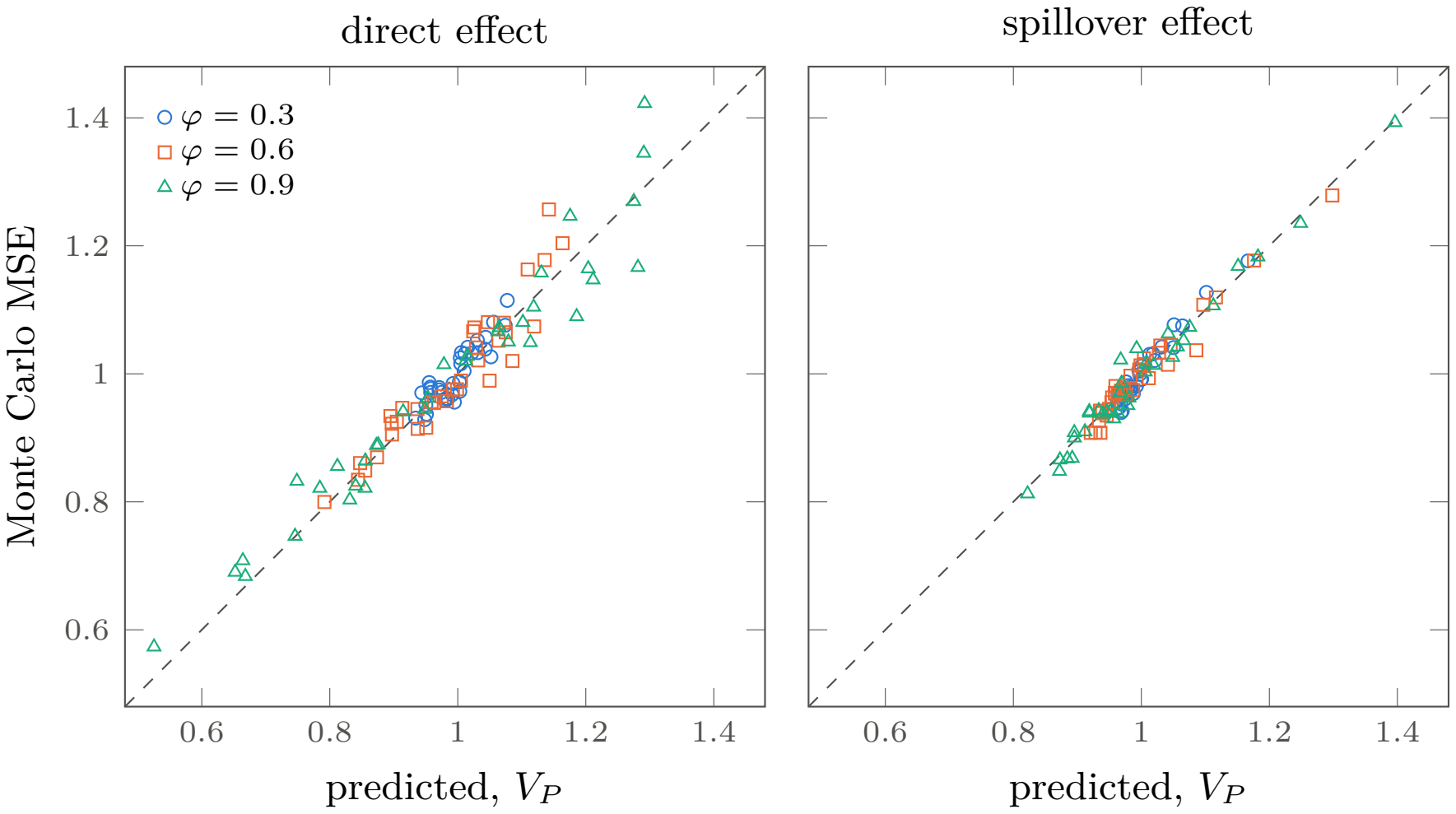

\paragraph{The functional ranks the splits.} At $g = 2$ all four functionals order the MSE
(Table~\ref{tab:ranking}; $\rho_{w}$ $0.74$--$0.94$ for $Q(x)$, $0.86$--$0.96$ with $T$, $0.81$--$0.96$
for the first-order objective and $0.87$--$0.98$ for $V_{P}$). The split $V_{P}$ selects is parity in
every cell; it lowers the MSE against the expected random split by $4$ to $43\%$ ($3$ to $44\%$ on
the $10\,000$-panel run of Table~\ref{tab:gscan}, which extends the same panel seed stream and is
therefore not an independent replication), with every 95\% interval excluding $1$. Parity achieves the
lowest MSE of the $462$ within-cluster splits in four of the six cells at $g = 2$ and lies within
Monte Carlo error of the best in the other two ($0.3\%$ and $1.9\%$ above it); note that beating the
expected random split is distinct from first-place rank stability among near-tied splits under
bootstrap reweighting, which is high at strong persistence ($\varphi = 0.9$) and diffuse at weak
persistence ($\varphi = 0.3$). $V_{P}$'s prediction lies inside the 1000-panel interval in five of
six cells, while on the $10\,000$-panel extension it slightly overstates every reduction, by $0.8$ to
$4.1$ percentage points (Appendix~\ref{app:inference}). Contiguous blocks are the
costliest of the $462$ splits in all six cells, $11$ to $42\%$ above the random split ($12$ to $49\%$
on $10\,000$ panels). At $g = 8$ both
effects shrink: the designed split gains $1$ to $30\%$ and contiguous blocks cost $1$ to $12\%$
($2$ to $28\%$ and $4$ to $16\%$ on $10\,000$ panels). The gain shrinks more slowly than the fold-mean
identity of Theorem~\ref{thm:ceiling} predicts, and as $V_{P}$ predicts: from $g = 2$ to $g = 8$ it
falls to $0.33$ to $0.64$ of itself, against $0.29$ to $0.32$ under fold means
(Appendix~\ref{app:inference}). The weak spillover ranking at $\varphi = 0.6$, $g = 8$ ($\rho_{w} = 0.19$) is
Monte Carlo noise: on $10\,000$ panels $\rho_{w} = 0.90$. Figure~\ref{fig:ranking} shows the ranking at $g = 2$.

\paragraph{Which functional to optimise.} The fold-mean functionals rank almost as well but choose
differently. $Q(x)$ selects stripes everywhere, which measure $0.80$ to $0.99$ of the random split at $g = 2$. With
$T$ the selection is a near-parity split at $\varphi = 0.3$, parity at $0.6$, and stripes at $0.9$,
measured at $0.80$ against parity's $0.57$ on the direct effect;
there the fold-mean weight leaves stripes and parity within $1\%$ of each other, and the smoother's
kernel decides. The first-order objective, which contains the smoother's kernel, selects parity in all
ten cells, as $V_{P}$ does. The practical reading of Proposition~\ref{prop:firstorder}: rank with any of
them, select with one that contains the smoother.

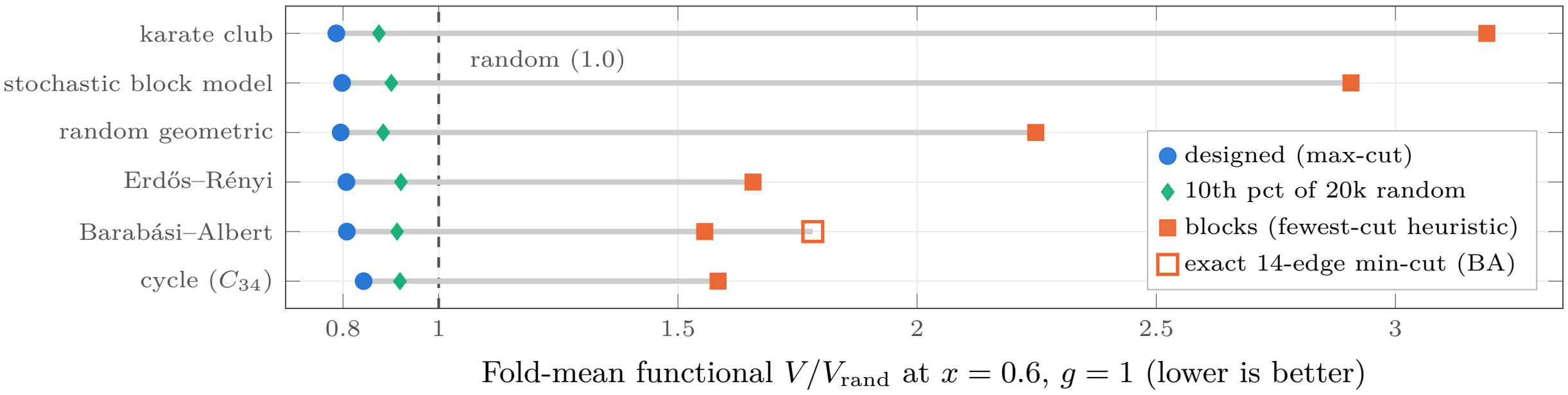
\begin{figure}[htbp]
  \centering
  \begin{tikzpicture}
    \begin{axis}[
      width=0.86\textwidth, height=4.7cm,
      xmin=0.68, xmax=3.35,
      ymin=0.45, ymax=6.55,
      xlabel={Fold-mean functional $V/V_{\mathrm{rand}}$ at $x = 0.6$, $g = 1$ (lower is better)},
      ytick={1,2,3,4,5,6},
      yticklabels={
        {cycle ($C_{34}$)},
        {Barab\'asi--Albert},
        {Erd\H{o}s--R\'enyi},
        {random geometric},
        {stochastic block model},
        {karate club}
      },
      xtick={0.8, 1.0, 1.5, 2.0, 2.5, 3.0},
      grid=major, grid style={black!8},
      axis line style={inksoft}, tick style={inksoft},
      tick label style={font=\scriptsize, color=inksoft},
      label style={font=\small},
      legend style={font=\scriptsize, at={(0.98,0.06)}, anchor=south east, fill=white, fill opacity=0.94, text opacity=1, draw=inksoft!40},
      legend cell align={left},
    ]
      \addplot[inksoft, dashed, line width=0.8pt, forget plot] coordinates {(1.0, 0.45) (1.0, 6.55)};
      \node[font=\scriptsize, text=inksoft, anchor=west] at (axis cs:1.04,5.45) {random ($1.0$)};
      \addplot[gray!40, line width=1.6pt, forget plot] coordinates {(0.843,1) (1.584,1)};
      \addplot[gray!40, line width=1.6pt, forget plot] coordinates {(0.808,2) (1.782,2)};
      \addplot[gray!40, line width=1.6pt, forget plot] coordinates {(0.807,3) (1.657,3)};
      \addplot[gray!40, line width=1.6pt, forget plot] coordinates {(0.795,4) (2.248,4)};
      \addplot[gray!40, line width=1.6pt, forget plot] coordinates {(0.798,5) (2.907,5)};
      \addplot[gray!40, line width=1.6pt, forget plot] coordinates {(0.786,6) (3.191,6)};
      \addplot[only marks, mark=*, mark size=2.4pt, stripesblue]
        coordinates {(0.843,1) (0.808,2) (0.807,3) (0.795,4) (0.798,5) (0.786,6)};
      \addlegendentry{designed (max-cut)}
      \addplot[only marks, mark=diamond*, mark size=2.4pt, contigaqua]
        coordinates {(0.919,1) (0.913,2) (0.921,3) (0.884,4) (0.901,5) (0.875,6)};
      \addlegendentry{10th pct of 20k random}
      \addplot[only marks, mark=square*, mark size=2.3pt, parityorange]
        coordinates {(1.584,1) (1.556,2) (1.657,3) (2.248,4) (2.907,5) (3.191,6)};
      \addlegendentry{blocks (fewest-cut heuristic)}
      \addplot[only marks, mark=square, mark size=2.9pt, line width=1.0pt, parityorange]
        coordinates {(1.782,2)};
      \addlegendentry{exact 14-edge min-cut (BA)}
    \end{axis}
  \end{tikzpicture}
  \caption{Fold-mean plug-in variance $V/V_{\mathrm{rand}}$ across all six $34$-unit graphs of
    Table~\ref{tab:topology} at $x = 0.6$, $g = 1$. On every topology the designed balanced maximum
    cut beats the 10th percentile (and in fact all $20\,000$ draws) of random splits, whereas
    neighbour-keeping fewest-cut splits inflate variance by $1.56\times$ to $3.19\times$. On
    Barab\'asi--Albert, the open square marks the exact $14$-edge minimum bisection ($1.782$) beside
    the $15$-edge local-search heuristic ($1.556$).}
  \label{fig:topologies}
\end{figure}

\begin{figure}[htbp]
  \centering
  \begin{tikzpicture}[scale=0.95]
    \newcommand{\karatecoords}{
      \coordinate (v0) at (-0.96,-0.32); \coordinate (v1) at (-0.36,-0.70);
      \coordinate (v2) at (0.19,-0.36);  \coordinate (v3) at (-0.74,-0.94);
      \coordinate (v4) at (-1.56,0.29);  \coordinate (v5) at (-2.22,0.44);
      \coordinate (v6) at (-1.76,0.85);  \coordinate (v7) at (-0.60,-0.03);
      \coordinate (v8) at (0.60,-0.40);  \coordinate (v9) at (0.84,-1.39);
      \coordinate (v10) at (-2.08,-0.15);\coordinate (v11) at (-2.21,-0.92);
      \coordinate (v12) at (-1.47,-1.44);\coordinate (v13) at (0.08,-0.98);
      \coordinate (v14) at (2.13,0.67);  \coordinate (v15) at (1.69,-1.22);
      \coordinate (v16) at (-2.60,1.21); \coordinate (v17) at (-0.76,-1.55);
      \coordinate (v18) at (2.54,0.28);  \coordinate (v19) at (-0.04,0.10);
      \coordinate (v20) at (2.60,-0.35); \coordinate (v21) at (-1.42,-0.80);
      \coordinate (v22) at (2.00,-0.78); \coordinate (v23) at (1.58,0.70);
      \coordinate (v24) at (0.48,1.55);  \coordinate (v25) at (1.12,1.53);
      \coordinate (v26) at (2.56,-0.96); \coordinate (v27) at (0.93,0.74);
      \coordinate (v28) at (0.80,0.17);  \coordinate (v29) at (2.12,-0.11);
      \coordinate (v30) at (0.89,-0.83); \coordinate (v31) at (0.43,0.60);
      \coordinate (v32) at (1.56,-0.05); \coordinate (v33) at (1.34,-0.31);
    }
    \begin{scope}[xshift=-3.65cm]
      \karatecoords
      \node[font=\small, anchor=south] at (0, 1.82)
        {designed ($V_{P}$): 50/78 edges cut, MSE $0.823$};
      \foreach \u/\v in {
        0/1,0/2,0/6,0/7,0/10,0/11,0/12,1/2,1/7,1/30,2/7,2/32,
        3/13,6/16,14/32,14/33,20/32,20/33,23/25,23/32,23/33,24/27,24/31,26/33,
        28/31,30/32,30/33,32/33}{
        \draw[inksoft!70, line width=0.55pt] (v\u) -- (v\v);
      }
      \foreach \u/\v in {
        0/3,0/4,0/5,0/8,0/13,0/17,0/19,0/21,0/31,1/3,1/13,1/17,
        1/19,1/21,2/3,2/8,2/9,2/13,2/27,2/28,3/7,3/12,4/6,4/10,
        5/6,5/10,5/16,8/30,8/32,8/33,9/33,13/33,15/32,15/33,18/32,18/33,
        19/33,22/32,22/33,23/27,23/29,24/25,25/31,26/29,27/33,28/33,29/32,29/33,
        31/32,31/33}{
        \draw[stripesblue!55, line width=0.5pt] (v\u) -- (v\v);
      }
      \foreach \u in {0,1,2,6,7,10,11,12,14,16,20,23,25,26,30,32,33}{
        \filldraw[fill=white, draw=ink, line width=0.75pt] (v\u) circle (3.2pt);
      }
      \foreach \u in {3,4,5,8,9,13,15,17,18,19,21,22,24,27,28,29,31}{
        \filldraw[fill=parityorange, draw=ink, line width=0.6pt] (v\u) circle (3.2pt);
      }
    \end{scope}

    \begin{scope}[xshift=3.65cm]
      \karatecoords
      \node[font=\small, anchor=south] at (0, 1.82)
        {blocks (fewest cut): 10/78 edges cut, MSE $2.359$};
      \foreach \u/\v in {
        0/1,0/2,0/3,0/4,0/5,0/6,0/7,0/10,0/11,0/12,0/13,0/17,0/19,0/21,
        1/2,1/3,1/7,1/13,1/17,1/19,1/21,2/3,2/7,2/9,2/13,
        3/7,3/12,3/13,4/6,4/10,5/6,5/10,5/16,6/16,
        8/30,8/32,8/33,14/32,14/33,15/32,15/33,18/32,18/33,20/32,20/33,
        22/32,22/33,23/25,23/27,23/29,23/32,23/33,24/25,24/27,24/31,25/31,
        26/29,26/33,27/33,28/31,28/33,29/32,29/33,30/32,30/33,31/32,31/33,32/33}{
        \draw[inksoft!70, line width=0.55pt] (v\u) -- (v\v);
      }
      \foreach \u/\v in {
        0/8,0/31,1/30,2/8,2/27,2/28,2/32,9/33,13/33,19/33}{
        \draw[stripesblue!85, line width=0.85pt] (v\u) -- (v\v);
      }
      \foreach \u in {0,1,2,3,4,5,6,7,9,10,11,12,13,16,17,19,21}{
        \filldraw[fill=white, draw=ink, line width=0.75pt] (v\u) circle (3.2pt);
      }
      \foreach \u in {8,14,15,18,20,22,23,24,25,26,27,28,29,30,31,32,33}{
        \filldraw[fill=parityorange, draw=ink, line width=0.6pt] (v\u) circle (3.2pt);
      }
    \end{scope}

    \node[font=\scriptsize, anchor=north, color=inksoft] at (0, -1.78) {%
      \tikz[baseline=-0.5ex]{\filldraw[fill=white,draw=ink,line width=0.7pt] (0,0) circle (2.6pt);}\ fold 0 \quad
      \tikz[baseline=-0.5ex]{\filldraw[fill=parityorange,draw=ink,line width=0.6pt] (0,0) circle (2.6pt);}\ fold 1 \quad
      \tikz[baseline=-0.5ex]{\draw[stripesblue!80,line width=0.8pt] (0,0) -- (0.45,0);}\ cut edge (across folds) \quad
      \tikz[baseline=-0.5ex]{\draw[inksoft!70,line width=0.6pt] (0,0) -- (0.45,0);}\ same-fold edge};
  \end{tikzpicture}
  \caption{Zachary's karate club network ($n = 34$, $78$ edges; direct effect, $g = 1$, $\varphi = 0.9$,
    Table~\ref{tab:irregular}). Left: the balanced split selected by $V_{P}$ separates neighbours
    across folds ($50/78$ edges cut) and reduces MSE to $0.823$ $[0.787, 0.860]$ of the expected
    random split. Right: the fewest-cut-edges balanced split keeps the two social factions together
    ($10/78$ edges cut) and inflates MSE to $2.359$ $[2.171, 2.560]$---nearly three times higher.}
  \label{fig:karate}
\end{figure}
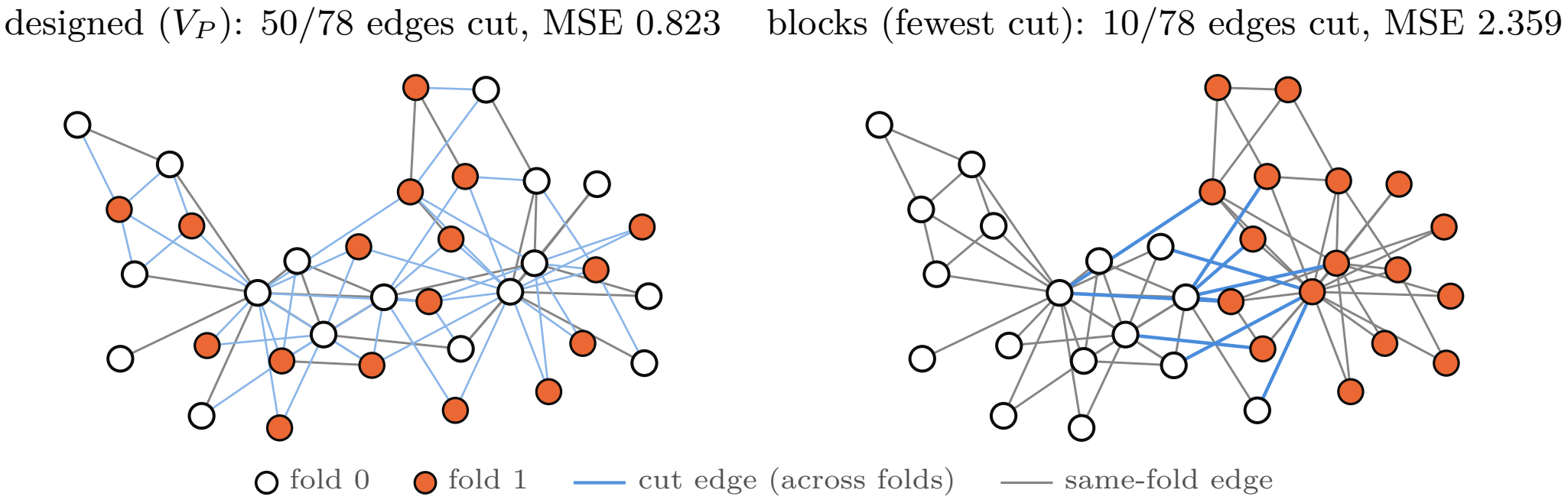

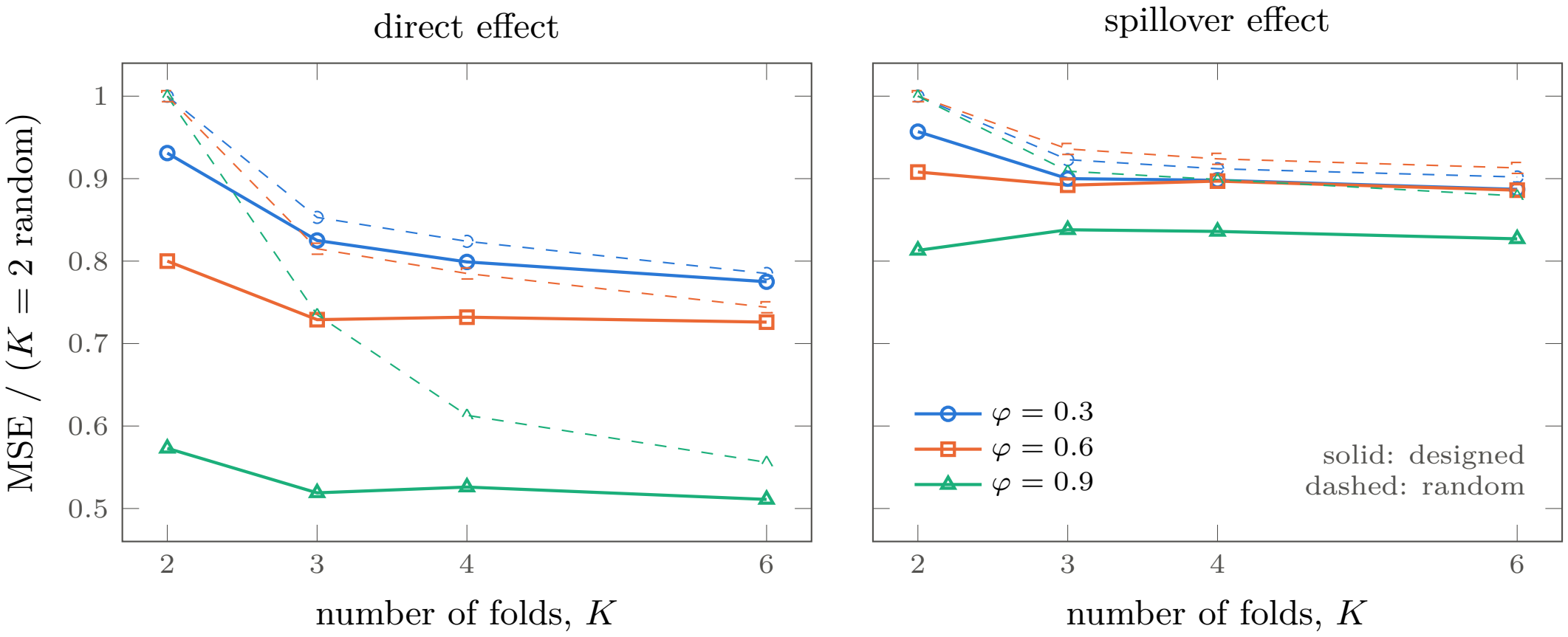
\begin{figure}[htbp]
  \centering
  \begin{tikzpicture}
    \begin{groupplot}[
      group style={group size=2 by 1, horizontal sep=0.55cm, y descriptions at=edge left},
      scale only axis, width=0.36\textwidth, height=0.25\textwidth,
      xmin=1.7, xmax=6.3, ymin=0.46, ymax=1.04,
      xtick={2,3,4,6}, ytick={0.5,0.6,0.7,0.8,0.9,1.0},
      tick label style={font=\scriptsize, color=inksoft},
      label style={font=\small}, title style={font=\small, yshift=-3pt},
      axis line style={inksoft}, tick style={inksoft},
      xlabel={number of folds, $K$},
    ]
      \nextgroupplot[title={direct effect}, ylabel={MSE / ($K = 2$ random)}]
      \addplot[stripesblue, thick, mark=o, mark size=1.7pt]
        coordinates {(2,0.931) (3,0.825) (4,0.799) (6,0.775)};
      \addplot[stripesblue, dashed, mark=o, mark size=1.5pt]
        coordinates {(2,1.000) (3,0.853) (4,0.824) (6,0.785)};
      \addplot[parityorange, thick, mark=square, mark size=1.6pt]
        coordinates {(2,0.800) (3,0.729) (4,0.732) (6,0.726)};
      \addplot[parityorange, dashed, mark=square, mark size=1.4pt]
        coordinates {(2,1.000) (3,0.815) (4,0.785) (6,0.744)};
      \addplot[contigaqua, thick, mark=triangle, mark size=1.9pt]
        coordinates {(2,0.573) (3,0.519) (4,0.526) (6,0.511)};
      \addplot[contigaqua, dashed, mark=triangle, mark size=1.6pt]
        coordinates {(2,1.000) (3,0.735) (4,0.613) (6,0.556)};

      \nextgroupplot[title={spillover effect},
        legend style={font=\scriptsize, at={(0.04,0.06)}, anchor=south west, draw=none,
          fill=none, row sep=-1pt},
        legend cell align=left]
      \addplot[stripesblue, thick, mark=o, mark size=1.7pt]
        coordinates {(2,0.957) (3,0.900) (4,0.898) (6,0.887)};
      \addlegendentry{$\varphi = 0.3$}
      \addplot[stripesblue, dashed, mark=o, mark size=1.5pt, forget plot]
        coordinates {(2,1.000) (3,0.923) (4,0.912) (6,0.902)};
      \addplot[parityorange, thick, mark=square, mark size=1.6pt]
        coordinates {(2,0.908) (3,0.892) (4,0.897) (6,0.886)};
      \addlegendentry{$\varphi = 0.6$}
      \addplot[parityorange, dashed, mark=square, mark size=1.4pt, forget plot]
        coordinates {(2,1.000) (3,0.936) (4,0.924) (6,0.913)};
      \addplot[contigaqua, thick, mark=triangle, mark size=1.9pt]
        coordinates {(2,0.813) (3,0.838) (4,0.836) (6,0.827)};
      \addlegendentry{$\varphi = 0.9$}
      \addplot[contigaqua, dashed, mark=triangle, mark size=1.6pt, forget plot]
        coordinates {(2,1.000) (3,0.909) (4,0.899) (6,0.879)};
      \node[font=\scriptsize, color=inksoft, anchor=south east] at (axis cs:6.15,0.50)
        {\parbox{2.2cm}{\raggedleft solid: designed\\ dashed: random}};
    \end{groupplot}
  \end{tikzpicture}
  \caption{MSE relative to the $K = 2$ expected random split as a function of fold count $K$ on
    $C_{12}$, $g = 2$ (Table~\ref{tab:foldcount}, Appendix~\ref{app:experiments}). Increasing $K$
    reduces baseline variance for random splits (dashed), while designed folds (solid) remain lower
    at every $K$.}
  \label{fig:foldcount}
\end{figure}

\paragraph{Beyond the cycle and beyond two folds.} Table~\ref{tab:topology} and
Figure~\ref{fig:topologies} move to six graphs on $34$ units (Appendix~\ref{app:experiments}), among
them the real social network topology of Zachary's karate club \parencite{zachary1977}. On every graph
and at every $x \in \{0.3, 0.6, 0.9\}$ the designed split (the exact program on the cycle, elsewhere a
spectral heuristic with swaps certified within $0.2$--$2.2\%$ of the optimum) has a smaller fold-mean
functional $Q(x)$ than all $20\,000$ sampled random splits. Conversely, the local-search fewest-cut-edges
baseline (``blocks'', keeping neighbours together off the cycle) has $1.34$ to $4.31$ times the
expected random split's $Q(x)$ at $g = 1$ over the three values of $x$; exhaustive enumeration of all
$\frac{1}{2}\binom{34}{17} \approx 1.17\times 10^{9}$ bisections confirms that this local search hits
the exact minimum bisection on five of the six graphs, while on Barab\'asi--Albert it cuts $15$ edges
against the exact minimum of $14$, whose true minimum-cut bisection raises $V/V_{\mathrm{rand}}$
further to $1.492$, $1.782$ and $2.234$ at $x = 0.3, 0.6, 0.9$ ($g = 1$; $1.085$ at $g = 8, x = 0.6$).
These are payoffs of the fold-mean functional, not of the estimator. On the karate network ($g = 1, 2$;
real topology with synthetic treatments and outcomes) and the Erd\H{o}s--R\'enyi graph ($g = 2$;
Table~\ref{tab:irregular}, with the karate partitions visualised in Figure~\ref{fig:karate}) the
estimator confirms their direction but not their size: $V_{P}$'s split (optimised per target effect)
measures $0.82$ to $1.00$ of the random split's MSE, below one in $17$ of $18$ cells (with individual
intervals spanning $1$ at weak persistence) and within $0.034$ of $V_{P}$'s prediction, the
fewest-cut-edges split $1.01$ to $2.36$, and $Q(x)$'s design $0.83$ to $0.98$ (direct) where $Q(x)$
predicts $0.74$ to $0.91$. More folds shrink both the relative gain and the cost of blocks
(Table~\ref{tab:topology}, bottom), while lowering baseline MSE for every split
(Figure~\ref{fig:foldcount}; Table~\ref{tab:foldcount}, Appendix~\ref{app:experiments}).

\begin{table}[htbp]
  \caption{The fold-mean functional with $Q(x)$ relative to the expected random split. Top: at
    $x = 0.6$ on six 34-unit graphs: the designed split, the 10th percentile of 20\,000 random splits,
    and the local-search fewest-cut-edges baseline (blocks; exact minimum bisection on five of six
    graphs; $^{*}$on Barab\'asi--Albert the heuristic cuts $15$ edges, whereas the exact $14$-edge
    minimum bisection gives $1.782$ at $g = 1$ and $1.085$ at $g = 8$). Bottom: the fold count at $x = 0.6$, $g = 2$:
    the slope $w = K(r^{4}-1)$ of Theorem~\ref{thm:ceiling}, the optimum and contiguous blocks on
    $C_{12}$ by enumeration ($K = 5$, $10$ do not divide $12$), and contiguous blocks on $C_{60}$.}
  \label{tab:topology}
  \centering
  \footnotesize
  \setlength{\tabcolsep}{1.8pt}
  \begin{tabular}{lrrrrrr}
    \toprule
    & \multicolumn{3}{c}{$g = 1$} & \multicolumn{3}{c}{$g = 8$} \\
    \cmidrule(lr){2-4}\cmidrule(lr){5-7}
    graph & design & p10 & blocks & design & p10 & blocks \\
    \midrule
    cycle         & 0.843 & 0.919 & 1.584 & 0.975 & 0.987 & 1.093 \\
    karate club   & 0.786 & 0.875 & 3.191 & 0.979 & 0.988 & 1.215 \\
    Barab\'asi--Albert$^{*}$ & 0.808 & 0.913 & 1.556 & 0.979 & 0.991 & 1.060 \\
    Erd\H{o}s--R\'enyi & 0.807 & 0.921 & 1.657 & 0.978 & 0.991 & 1.074 \\
    block model   & 0.798 & 0.901 & 2.907 & 0.975 & 0.988 & 1.239 \\
    geometric     & 0.795 & 0.884 & 2.248 & 0.970 & 0.983 & 1.183 \\
    \midrule
    $K$ & 2 & 3 & 4 & 5 & 6 & 10 \\
    \midrule
    $w$ & 30 & 12.2 & 8.64 & 7.21 & 6.44 & 5.24 \\
    $C_{12}$ design & 0.844 & 0.872 & 0.918 & -- & 0.950 & -- \\
    $C_{12}$ blocks & 1.480 & 1.265 & 1.172 & -- & 1.081 & -- \\
    $C_{60}$ blocks & 1.218 & 1.123 & 1.096 & 1.083 & 1.075 & 1.057 \\
    \bottomrule
  \end{tabular}
\end{table}

\begin{table}[htbp]
  \caption{The estimator of \S\ref{sec:empirics} on 34-unit graphs of Table~\ref{tab:topology}, $K = 2$,
    $2000$ paired panels: MSE relative to the expected random split. $V_{P}$ design: the split a swap
    descent of $V_{P}$ selects for each effect, its prediction by $V_{P}$ on $20$ feature draws
    independent of those the descent used, and the measurement with a 95\% paired bootstrap interval.
    Blocks: the fewest-cut-edges split, measured (direct, spillover). $Q(x)$ design: the split of
    Table~\ref{tab:topology}, $Q(x)$'s ratio (a payoff of the fold-mean functional) and the measured
    direct-effect ratio.}
  \label{tab:irregular}
  \centering
  \small
  \setlength{\tabcolsep}{3pt}
  \begin{tabular}{lrrrlrlcrr}
    \toprule
    & & & \multicolumn{2}{c}{$V_{P}$ design, direct} & \multicolumn{2}{c}{$V_{P}$ design, spillover} & blocks & \multicolumn{2}{c}{$Q(x)$ design} \\
    \cmidrule(lr){4-5}\cmidrule(lr){6-7}\cmidrule(lr){9-10}
    graph & $g$ & $\varphi$ & predicted & measured [95\% CI] & predicted & measured [95\% CI] & measured & $Q(x)$ & measured \\
    \midrule
    karate club & 1 & 0.3 & 0.964 & 0.931 $[0.906,\,0.959]$ & 0.991 & 0.990 $[0.980,\,1.000]$ & 1.34, 1.12 & 0.807 & 0.951 \\
    karate club & 1 & 0.6 & 0.931 & 0.915 $[0.887,\,0.943]$ & 0.977 & 0.980 $[0.970,\,0.991]$ & 1.67, 1.20 & 0.786 & 0.927 \\
    karate club & 1 & 0.9 & 0.825 & 0.823 $[0.787,\,0.860]$ & 0.955 & 0.951 $[0.937,\,0.965]$ & 2.36, 1.76 & 0.741 & 0.832 \\
    karate club & 2 & 0.3 & 0.981 & 0.994 $[0.972,\,1.016]$ & 0.995 & 0.997 $[0.990,\,1.005]$ & 1.25, 1.10 & 0.909 & 0.975 \\
    karate club & 2 & 0.6 & 0.963 & 0.933 $[0.911,\,0.956]$ & 0.994 & 0.994 $[0.987,\,1.001]$ & 1.43, 1.15 & 0.908 & 0.940 \\
    karate club & 2 & 0.9 & 0.866 & 0.900 $[0.865,\,0.935]$ & 0.978 & 0.987 $[0.977,\,0.997]$ & 1.89, 1.30 & 0.901 & 0.877 \\
    Erd\H{o}s--R\'enyi & 2 & 0.3 & 0.974 & 0.970 $[0.946,\,0.995]$ & 0.990 & 1.003 $[0.994,\,1.013]$ & 1.06, 1.01 & 0.914 & 0.984 \\
    Erd\H{o}s--R\'enyi & 2 & 0.6 & 0.945 & 0.947 $[0.923,\,0.972]$ & 0.989 & 0.987 $[0.979,\,0.995]$ & 1.11, 1.02 & 0.909 & 0.980 \\
    Erd\H{o}s--R\'enyi & 2 & 0.9 & 0.852 & 0.860 $[0.826,\,0.894]$ & 0.969 & 0.976 $[0.963,\,0.987]$ & 1.26, 1.08 & 0.894 & 0.898 \\
    \bottomrule
  \end{tabular}
\end{table}

\paragraph{Three folds.} Over all $5775$ balanced 3-partitions of $C_{12}$ ($\varphi = 0.6$, $g = 2$),
$V_{P}$ ranks the MSE with $\rho_{w} = 0.91$ (direct) and $0.88$ (spillover) and selects the
period-three split $(012)^{4}$, at $0.874$ and $0.953$ of the random split, both intervals below $1$:
smaller gains than parity's at $K = 2$, as Table~\ref{tab:topology} predicts, but a lower MSE, $0.912$
$[0.853, 0.976]$ and $0.983$ $[0.946, 1.020]$ of parity's (Table~\ref{tab:foldcount}). Contiguous blocks are
the worst (Appendix~\ref{app:experiments}; Table~\ref{tab:robust} there collects this section's
robustness checks under one rank convention).

\begin{figure}[htbp]
  \centering
  \begin{tikzpicture}
    \begin{groupplot}[
      group style={group size=2 by 1, horizontal sep=1.25cm},
      width=0.45\textwidth, height=4.6cm,
      xmin=0.22, xmax=0.98,
      xtick={0.3, 0.6, 0.9},
      xlabel={AR(1) persistence $\varphi$},
      grid=major, grid style={black!8},
      axis line style={inksoft}, tick style={inksoft},
      tick label style={font=\scriptsize, color=inksoft},
      label style={font=\small},
      title style={font=\small, yshift=-3pt},
      error bars/y dir=both,
      error bars/y explicit,
      error bars/error bar style={line width=0.55pt},
    ]
      \nextgroupplot[
        title={Direct effect ($g = 2$, $1000$ panels)},
        ylabel={MSE relative to learner's own random split},
        ymin=0.48, ymax=1.62,
        legend to name=learnerslegend,
        legend columns=3,
        legend style={font=\scriptsize, draw=inksoft!40, fill=white, column sep=8pt},
        legend cell align={left},
      ]
        \addplot[inksoft, dashed, line width=0.7pt, forget plot] coordinates {(0.22,1.0) (0.98,1.0)};
        \addplot[stripesblue, thick, mark=*, mark size=1.9pt] coordinates {
          (0.28,0.931) += (0,0.052) -= (0,0.052)
          (0.58,0.800) += (0,0.045) -= (0,0.047)
          (0.88,0.573) += (0,0.052) -= (0,0.047)
        };
        \addlegendentry{ridge, parity}
        \addplot[stripesblue, densely dashed, thick, mark=o, mark size=1.9pt] coordinates {
          (0.28,1.115) += (0,0.064) -= (0,0.060)
          (0.58,1.257) += (0,0.072) -= (0,0.069)
          (0.88,1.422) += (0,0.151) -= (0,0.144)
        };
        \addlegendentry{ridge, blocks}
        \addplot[contigaqua, thick, mark=triangle*, mark size=2.1pt] coordinates {
          (0.30,0.935) += (0,0.054) -= (0,0.051)
          (0.60,0.823) += (0,0.049) -= (0,0.049)
          (0.90,0.606) += (0,0.050) -= (0,0.046)
        };
        \addlegendentry{forest, parity}
        \addplot[contigaqua, densely dashed, thick, mark=triangle, mark size=2.1pt] coordinates {
          (0.30,1.079) += (0,0.059) -= (0,0.059)
          (0.60,1.198) += (0,0.068) -= (0,0.063)
          (0.90,1.344) += (0,0.133) -= (0,0.122)
        };
        \addlegendentry{forest, blocks}
        \addplot[parityorange, thick, mark=square*, mark size=1.8pt] coordinates {
          (0.32,0.946) += (0,0.082) -= (0,0.072)
          (0.62,0.903) += (0,0.071) -= (0,0.067)
          (0.92,0.705) += (0,0.066) -= (0,0.062)
        };
        \addlegendentry{GNN, parity}
        \addplot[parityorange, densely dashed, thick, mark=square, mark size=1.8pt] coordinates {
          (0.32,0.987) += (0,0.070) -= (0,0.069)
          (0.62,1.120) += (0,0.085) -= (0,0.079)
          (0.92,1.233) += (0,0.101) -= (0,0.096)
        };
        \addlegendentry{GNN, blocks}

      \nextgroupplot[
        title={Spillover effect ($g = 2$, $1000$ panels)},
        ymin=0.72, ymax=1.54,
      ]
        \addplot[inksoft, dashed, line width=0.7pt, forget plot] coordinates {(0.22,1.0) (0.98,1.0)};
        \addplot[stripesblue, thick, mark=*, mark size=1.9pt] coordinates {
          (0.28,0.957) += (0,0.038) -= (0,0.038)
          (0.58,0.908) += (0,0.032) -= (0,0.032)
          (0.88,0.813) += (0,0.032) -= (0,0.031)
        };
        \addplot[stripesblue, densely dashed, thick, mark=o, mark size=1.9pt] coordinates {
          (0.28,1.176) += (0,0.052) -= (0,0.052)
          (0.58,1.279) += (0,0.057) -= (0,0.058)
          (0.88,1.393) += (0,0.074) -= (0,0.076)
        };
        \addplot[contigaqua, thick, mark=triangle*, mark size=2.1pt] coordinates {
          (0.30,0.961) += (0,0.036) -= (0,0.038)
          (0.60,0.912) += (0,0.033) -= (0,0.033)
          (0.90,0.838) += (0,0.031) -= (0,0.030)
        };
        \addplot[contigaqua, densely dashed, thick, mark=triangle, mark size=2.1pt] coordinates {
          (0.30,1.184) += (0,0.052) -= (0,0.054)
          (0.60,1.281) += (0,0.058) -= (0,0.059)
          (0.90,1.421) += (0,0.078) -= (0,0.076)
        };
        \addplot[parityorange, thick, mark=square*, mark size=1.8pt] coordinates {
          (0.32,1.046) += (0,0.068) -= (0,0.067)
          (0.62,1.032) += (0,0.070) -= (0,0.068)
          (0.92,0.875) += (0,0.045) -= (0,0.041)
        };
        \addplot[parityorange, densely dashed, thick, mark=square, mark size=1.8pt] coordinates {
          (0.32,1.124) += (0,0.067) -= (0,0.065)
          (0.62,1.274) += (0,0.075) -= (0,0.076)
          (0.92,1.361) += (0,0.075) -= (0,0.074)
        };
    \end{groupplot}
  \end{tikzpicture}
  \par\vspace{4pt}\pgfplotslegendfromname{learnerslegend}
  \caption{Transfer across nuisance learners on $C_{12}$ ($g = 2$, $1000$ paired panels; exact values in
    Table~\ref{tab:learners}). Solid lines: designed split (parity, selected by ridge $V_{P}$);
    dashed lines: contiguous blocks; bars: 95\% paired bootstrap intervals, slightly jittered in
    $\varphi$ for legibility. Random forests track ridge closely across all $\varphi$, whereas the
    overfitting graph network (GNN) matches the pattern only at strong persistence ($\varphi = 0.9$)
    and is statistically indistinguishable from random on spillover at $\varphi = 0.3, 0.6$.}
  \label{fig:learners}
\end{figure}
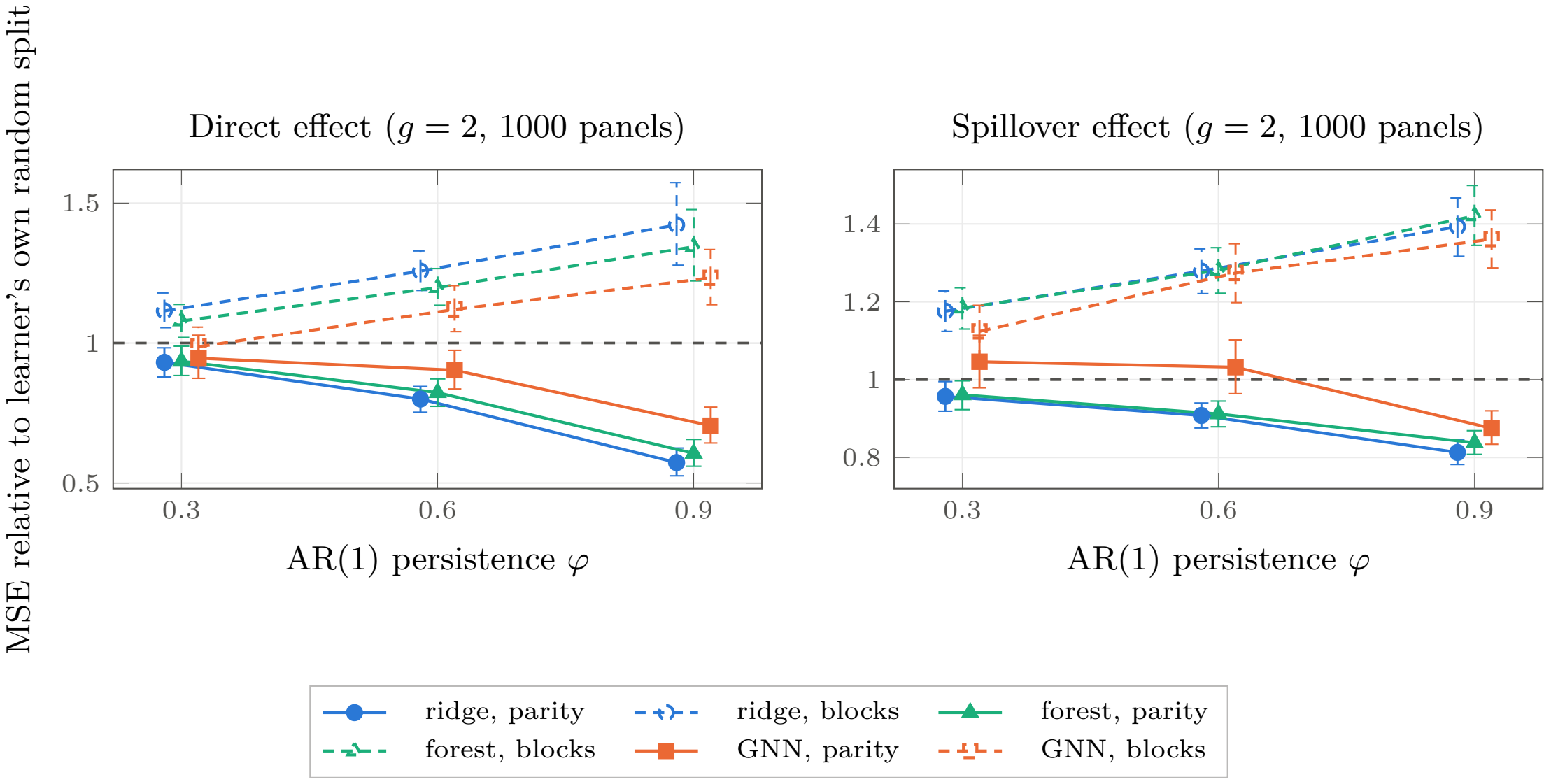

\paragraph{Learned nuisances.} The functionals assume a linear smoother, so we replace ridge in all
three nuisances by a random forest on the same covariates and by a message-passing graph network on
the raw ones, keeping the panels, the splits and $V_{P}$ built from the ridge smoother
(Figure~\ref{fig:learners}; Appendix~\ref{app:experiments}, Table~\ref{tab:learners}). The forest
transfers cleanly from ridge: $\rho_{w}$ is $0.76$ to $0.97$ and parity lowers the MSE below the
learner's own random split in all six cells ($0.606$ to $0.961$). The graph network overfits and
retains the gain at strong persistence ($\varphi = 0.9$: $\rho_{w} = 0.87$ and $0.92$, parity MSE
$0.705$ and $0.875$), but not at weak or moderate persistence ($\varphi = 0.3$: $\rho_{w} = 0.34$ and
$0.54$, with spillover parity ratios $1.046$ and $1.032$ at $\varphi = 0.3, 0.6$, both 95\% intervals
spanning $1$). Over the twelve learned cells the number of cut edges correlates negatively with the
variance in all twelve and with the absolute bias in eleven: separating neighbours did not trade
variance for bias. These nonlinear comparisons are empirical transfer checks of the ridge-built
design criterion rather than theoretical optimality guarantees, and our coverage analysis below
evaluates the linear ridge estimator rather than nonlinear learners (\S\ref{sec:discussion}).

\paragraph{Misspecified and estimated inputs.} The functionals take the model's second moments as
known. Rebuilt with a wrong persistence, lag or spillover scale ($69$ wrong inputs per effect at
$g = 2$), $V_{P}$ still selects a split that beats the expected random split in $136$ of $138$ cells,
$3\%$ worse in the other two, at a median $0\%$ and at most $13\%$ above the best split's MSE.
Estimated by moment matching on an independent pilot panel and frozen, as Lemma~\ref{lem:valid}
asks, $V_{P}$ at the estimated inputs selects splits with an MSE of $0.59$ to $0.96$ of the random split's, every interval
below $1$, at most $2.7\%$ above the true inputs' choice. Estimated on the same panel, which lets
the folds depend on its outcomes, they give $0.59$ to $0.94$. Every class of splits
and both procedures have a mean error within $1.7$ standard errors of zero
(Appendix~\ref{app:experiments}).

\paragraph{What practitioners reach for.} Hop-one neighbour exclusion, a lighter variant
of \textcite{emmenegger2025}, raises the MSE on $C_{12}$ at $g = 2$ by $67\%$ and cannot run at $K = 2$
on a $3\times4$ torus or a random cubic graph, where the test fold's neighbourhood empties the
training fold. A split of random rows, which puts a unit's periods on both sides, is not
distinguishable from random units over $120$ draws (Appendix~\ref{app:experiments}), but ranks
first over $20$ seeds of the companion benchmark (\S\ref{sec:discussion}).

\paragraph{Without cross-fitting.} Lemma~\ref{lem:valid} asks only that the smoother be a function
of $(X, G, \Fp)$, not that it be cross-fitted, so the ridge smoother fitted and evaluated on the
whole panel is valid here as well. That estimator is DML without cross-fitting under neighbourhood
stability, which \textcite{neighbourhoodstability2025} verify for ridge, and, the moment being linear
and exactly identified, the cross-fit-free debiased GMM estimator of \textcite{chenchiang2026}. On the
panels of Table~\ref{tab:ranking} its MSE is $0.450$ to $0.866$ of the expected random split's at
$g = 2$ and $0.611$ to $0.959$ at $g = 8$, and $0.785$ to $0.972$ of parity's, every interval below
one, and $0.785$ to $0.979$ of the MSE of the class that is best after the fact; Lemma~\ref{lem:valid}'s intervals cover $94.0$ to $96.0\%$, and its mean error is within $1.5$
standard errors of zero (Table~\ref{tab:crossfitfree}, Appendix~\ref{app:experiments}). This is the
outcome the comparison was set up to detect, and it narrows the claim: the designed split is the
best split \emph{among cross-fitted estimators}, and for a fixed-penalty linear smoother on a few
features the estimator without cross-fitting is better still. The case for cross-fitting rests on
learners that fit their own rows too closely, such as the forest and the network above, which this
comparison does not cover. Nor is the order fixed for linear smoothers: in the closed-form
linear-Gaussian cell of Appendix~\ref{app:experiments}, period means on the whole panel beat the
fold-mean optimum at $\varphi = 0.3$ and $0.6$ but not at $\varphi = 0.9$, where their plug-in
variance is $1.148$ of the optimum's at $g = 2$ and $1.039$ at $g = 8$. The cluster-robust interval of \textcite{chenchiang2026} needs many
clusters: it covers $49.3$ to $59.0\%$ at $g = 2$ and $86.0$ to $89.5\%$ at $g = 8$.

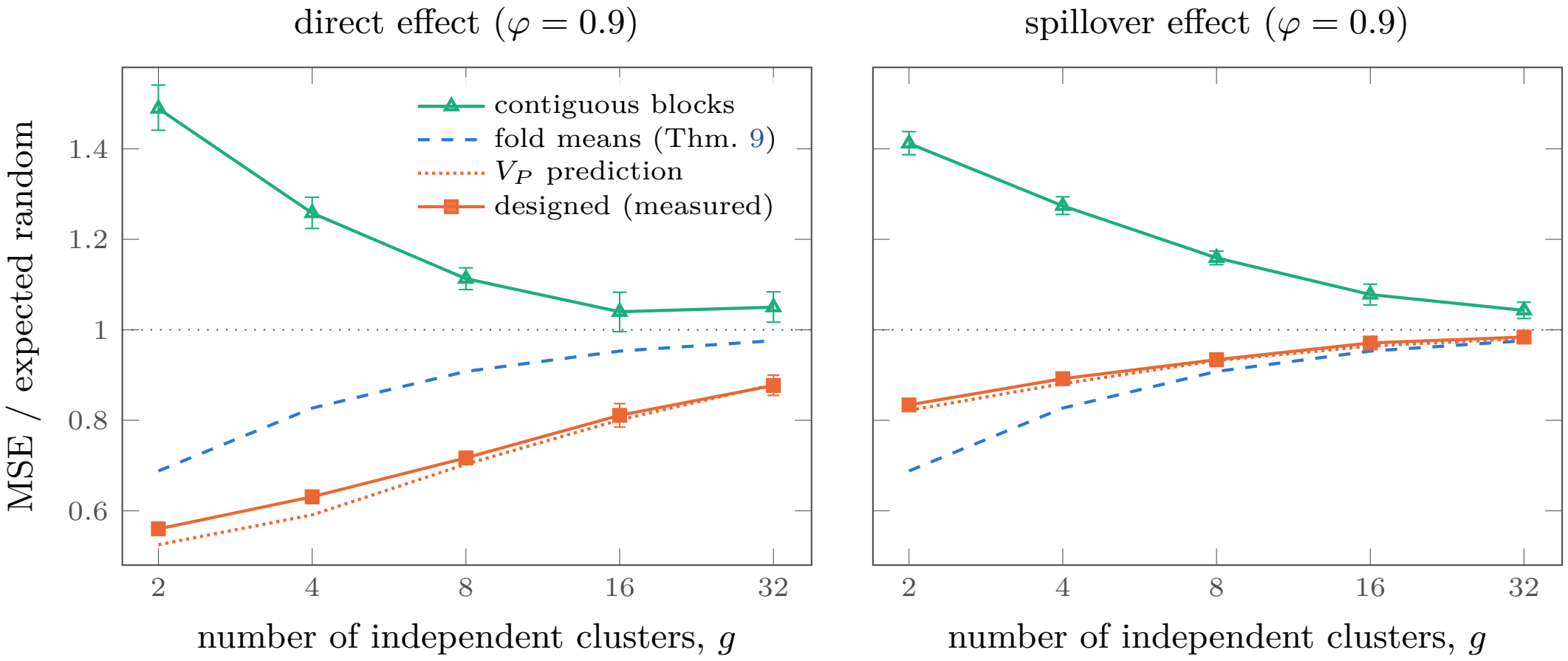
\begin{figure}[htbp]
  \centering
  \begin{tikzpicture}
    \begin{groupplot}[
      group style={group size=2 by 1, horizontal sep=0.55cm, y descriptions at=edge left},
      scale only axis, width=0.36\textwidth, height=0.26\textwidth,
      xmode=log, log basis x=2,
      xmin=1.7, xmax=38, ymin=0.48, ymax=1.58,
      xtick={2,4,8,16,32}, xticklabels={2,4,8,16,32},
      ytick={0.6,0.8,1.0,1.2,1.4},
      tick label style={font=\scriptsize, color=inksoft},
      label style={font=\small}, title style={font=\small, yshift=-3pt},
      axis line style={inksoft}, tick style={inksoft},
      xlabel={number of independent clusters, $g$},
    ]
      \nextgroupplot[title={direct effect ($\varphi = 0.9$)}, ylabel={MSE / expected random},
        legend style={font=\scriptsize, at={(0.98,0.98)}, anchor=north east, draw=none,
          fill=white, fill opacity=0.85, text opacity=1, row sep=-2pt},
        legend cell align=left]
      \addplot[inksoft, dotted, domain=1.7:38, forget plot] {1};
      \addplot[contigaqua, thick, mark=triangle, mark size=1.8pt,
        error bars/.cd, y dir=both, y explicit]
        coordinates {
          (2, 1.489) += (0,0.052) -= (0,0.048)
          (4, 1.258) += (0,0.035) -= (0,0.034)
          (8, 1.113) += (0,0.024) -= (0,0.024)
          (16, 1.040) += (0,0.043) -= (0,0.044)
          (32, 1.050) += (0,0.034) -= (0,0.033)
        };
      \addlegendentry{contiguous blocks}
      \addplot[stripesblue, dashed, thick, mark=none]
        coordinates {(2,0.688) (4,0.827) (8,0.908) (16,0.953) (32,0.976)};
      \addlegendentry{fold means (Thm.~\ref{thm:ceiling})}
      \addplot[parityorange, densely dotted, thick, mark=none]
        coordinates {(2,0.525) (4,0.591) (8,0.703) (16,0.801) (32,0.879)};
      \addlegendentry{$V_{P}$ prediction}
      \addplot[parityorange, thick, mark=square*, mark size=1.5pt,
        error bars/.cd, y dir=both, y explicit]
        coordinates {
          (2, 0.560) += (0,0.015) -= (0,0.014)
          (4, 0.631) += (0,0.014) -= (0,0.015)
          (8, 0.717) += (0,0.014) -= (0,0.013)
          (16, 0.811) += (0,0.026) -= (0,0.026)
          (32, 0.877) += (0,0.023) -= (0,0.022)
        };
      \addlegendentry{designed (measured)}

      \nextgroupplot[title={spillover effect ($\varphi = 0.9$)}]
      \addplot[inksoft, dotted, domain=1.7:38] {1};
      \addplot[contigaqua, thick, mark=triangle, mark size=1.8pt,
        error bars/.cd, y dir=both, y explicit]
        coordinates {
          (2, 1.412) += (0,0.026) -= (0,0.025)
          (4, 1.274) += (0,0.020) -= (0,0.019)
          (8, 1.159) += (0,0.015) -= (0,0.015)
          (16, 1.078) += (0,0.023) -= (0,0.023)
          (32, 1.043) += (0,0.018) -= (0,0.018)
        };
      \addplot[stripesblue, dashed, thick, mark=none]
        coordinates {(2,0.688) (4,0.827) (8,0.908) (16,0.953) (32,0.976)};
      \addplot[parityorange, densely dotted, thick, mark=none]
        coordinates {(2,0.822) (4,0.881) (8,0.932) (16,0.964) (32,0.981)};
      \addplot[parityorange, thick, mark=square*, mark size=1.5pt,
        error bars/.cd, y dir=both, y explicit]
        coordinates {
          (2, 0.834) += (0,0.009) -= (0,0.009)
          (4, 0.892) += (0,0.008) -= (0,0.008)
          (8, 0.934) += (0,0.007) -= (0,0.006)
          (16, 0.971) += (0,0.011) -= (0,0.011)
          (32, 0.984) += (0,0.009) -= (0,0.009)
        };
    \end{groupplot}
  \end{tikzpicture}
  \caption{Decay of the design effect with the number $g$ of independent clusters on $C_{12}$ at
    $\varphi = 0.9$ ($10\,000$ paired panels at $g = 2, 4, 8$; $2000$ at $g = 16, 32$; vertical bars
    are 95\% paired bootstrap intervals; Table~\ref{tab:gscan}, Appendix~\ref{app:inference}). The
    ridge estimator's direct-effect gain tracks $V_{P}$ closely and decays more slowly than the
    $O(1/g)$ fold-mean bound of Theorem~\ref{thm:ceiling}, remaining $12\%$ at $g = 32$.}
  \label{fig:gscan}
\end{figure}

\paragraph{Cluster scaling and inference at the selected split.} Figure~\ref{fig:gscan} traces
the design effect up to $g = 32$ independent clusters at $\varphi = 0.9$ ($10\,000$ paired panels
at $g = 2, 4, 8$; $2000$ at $g = 16, 32$; full table in Table~\ref{tab:gscan},
Appendix~\ref{app:inference}): the ridge estimator's direct-effect gain tracks $V_{P}$ closely and
decays more slowly than the $O(1/g)$ fold-mean curve of Theorem~\ref{thm:ceiling}, still reducing
MSE by $12\%$ at $g = 32$. For inference (Table~\ref{tab:inference-strong} for $\varphi = 0.9$,
Figure~\ref{fig:inference}, and Table~\ref{tab:inference} in Appendix~\ref{app:inference} for
$\varphi = 0.6$), $\hat\theta \pm 1.96\sigma$, with $\sigma^{2}$ the conditional variance
of Lemma~\ref{lem:valid}, covers $94.5$ to $95.5\%$ under the designed split, a random one, contiguous
blocks, the as-independent split and whole clusters at random at $g \le 8$ ($94.25$ to $95.7\%$ at $g = 16, 32$), and is up to $25\%$ shorter under the
designed split than under a random one; with the noise covariance estimated on the panel ($1000$ or
$400$ panels), the interval of Proposition~\ref{prop:inference} covers $93.4$ to $98.8\%$ and is up to
$19\%$ shorter.
Design-free standard errors, a space-time HAC and CR1 with $t_{g-1}$ quantiles, undercover in almost
every cell, under every split alike, down to $50\%$ and $86\%$, and still at $g = 32$; their coverage is never significantly
lower under the designed split (and improves under it at $g = 8$, Figure~\ref{fig:inference}).
Whole clusters at random raise the MSE by $10$ to $125\%$ over a random split at $g \le 8$ and by $5$ to $42\%$ at $g = 16, 32$.

\begin{figure}[htbp]
  \centering
  \begin{tikzpicture}
    \begin{groupplot}[
      group style={group size=2 by 1, horizontal sep=0.55cm, y descriptions at=edge left},
      scale only axis, width=0.36\textwidth, height=0.26\textwidth,
      xmin=0.53, xmax=1.14, ymin=69, ymax=98.5,
      xtick={0.6,0.7,0.8,0.9,1.0,1.1}, ytick={70,75,80,85,90,95},
      tick label style={font=\scriptsize, color=inksoft},
      label style={font=\small}, title style={font=\small, yshift=-3pt},
      axis line style={inksoft}, tick style={inksoft},
      xlabel={mean interval length / random oracle},
    ]
      \nextgroupplot[title={direct effect ($\varphi = 0.9, g = 8$)}, ylabel={95\% interval coverage (\%)},
        legend style={font=\scriptsize, at={(0.03,0.03)}, anchor=south west, draw=none,
          fill=white, fill opacity=0.85, text opacity=1, row sep=-2pt},
        legend cell align=left]
      \addplot[inksoft, dashed, domain=0.53:1.14, forget plot] {95};
      \addplot[inksoft, dotted, forget plot] coordinates {(1.0,69) (1.0,98.5)};
      \addplot[parityorange, thick, mark=none, forget plot]
        coordinates {(0.841,94.8) (0.988,94.9) (1.049,94.8)};
      \addplot[stripesblue, thick, mark=none, forget plot]
        coordinates {(0.913,96.0) (1.044,95.5) (1.097,95.5)};
      \addplot[contigaqua, thick, mark=none, forget plot]
        coordinates {(0.872,93.0) (0.941,91.0) (0.995,90.9)};
      \addplot[inksoft, thick, mark=none, forget plot]
        coordinates {(0.787,93.0) (0.828,89.8) (0.868,89.6)};
      \addplot[only marks, parityorange, mark=square*, mark size=2.0pt] coordinates {(0.841,94.8)};
      \addlegendentry{Lemma~\ref{lem:valid} (true $C$)}
      \addplot[only marks, stripesblue, mark=square*, mark size=2.0pt] coordinates {(0.913,96.0)};
      \addlegendentry{model-based ($\hat C$)}
      \addplot[only marks, contigaqua, mark=square*, mark size=2.0pt] coordinates {(0.872,93.0)};
      \addlegendentry{CR1 ($t_{g-1}$)}
      \addplot[only marks, inksoft, mark=square*, mark size=2.0pt] coordinates {(0.787,93.0)};
      \addlegendentry{space-time HAC}
      \addplot[only marks, parityorange, mark=o, mark size=2.0pt, forget plot] coordinates {(0.988,94.9)};
      \addplot[only marks, parityorange, mark=triangle, mark size=2.2pt, forget plot] coordinates {(1.049,94.8)};
      \addplot[only marks, stripesblue, mark=o, mark size=2.0pt, forget plot] coordinates {(1.044,95.5)};
      \addplot[only marks, stripesblue, mark=triangle, mark size=2.2pt, forget plot] coordinates {(1.097,95.5)};
      \addplot[only marks, contigaqua, mark=o, mark size=2.0pt, forget plot] coordinates {(0.941,91.0)};
      \addplot[only marks, contigaqua, mark=triangle, mark size=2.2pt, forget plot] coordinates {(0.995,90.9)};
      \addplot[only marks, inksoft, mark=o, mark size=2.0pt, forget plot] coordinates {(0.828,89.8)};
      \addplot[only marks, inksoft, mark=triangle, mark size=2.2pt, forget plot] coordinates {(0.868,89.6)};

      \nextgroupplot[title={spillover effect ($\varphi = 0.9, g = 8$)}]
      \addplot[inksoft, dashed, domain=0.53:1.14, forget plot] {95};
      \addplot[inksoft, dotted, forget plot] coordinates {(1.0,69) (1.0,98.5)};
      \addplot[parityorange, thick, mark=none] coordinates {(0.958,94.5) (0.990,94.6) (1.069,94.6)};
      \addplot[stripesblue, thick, mark=none] coordinates {(0.944,93.5) (0.976,94.5) (1.044,95.5)};
      \addplot[contigaqua, thick, mark=none] coordinates {(0.996,92.3) (1.005,91.6) (1.033,90.2)};
      \addplot[inksoft, thick, mark=none] coordinates {(0.571,74.8) (0.576,74.0) (0.588,71.4)};
      \addplot[only marks, parityorange, mark=square*, mark size=2.0pt] coordinates {(0.958,94.5)};
      \addplot[only marks, parityorange, mark=o, mark size=2.0pt] coordinates {(0.990,94.6)};
      \addplot[only marks, parityorange, mark=triangle, mark size=2.2pt] coordinates {(1.069,94.6)};
      \addplot[only marks, stripesblue, mark=square*, mark size=2.0pt] coordinates {(0.944,93.5)};
      \addplot[only marks, stripesblue, mark=o, mark size=2.0pt] coordinates {(0.976,94.5)};
      \addplot[only marks, stripesblue, mark=triangle, mark size=2.2pt] coordinates {(1.044,95.5)};
      \addplot[only marks, contigaqua, mark=square*, mark size=2.0pt] coordinates {(0.996,92.3)};
      \addplot[only marks, contigaqua, mark=o, mark size=2.0pt] coordinates {(1.005,91.6)};
      \addplot[only marks, contigaqua, mark=triangle, mark size=2.2pt] coordinates {(1.033,90.2)};
      \addplot[only marks, inksoft, mark=square*, mark size=2.0pt] coordinates {(0.571,74.8)};
      \addplot[only marks, inksoft, mark=o, mark size=2.0pt] coordinates {(0.576,74.0)};
      \addplot[only marks, inksoft, mark=triangle, mark size=2.2pt] coordinates {(0.588,71.4)};
      \node[font=\scriptsize, color=inksoft, anchor=south west] at (axis cs:0.55,79.5)
        {\parbox{3.6cm}{\raggedright $\blacksquare$ designed \quad $\circ$ random\\ $\triangle$ contiguous blocks}};
    \end{groupplot}
  \end{tikzpicture}
  \caption{Coverage against mean interval length (relative to the random split's oracle interval)
    at $\varphi = 0.9$, $g = 8$ (Table~\ref{tab:inference-strong}). Moving from contiguous blocks
    ($\triangle$) to random ($\circ$) to the designed split ($\blacksquare$) shortens intervals
    across every variance estimator while preserving nominal 95\% coverage under
    Lemma~\ref{lem:valid} and model-based standard errors, and improving coverage under CR1 and HAC.}
  \label{fig:inference}
\end{figure}
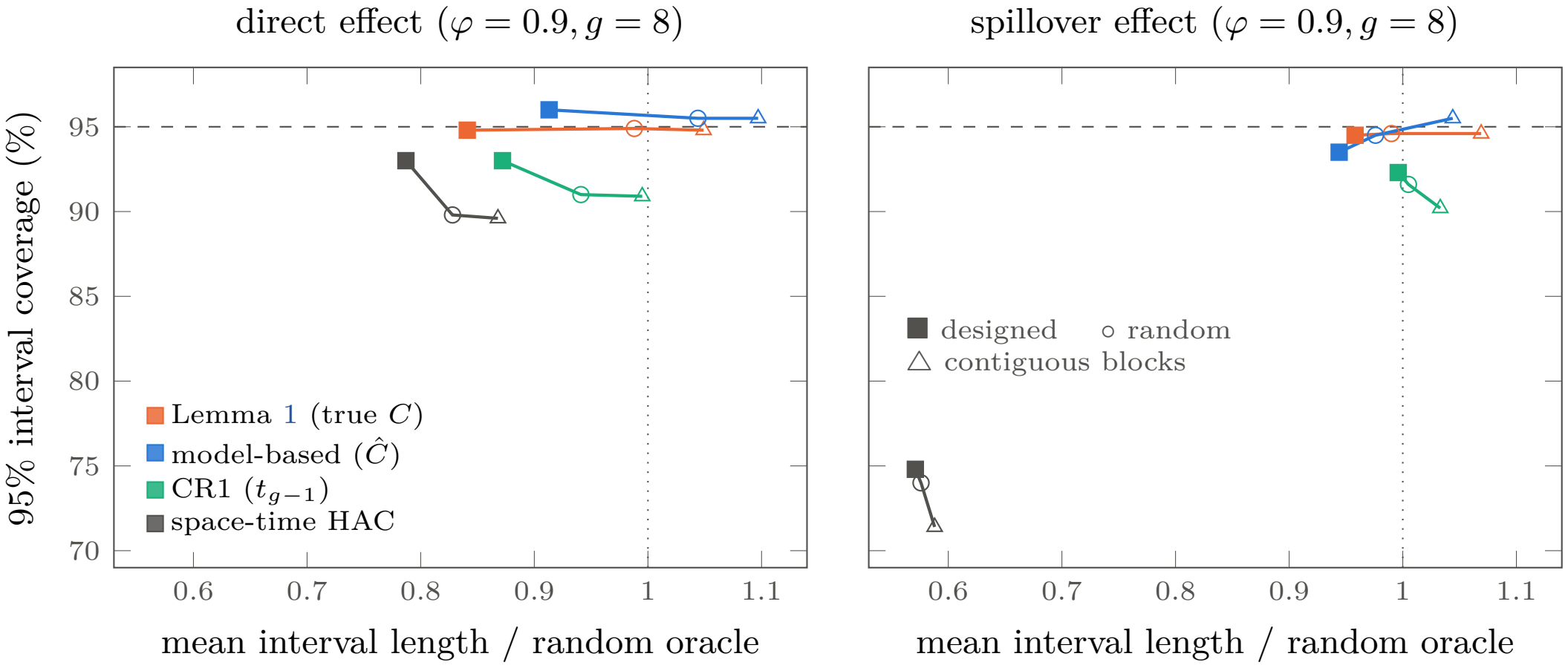

\begin{table}[htbp]
  \caption{Inference under each split at $\varphi = 0.9$, direct / spillover effect: MSE over
    the expected random split; coverage (\%) of nominal 95\% intervals with the conditional variance
    of Lemma~\ref{lem:valid} at the true noise covariance and at the covariance estimated on the panel
    by moment matching (model-based), with CR1 and $t_{g-1}$ quantiles, and with a space-time HAC
    (Bartlett weights in cycle distance, bandwidth $4$, and in time, Andrews' plug-in bandwidth;
    zero across clusters); and the model-based interval's mean length over the random split's.
    $10\,000$ paired panels per $g$, $1000$ at $g = 2$ and $400$ at $g = 4, 8$ for the model-based
    interval; Monte Carlo standard error of a coverage at most $0.5$ points (model-based $1.2$).}
  \label{tab:inference-strong}
  \centering
  \small
  \begin{tabular}{rlllllll}
    \toprule
    $g$ & split & MSE & Lemma~\ref{lem:valid} & model-based & CR1 & HAC & length \\
    \midrule
    2 & designed & 0.56 / 0.83 & 94.9 / 94.7 & 97.2 / 94.2 & 94.1 / 93.0 & 85.1 / 64.5 & 0.81 / 0.92 \\
     & random & 1.01 / 1.01 & 95.0 / 94.7 & 97.3 / 93.4 & 93.5 / 92.4 & 78.6 / 61.7 & 1.00 / 1.00 \\
     & contiguous & 1.49 / 1.41 & 94.8 / 94.8 & 95.9 / 93.9 & 93.8 / 92.4 & 77.3 / 57.3 & 1.14 / 1.18 \\
     & as-independent & 1.06 / 1.04 & 95.1 / 94.7 & 96.9 / 94.2 & 93.4 / 92.8 & 78.3 / 60.7 & 1.03 / 1.02 \\
     & cluster-random & 2.25 / 2.20 & 94.8 / 94.6 & 96.9 / 96.0 & 92.6 / 87.8 & 74.3 / 49.6 & 1.33 / 1.45 \\
    \addlinespace
    4 & designed & 0.63 / 0.89 & 94.8 / 94.8 & 98.8 / 96.2 & 93.1 / 92.2 & 89.8 / 70.4 & 0.84 / 0.95 \\
     & random & 1.03 / 1.00 & 94.6 / 94.9 & 97.0 / 96.2 & 91.3 / 91.2 & 85.1 / 68.7 & 1.00 / 1.00 \\
     & contiguous & 1.26 / 1.27 & 95.3 / 94.7 & 98.2 / 96.8 & 91.1 / 90.1 & 85.2 / 65.2 & 1.11 / 1.13 \\
     & as-independent & 1.10 / 1.05 & 95.0 / 94.9 & 97.5 / 96.2 & 91.0 / 91.4 & 83.8 / 68.2 & 1.06 / 1.02 \\
     & cluster-random & 1.66 / 1.93 & 94.9 / 94.6 & 96.8 / 95.5 & 91.2 / 85.9 & 83.1 / 58.8 & 1.20 / 1.36 \\
    \addlinespace
    8 & designed & 0.72 / 0.93 & 94.8 / 94.5 & 96.0 / 93.5 & 93.0 / 92.3 & 93.0 / 74.8 & 0.87 / 0.97 \\
     & random & 0.99 / 1.00 & 94.9 / 94.6 & 95.5 / 94.5 & 91.0 / 91.6 & 89.8 / 74.0 & 1.00 / 1.00 \\
     & contiguous & 1.11 / 1.16 & 94.8 / 94.6 & 95.5 / 95.5 & 90.9 / 90.2 & 89.6 / 71.4 & 1.05 / 1.07 \\
     & as-independent & 1.09 / 1.02 & 95.1 / 94.6 & 97.2 / 95.5 & 90.3 / 91.5 & 88.4 / 72.9 & 1.04 / 1.02 \\
     & cluster-random & 1.29 / 1.63 & 94.8 / 94.8 & 96.5 / 93.5 & 91.4 / 87.4 & 89.0 / 64.8 & 1.10 / 1.25 \\
    \bottomrule
  \end{tabular}
\end{table}

\FloatBarrier
\section{Related work}\label{sec:related}

\paragraph{Validity of cross-fitting under dependence.} The random-split result (\S\ref{sec:intro}) of
\textcite{balkus2026} needs a nuisance-rate condition, and bounds the
empirical-process term's variance by the number of correlated pairs, a count that does not depend on
the folds and so cannot rank splits. Its simulations set the as-independent split against the
$K^{2}$-fold two-way scheme of \textcite{chiang2022} under two-way clustering, against neighbour
exclusion \parencite{emmenegger2025} on an Erd\H{o}s--R\'enyi network and against
neighbours-left-out time blocks under $m$-dependence, and find it equal or better in bias and
precision; no design there is chosen for variance, and no two as-independent splits are compared.
\textcite{chenchiang2026} drop cross-fitting under
multiway dependence, in the line of multiway cluster-robust DML \parencite{chiang2022}, and
\textcite{chiangdyadic2026} cross-fit dyadic data by a dyadic split built to remove overfitting bias,
a split chosen for validity, not variance; \textcite{neighbourhoodstability2025} drop cross-fitting under neighbourhood stability; \textcite{emmenegger2025} exclude neighbours from training; \textcite{ciganovic2026}
cross-fit on unbuffered time blocks; and \textcite{yuzhaoliu2026}
choose the number of folds and unit- or cluster-level splitting for neighbourhood-excluded
cross-fitting, leaving graph-partitioning splits to future work; under exclusion such a partition would
keep neighbours together to retain training data, the opposite of the split that minimises $V$ without
exclusion. \textcite{leung2023} partitions a
network into low-conductance clusters so that cluster-robust inference is valid, and \textcite{salerno2026} show that cross-fitting induces fold-level correlation that distorts spatial
variance estimators, which they correct in the estimator rather than the split. In panel DML,
\textcite{clarkepolselli2023} cross-fit whole units (block-$k$-fold), the class of splits studied
here, and \textcite{fuhrpapies2024} compare random-row, unit and time splits and find them hardly
distinguishable except unit splits when the learner must fit unit effects; neither asks which split
of whole units has the smaller variance. Our question is
complementary to all of these: given validity, which split has the smallest plug-in variance.
It is a question about cross-fitted estimators only: where a cross-fit-free estimator is valid, it
can beat every split (\S\ref{sec:empirics}).

\paragraph{Partitions as designs.} On the treatment side, switchback designs partition time to
minimise estimation error under carryover \parencite{bojinov2023, ebswitchback2024}, and causal clustering
chooses the clusters of a network experiment by a penalised minimum cut \parencite{viviano2023}, the
treatment-side counterpart of our fold-side maximum cut; \textcite{zhu2025} cut a spatial graph to
assign treatments by an MSE surrogate, and find that positively correlated residuals favour giving
neighbours different treatments, as correlated noise favours separating neighbours across folds here. On the fold side, anticlustering builds
representative folds as a balanced $K$-cut on covariate
dissimilarities \parencite{papenberg2021, baumann2026}, the same combinatorial object with chosen, not
variance-derived, weights and for evaluation, not precision; spatial cross-validation
blocks to avoid optimistic prediction error \parencite{roberts2017}, and kNNDM \parencite{linnenbrink2024} and
DataSAIL \parencite{joeres2025} optimise splits for prediction-error bias and leakage. The closest optimality results concern prediction-risk cross-validation rather than causal
estimation under dependence: \textcite{oconnell2026} prove an exact finite-sample variance
identity for cross-validated performance estimates (such as MSE and AUC) across splitting schemes,
showing balanced $K$-fold cross-validation is first-order variance optimal over Monte Carlo and
bootstrap schemes, and \textcite{foldrandomisation2026} optimise Gaussian train--test fold
perturbations for cross-validated prediction risk in the normal-means model; a cross-fitting engine
exists whose graph is a DAG of nuisance models, not of units \parencite{graphcrossfit2026}. We know of no prior work that
derives how the fold partition enters a cross-fitted estimator's variance under dependence, or
reduces its minimisation to a balanced maximum cut.

\FloatBarrier
\section{Discussion}\label{sec:discussion}

\paragraph{When to design folds.} Algorithm~\ref{alg:diagnostic} is stated for $g$ identical
independent clusters with $K \mid n_{c}$, so that $\mathcal{B}_{\mathrm{cl}}$ is non-empty and
optimising one cluster's weight $\Omega$ suffices. When clusters have unequal sizes $n_{c}$ or
covariances $\Omega_{c}$, one instead fixes per-cluster fold counts $(m_{c1},\dots,m_{cK})$ with
$\sum_{f}m_{cf} = n_{c}$ and global balance $\sum_{c}m_{cf} = n/K$, minimises the pooled mass
$\sum_{c}M_{\Fp_{c}}(\Omega_{c})$ (or refines the full $V_{P}$ directly), and computes each
cluster's expected random mass as
$\E M(\Omega_{c}) = \tr\Omega_{c} + q_{c}(\one^{\top}\Omega_{c}\one - \tr\Omega_{c})$ with
same-fold pair probability $q_{c} = \sum_{f=1}^{K}m_{cf}(m_{cf}-1)/(n_{c}(n_{c}-1))$.
Algorithm~\ref{alg:diagnostic}'s objective is empirically
robust to estimated inputs (\S\ref{sec:empirics}). For inference, estimating them on an independent
pilot removes the outcome adaptivity of the fold choice, and for a linear smoother the normal
approximation at the selected design is then controlled uniformly over the selection rule.

\begin{algorithm}[H]
  \caption{Fold-design diagnostic}
  \label{alg:diagnostic}
  \small
  \begin{algorithmic}[1]
    \Require $g$ identical independent clusters of size $n_{c}$ with $K \mid n_{c}$, cluster graph, weights $\gamma$,
      $x$ or offsets $c_{\ell}$, folds $K$, smoother, target effect $j$ (or chosen scalar combination of $V_{P}$), tolerance $\tau$
    \State $\Omega \gets$ one cluster's $Q$ of~\eqref{eq:Q}, or $\bar H\circ W$ for the planned smoother
      and target regressor (Prop.~\ref{prop:firstorder}) summed over periods to units (initial search heuristic)
    \State Let $\mathcal{B}_{\mathrm{cl}}$ be the set of splits balanced within each cluster, and set
      $M_{\mathrm{rand}} \gets \tr\Omega + (\one^{\top}\Omega\one - \tr\Omega)\frac{n_{c}/K-1}{n_{c}-1}$,
      the expected mass of a uniform draw from $\mathcal{B}_{\mathrm{cl}}$ on a cluster of $n_{c}$ units
    \State $\Fp^{*} \gets$ balanced maximum cut of $\Omega$: Theorem~\ref{thm:dp} if $K = 2$ and $\Omega$ is a
      circulant of bandwidth $B < n_{c}/2$, else spectral rounding and certified swaps; for a smoother
      other than fold means, refine by balanced swaps that lower the full target $V_{P,j}$
    \State $\rho \gets V(\Fp^{*})/V_{\mathrm{rand}}$ at the actual $g$: from $M_{\Fp^{*}}(\Omega)$ and
      $M_{\mathrm{rand}}$ for fold means (exact, Thm.~\ref{thm:reduction}), else from $V_{P}$ of the
      planned smoother, with $V_{\mathrm{rand}}$ its mean over $\mathcal{B}_{\mathrm{cl}}$; the first-order
      objective serves only the search of line 3
    \If{$1 - \rho < \tau$} \Return a uniform random draw from $\mathcal{B}_{\mathrm{cl}}$
    \Else{} \Return $\Fp^{*}$
    \EndIf
  \end{algorithmic}
\end{algorithm}

\begin{proposition}[Inference at a selected design]\label{prop:inference}
  Let each design $\Fp$ in a set $\mathcal{A}$ of balanced designs have a linear smoother $P_{\Fp}$
  that is a function of $(X, G, \Fp)$. Let a rule $\psi$ select
  $\hat\Fp = \psi(D, X, G, U) \in \mathcal{A}$, with $U$ auxiliary randomness such as a pilot sample, and
  let $\varepsilon = \Lambda\omega$ with $\Lambda$ fixed and $\omega$ independent of $(D, X, G, U)$, its
  coordinates independent with mean $0$, variance $1$ and $\E|\omega_{k}|^{3} \le \rho_{3}$. With
  $a_{\Fp} = (I-P_{\Fp})^{\top}\tilde D/\tilde D^{\top}\tilde D$, so that $e_{\Fp} = a_{\Fp}^{\top}\varepsilon$
  is $e$ of Lemma~\ref{lem:valid}, $\sigma_{\Fp}^{2} = a_{\Fp}^{\top}Ca_{\Fp} > 0$, $C = \Lambda\Lambda^{\top}$, and
  $\beta_{\Fp} = \|\Lambda^{\top}a_{\Fp}\|_{\infty}/\sigma_{\Fp}$, then for every rule $\psi$:
  (i) if $\omega$ is Gaussian, $e_{\hat\Fp}/\sigma_{\hat\Fp}$ is standard normal given $(D, X, G, U)$ (and hence unconditionally);
  (ii) for standard normal $Z$,
  \begin{equation*}
    \sup_{z}\bigl|\Pr(e_{\hat\Fp} \le z\sigma_{\hat\Fp} \mid D, X, G, U) - \Pr(Z \le z)\bigr|
      \le 0.56\,\rho_{3}\max_{\Fp\in\mathcal{A}}\beta_{\Fp};
  \end{equation*}
  (iii) assume additionally that $C \succ 0$ and $D^{\top}((I-E)\otimes I_{p})D > 0$; then under fold means every balanced design has
  \begin{equation*}
    \beta_{\Fp} \le \frac{2r\,\|\Lambda\|_{1}\|D\|_{\infty}}
      {\bigl(\lambda_{\min}(C)\,D^{\top}((I-E)\otimes I_{p})D\bigr)^{1/2}},
  \end{equation*}
  with $\|\Lambda\|_{1}$ the largest absolute column sum of $\Lambda$.
\end{proposition}

The bound in (ii) sees the design only through $\beta$, so no union bound over $\mathcal{A}$ enters,
and by (iii) it is design-free for fold means and vanishes as the panel grows under short-memory
noise (Appendix~\ref{app:proofs}). If moreover $\max_{\mathcal{A}}\beta_{\Fp} \to 0$ and
$\max_{\mathcal{A}}|b_{\Fp}|/\sigma_{\Fp} \to 0$, as for fold means and period effects ($b = 0$; assumed for
other smoothers), and $\|\hat C - C\|_{\mathrm{op}}/\lambda_{\min}(C) \to 0$ in probability (which, on large
space-time panels with few independent clusters, requires structured covariance estimation such as
parametric interference models of the form~\eqref{eq:C}, bandwidth-truncated estimators, or
regularised covariance estimators),
then $\hat\theta \pm 1.96\,(a_{\hat\Fp}^{\top}\hat Ca_{\hat\Fp})^{1/2}$ covers $\theta$ with probability
tending to $0.95$ under every rule. A learned nuisance is not linear in $\varepsilon$: a union bound
extends second-moment guarantees such as those of \textcite{balkus2026} to a fixed finite set of designs
but not to a search over all balanced designs of a growing graph (Appendix~\ref{app:proofs}). For fold means the algorithm usually returns ``random''
at dozens of independent clusters (Theorem~\ref{thm:ceiling}); the ridge estimator of
\S\ref{sec:empirics} keeps more: at $\varphi = 0.9$ and $g = 32$ its designed split still gains $12\%$
on the direct effect, as $V_{P}$ predicts, where fold means gain $2\%$ (Appendix~\ref{app:inference}).
We take $\tau = 0.02$, about $V_{P}$'s
median prediction error; on the $46$ cells with a measured MSE it returned no split above random and
gave up one gain, of $1.3\%$. In this setting we recommend $K = 3$ as a practical default balancing precision against refit cost
(it lowered the designed split's point MSE below $K = 2$'s in $5$ of $6$ cells, though several
individual $K = 3$ versus $K = 2$ intervals include $1$), or choosing $K$ jointly with the split
by $V_{P}$, which picked the measured best of $K \in \{2, 3, 4, 6\}$ in all six cells
(Tables~\ref{tab:tau} and~\ref{tab:foldcount}). Table~\ref{tab:regimes} summarises these
practical regimes.

\begin{table}[htbp]
  \caption{Practical guide to fold design across regimes (scope and quantitative ranges from
    \S\ref{sec:reduction}--\S\ref{sec:empirics} and Appendix~\ref{app:inference}). Every variance
    ratio is relative to a uniformly random balanced split within each cluster.}
  \label{tab:regimes}
  \centering
  \small
  \setlength{\tabcolsep}{4pt}
  \begin{tabular}{@{}>{\raggedright\arraybackslash}p{0.23\textwidth}>{\raggedright\arraybackslash}p{0.25\textwidth}>{\raggedright\arraybackslash}p{0.23\textwidth}>{\raggedright\arraybackslash}p{0.23\textwidth}@{}}
    \toprule
    Regime & Recommended split & Observed effect & Variance / SE pairing \\
    \midrule
    Few clusters ($g \le 8$), moderate--strong interference &
      Balanced max-cut refined by $V_{P}$ (Algorithm~\ref{alg:diagnostic}; pilot inputs if estimating) &
      $-4\%$ to $-43\%$ MSE on $C_{12}$; up to $-18\%$ on karate ($g=1$) &
      Model-based $\hat\sigma$ (Prop.~\ref{prop:inference}); up to $19\%$ shorter CIs \\
    \addlinespace[3pt]
    Many independent clusters, fold-mean nuisance &
      Uniform random split balanced within each cluster &
      Fold-mean design effect is $O(1/g)$ (Thm.~\ref{thm:ceiling}); Algorithm~\ref{alg:diagnostic} returns random &
      Model-based SE under verified covariance assumptions (standard cluster-robust SEs need separate justification; HAC and CR1 still undercover at $g=32$) \\
    \addlinespace[3pt]
    Many clusters, ridge nuisance at strong persistence ($\varphi = 0.9$) &
      Run Algorithm~\ref{alg:diagnostic} with $V_{P}$ ($\tau = 0.02$) &
      Direct-effect gain decays more slowly than $O(1/g)$ ($-12\%$ at $g = 32$) &
      Conditional $\sigma$ (Lemma~\ref{lem:valid}) preserves nominal coverage through $g = 32$; estimated-$\hat C$ intervals verified at $g \in \{2,4,8\}$ (not evaluated at $g=16,32$) \\
    \addlinespace[3pt]
    Choice of fold count $K$ (moderate refit budget) &
      $K = 3$ default, or select $(K,\Fp)$ jointly by $V_{P}$ &
      Lowers baseline MSE for every split; $V_{P}$ picks best $K \in \{2,3,4,6\}$ in $6/6$ cells &
      Same conditional variance of Lemma~\ref{lem:valid} \\
    \addlinespace[3pt]
    Spatial / contiguous blocks or neighbour exclusion &
      \emph{Avoid} for DML estimation variance (keep for prediction-risk CV) &
      Blocks and fewest-cut-edges splits $+1\%$ to $+136\%$ MSE; hop-1 exclusion $+67\%$ (or infeasible at $K=2$) &
      Wider intervals; no bias advantage observed over $12$ learned cells \\
    \bottomrule
  \end{tabular}
\end{table}

\paragraph{Limitations.} The exact optimality laws concern the specified variance functionals
$V$ and $\bar V$ under exact nuisance reproduction (which fold means achieve only for period
effects), not finite-sample MSE in full generality where nuisance bias, random denominators,
correlated regressors and nonlinear learners enter. The uniform suboptimality guarantee of
Proposition~\ref{prop:firstorder}(ii) and Lemma~\ref{lem:perturb} does not directly apply to
the ridge configurations studied in \S\ref{sec:empirics}; their optimisation performance is
supported empirically. For linear smoothers validity rests on
Proposition~\ref{prop:inference}: linear noise with independent innovations, negligible bias and a
consistent noise covariance; for the forest and the graph
network it is assumed, and the network keeps the ranking
only under strong persistence. The functionals use second moments of a known form, with misspecification tested here as a dropped
interference shell and, on the cycle, as a wrong graph (missing or spurious edges, or the units in the wrong order);
robustness on larger graphs, heterogeneous delays,
non-stationarity and small pilot samples remains to be mapped out, as does accounting for the
sample-splitting cost of reserving an independent pilot in the net variance balance. Estimated on
the panel that is then split, the moments let the folds depend on its outcomes; we measure that
procedure's error and, at $g = 2$, its intervals' coverage, but establish no inferential validity
for such outcome-adaptive selection, which an independent pilot avoids. Design-free HAC and CR1
standard errors undercover in almost every cell at our cluster counts. Outcomes are synthetic, with
the karate network entering only as a real topology; empirical evaluation on observed-outcome
network or geo-experiment panels (such as marketplace incentives, transport or regional policy) is
left to future work. Similarly, our baselines focus on single random, contiguous, as-independent
and cluster-random splits, with the estimator without cross-fitting; comparing against repeated
cross-fitting averaged across multiple splits, for which \textcite{fava2025} gives a central limit
theorem that removes the dependence on one split rather than choosing it,
independent per-cluster designs, simple graph-colouring or unweighted greedy max-cut heuristics, and
best-of-$B$ random splits under matched computational budgets is a natural next step. The estimator
study uses the cycle, with three learners at $K = 2$ and ridge alone at $K = 3, 4, 6$, under three
other processes and on two 34-unit graphs, where $V_{P}$'s split is a local optimum. The thresholds
of \S\ref{sec:cycle} assume $T = I_{p}$; for a Gaussian regressor the expected ratio shares them
(Proposition~\ref{prop:expected}).

\paragraph{What the companion benchmark reads.} Track~N of the companion benchmark
(\texttt{causaldyn-bench}, Appendix~\ref{app:repro}; commit \texttt{ce4d2f2},
\texttt{results/leaderboard.md}) holds the estimator fixed and scores five splits on $C_{12}$ at
$g = 2$, $120$ panels for each of $20$ frozen seeds, as MSE over that of one random split of whole
units. Its designed split is the fold-mean optimum, pairs of neighbours ($001100110011$), not the
parity that $V_{P}$ selects in \S\ref{sec:empirics}. It scores $0.9295$ $[0.8849, 0.9767]$ on the direct
effect and $0.9895$ $[0.9655, 1.0141]$ on the spillover effect, so on the spillover effect it ties
random units; a split of random rows ranks first on both, at $0.8800$ $[0.8395, 0.9207]$ and
$0.9330$ $[0.9147, 0.9505]$. At the single seed recorded before, these four values were $0.8832$,
$1.0034$, $0.8396$ and $0.9232$, and the module reads designed against random units at one seed as a
tie (\texttt{src/causaldyn\_bench/fold\_design.py}, lines 224--227). Two limits follow. A design by
the coarser functional gains less, and on one effect nothing measurable; and a split that does not
keep units whole, outside the class optimised here, beats every whole-unit split there, as the
estimator without cross-fitting beats every split here (\S\ref{sec:empirics}). This paper ranks valid
splits of whole units for a cross-fitted estimator; whether to keep units whole, or to cross-fit at
all, is a prior choice that it does not settle.

Within that scope, minimising the variance functional $V$ (and, for a Gaussian regressor, the
exact expected ratio $\bar V$) over balanced designs is an exact balanced maximum-cut problem
for fold means and is so to first order for linear smoothers. For fold means the cut is solved
exactly on cycles and its payoff is $O(1/g)$ across independent clusters; empirically, for the
learned estimators of \S\ref{sec:empirics}, $V_{P}$ selects splits with substantially lower
finite-sample MSE than random when clusters are few, and at strong persistence even at $32$
clusters. That is a ranking among cross-fitted splits: for the ridge smoother, the estimator without
cross-fitting has a lower MSE than every split we measured, although with period-mean nuisances at
strong persistence the designed split beats it (Appendix~\ref{app:experiments}).

\section*{Acknowledgments}
I thank an anonymous reviewer for pointing out that at an isotropic regressor the exact expected
ratio $\bar V$ is itself affine in the same-fold mass (Proposition~\ref{prop:expected}, Appendix~\ref{app:moments}), and for catching
a regressor-covariance mismatch in an earlier draft of that appendix.

\section*{Use of generative AI}
In this work I used generative AI tools (Anthropic's Claude, through an agentic coding assistant)
with substantive assistance for mathematical claims and proofs, method implementation, experiments
and the interpretation of results: drafting derivations and proofs, implementing the design solver,
the certificates and the matrix-moment routines, running the simulation studies and the bootstrap,
and proposing readings of the results. I did not use generative AI tools for translation, dataset
cleaning or qualitative analysis, and the study uses no real outcome data. Additionally, I used
generative AI tools for literature discovery and summarisation, drafting and editing text, and
formatting references. I directed the tools at several points and read much, though not all, of
their output: I read the paper itself, but not in full the tools' intermediate output (working
drafts, discarded derivations and the logs of runs). The claims rest on checks that do not depend on
that reading:
(i)~\emph{Machine-checked symbolic and formal cores} (\texttt{anc/check\_formal.sh}):
$27$ Maxima scripts verify the symbolic matrix and scalar identities behind
Theorem~\ref{thm:reduction}, Propositions~\ref{prop:expected}, \ref{prop:firstorder}
and~\ref{prop:inference}, Lemma~\ref{lem:perturb}, Remark~\ref{rem:asymmetric},
Theorem~\ref{thm:ceiling}, Figure~\ref{fig:mechanism}, Appendices~\ref{app:invariances}
and~\ref{app:moments}, and the closed-form cell without cross-fitting of
Appendix~\ref{app:experiments}; two PARI/GP scripts check Corollary~\ref{cor:twoshell}'s exact rational
margin $9/1600$ over all $179$ simple cycles of the order-$4$ de~Bruijn graph and Appendix~\ref{app:moments}'s
exact moment at $80$ digits by two integration routes; and $8$ Rocq
developments ($115$ checked statements, standard-library classical reals at most) verify the scalar
algebraic cores ($\{I, E, F\}$ closure, $r^{4} - 1 > 0$, threshold factorisations, the $O(1/g)$
inequality and the Ingham--Siegel integrability condition $q \le 4$; Rocq does not check the
matrix-valued statements).
(ii)~\emph{Numerical, enumeration and software checks}: exhaustive enumeration verifies
Theorem~\ref{thm:reduction} over all balanced partitions at small sizes, Theorem~\ref{thm:dp}
against brute force, and Appendix~\ref{app:certs}'s Lipschitz certificates; random-matrix sweeps
check Proposition~\ref{prop:firstorder}(ii) ($3000$ draws) and Lemma~\ref{lem:perturb} ($2000$
general and $600$ ridge draws); $78$ library unit tests (\texttt{pytest tests/library}) pass in
a clean environment; and a script or a derivation in \texttt{anc/} regenerates every table and
the data of every figure (Figures~\ref{fig:topologies}, \ref{fig:karate}, \ref{fig:foldcount},
\ref{fig:learners}, \ref{fig:gscan} and~\ref{fig:inference} repeat values of the tables and outputs
they cite, typed into their source), except three results of Appendix~\ref{app:experiments}: the
exhaustive enumeration of the $34$-vertex graphs' balanced bisections (their exact minimum cuts, and
the ratios $1.492$, $1.782$, $2.234$ and $1.085$ at the Barab\'asi--Albert graph's, also in
Table~\ref{tab:topology} and Figure~\ref{fig:topologies}), the network learner's comparison across
GPU, CPU and a sequential implementation, and the count of $5$ to $18$ other classes chosen in the
ranking study. These checks did not catch two errors: an earlier draft of
Appendix~\ref{app:moments} compared the exact moment and the plug-in under two different regressor
covariances, which was caught during review; and version~1 of this preprint stated
Appendix~\ref{app:moments}'s existence condition for every numerator $B$, while it holds only when
the numerator is dominated by the denominator on the support. Both are corrected here. I take full
responsibility for the final content of this work, including text, claims and artifacts produced
with the aid of generative AI.

\printbibliography

\clearpage
\appendix

\section{Proofs}\label{app:proofs}

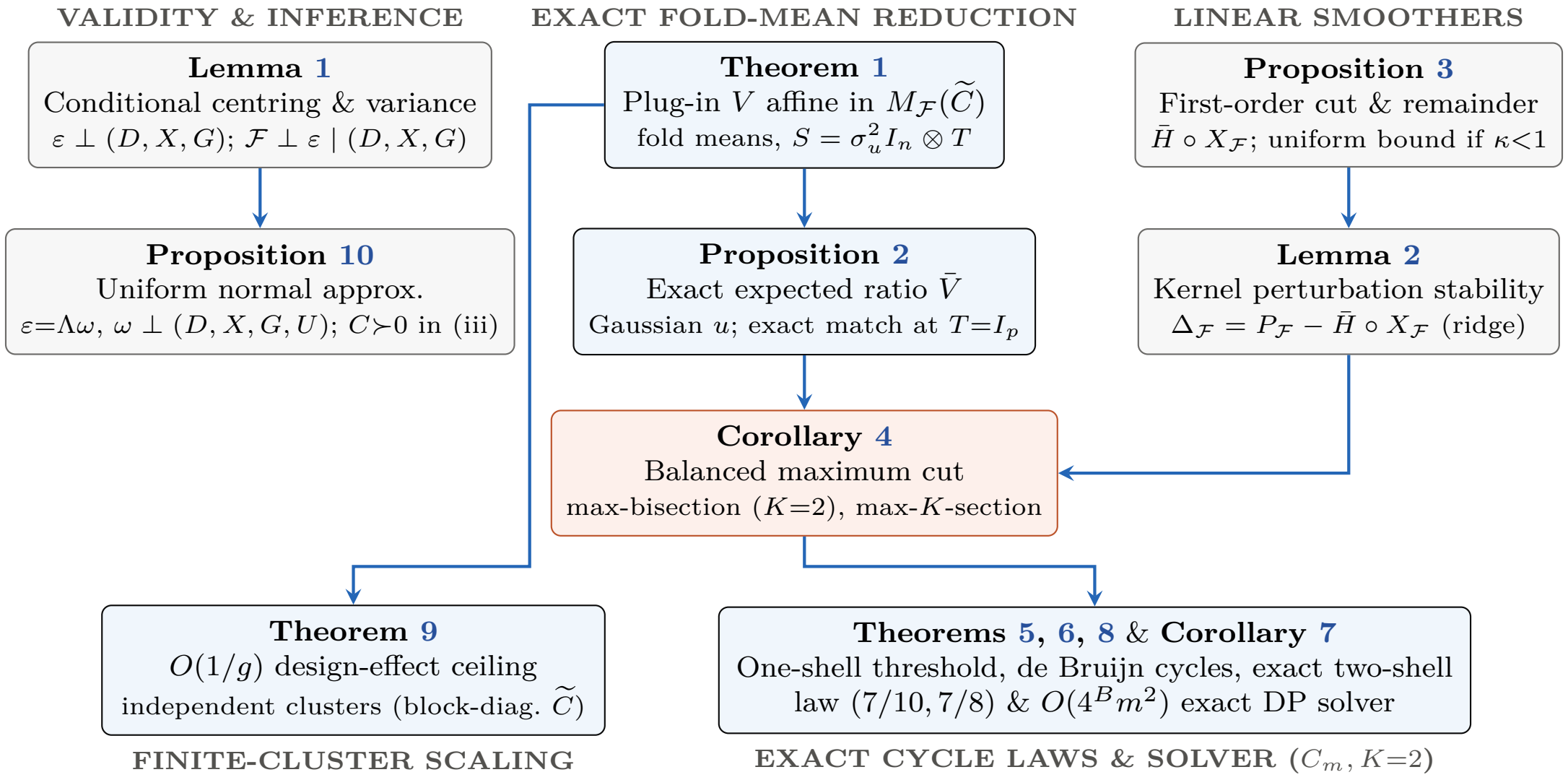
\begin{figure}[htbp]
  \centering
  \begin{tikzpicture}[scale=0.95, transform shape, x=1cm, y=1cm, font=\footnotesize,
      box/.style={draw=ink, fill=stripesblue!7, rounded corners=2.5pt, align=center,
        minimum width=3.85cm, minimum height=0.92cm, inner sep=4pt},
      sub/.style={draw=inksoft!85, fill=black!3, rounded corners=2.5pt, align=center,
        minimum width=3.85cm, minimum height=0.92cm, inner sep=4pt},
      arr/.style={->, >=stealth, draw=stripesblue!85!black, line width=0.8pt}]
    \node[font=\scriptsize\bfseries, color=inksoft] at (-5.25, 1.05) {VALIDITY \& INFERENCE};
    \node[sub] (L1) at (-5.25, 0.20) {\textbf{Lemma~\ref{lem:valid}}\\Conditional centring \& variance\\{\scriptsize $\varepsilon\perp(D,X,G)$; $\Fp\perp\varepsilon\mid(D,X,G)$}};
    \node[sub] (P10) at (-5.25, -1.60) {\textbf{Proposition~\ref{prop:inference}}\\Uniform normal approx.\\{\scriptsize $\varepsilon{=}\Lambda\omega$, $\omega\perp(D,X,G,U)$; $C{\succ}0$ in (iii)}};

    \node[font=\scriptsize\bfseries, color=inksoft] at (0, 1.05) {EXACT FOLD-MEAN REDUCTION};
    \node[box] (T1) at (0, 0.20) {\textbf{Theorem~\ref{thm:reduction}}\\Plug-in $V$ affine in $\mass{\Ct}$\\{\scriptsize fold means, $S=\sigma_u^2 I_n\otimes T$}};
    \node[box] (P2) at (0, -1.60) {\textbf{Proposition~\ref{prop:expected}}\\Exact expected ratio $\bar V$\\{\scriptsize Gaussian $u$; exact match at $T{=}I_p$}};
    \node[box, fill=parityorange!10, draw=parityorange!80!black, minimum width=4.15cm] (C4) at (0, -3.35)
      {\textbf{Corollary~\ref{cor:cut}}\\Balanced maximum cut\\{\scriptsize max-bisection ($K{=}2$), max-$K$-section}};

    \node[font=\scriptsize\bfseries, color=inksoft] at (5.25, 1.05) {LINEAR SMOOTHERS};
    \node[sub] (P3) at (5.25, 0.20) {\textbf{Proposition~\ref{prop:firstorder}}\\First-order cut \& remainder\\{\scriptsize $\bar H\circ X_{\Fp}$; uniform bound if $\kappa{<}1$}};
    \node[sub] (L2) at (5.25, -1.60) {\textbf{Lemma~\ref{lem:perturb}}\\Kernel perturbation stability\\{\scriptsize $\Delta_{\Fp} = P_{\Fp} - \bar H\circ X_{\Fp}$ (ridge)}};

    \node[box, minimum width=4.85cm] (T9) at (-4.35, -5.25)
      {\textbf{Theorem~\ref{thm:ceiling}}\\$O(1/g)$ design-effect ceiling\\{\scriptsize independent clusters (block-diag.\ $\Ct$)}};
    \node[font=\scriptsize\bfseries, color=inksoft] at (-4.35, -6.12) {FINITE-CLUSTER SCALING};

    \node[box, minimum width=7.25cm] (CYC) at (2.80, -5.25)
      {\textbf{Theorems~\ref{thm:oneshell}, \ref{thm:debruijn}, \ref{thm:dp}} \& \textbf{Corollary~\ref{cor:twoshell}}\\One-shell threshold, de~Bruijn cycles, exact two-shell\\law ($7/10, 7/8$) \& $O(4^B m^2)$ exact DP solver};
    \node[font=\scriptsize\bfseries, color=inksoft] at (2.80, -6.12) {EXACT CYCLE LAWS \& SOLVER ($C_m, K{=}2$)};

    \draw[arr] (L1.south) -- (P10.north);
    \draw[arr] (T1.south) -- (P2.north);
    \draw[arr] (P2.south) -- (C4.north);
    \draw[arr] (P3.south) -- (L2.north);
    \draw[arr] (L2.south) |- (C4.east);
    \draw[arr] (T1.west) -- (-2.65, 0.20) -- (-2.65, -4.25) -| (T9.north);
    \draw[arr] (C4.south) -- (0, -4.25) -| (CYC.north);
  \end{tikzpicture}
  \caption{Logical dependencies among the paper's theoretical results (grouped by regime, with zero
    crossing arrows; Table~\ref{tab:assumptions} lists the complete assumption-by-result matrix).
    Arrows point from a foundational result to the results that build on it. Theorem~\ref{thm:ceiling}
    and Proposition~\ref{prop:expected} build on Theorem~\ref{thm:reduction};
    Corollary~\ref{cor:cut} combines the exact fold-mean reductions with the linear-smoother
    approximation; and the cycle laws specialise Corollary~\ref{cor:cut} to $C_{m}$ at $K = 2$.}
  \label{fig:dependencies}
\end{figure}

\paragraph{Notation and dependencies.} Table~\ref{tab:notation} collects the symbols used in more than
one section; symbols local to Appendix~\ref{app:moments} are defined there. Table~\ref{tab:assumptions}
lists where each assumption is used, and Figure~\ref{fig:dependencies} shows which assumptions each
result uses and which results it builds on.

\begin{table}[ht]
  \caption{Notation.}
  \label{tab:notation}
  \centering
  \small
  \begin{tabular}{@{}p{0.27\textwidth}p{0.69\textwidth}@{}}
    \toprule
    Symbol & Meaning \\
    \midrule
    $n$, $p$, $(i,t)$ & units, periods, a row (unit $i$ in period $t$) \\
    $\Fp$, $f(i)$, $K$, $r$ & design: a balanced partition of the units into $K$ folds; the fold of
      unit $i$; $r = K/(K-1)$ \\
    $Y$, $D$, $X$, $h$, $\varepsilon$, $\theta$ & outcome, regressor, covariates, nuisance $h(X)$,
      outcome noise, effect \\
    $u$, $S$, $T$, $\sigma_{u}^{2}$ & exogenous part $D - \E[D\mid X]$ of the regressor, its covariance,
      its serial covariance and scale when $S = \sigma_{u}^{2}I_{n}\otimes T$ \\
    $C$, $\Ct$ & noise covariance over rows; its contraction to units,
      $\Ct_{ij} = \sum_{s,t}T_{st}C_{(i,t),(j,s)}$ \\
    $P$, $R$, $\tilde D$, $a$, $b$, $e$ & cross-fit smoother; $R = (I-P)^{\top}(I-P)$; $\tilde D = (I-P)D$;
      the error's weight, bias and noise part (Lemma~\ref{lem:valid}) \\
    $V$, $V_{P}$ & plug-in variance~\eqref{eq:V}; its two-regressor form with the estimator's own
      smoother (\S\ref{sec:empirics}) \\
    $J$, $E$, $F_{0}$, $F$, $\one_{f}$ & all-ones matrix; global averager $J/n$; same-fold indicator;
      fold averager $(K/n)F_{0}$; indicator of fold $f$ (all on units) \\
    $P_{u}$, $A$ & fold-mean smoother $rE - (r-1)F$ on units; $A = (I - P_{u})^{2}$, so $R = A\otimes I_{p}$ \\
    $\mass{\Omega}$, $\cut_{\Fp}(\Omega)$ & same-fold mass $\sum_{f}\one_{f}^{\top}\Omega\one_{f}$; weight on
      the pairs in different folds \\
    $\bar H$, $X_{\Fp}$, $W$, $\Phi$, $\lambda$ & partition-free kernel; indicator of row pairs in
      different folds; reweighting of Proposition~\ref{prop:firstorder}; ridge features and penalty \\
    $G_{d}$, $\gamma_{d}$, $D$ (shells) & graph-distance-$d$ indicator; shell weights; shell
      truncation \\
    $\varphi$, $\delta$, $x$, $\sigma_{\varepsilon}^{2}$ & shock persistence; delay per shell; delayed
      persistence $x = \varphi^{\delta}$; noise scale \\
    $Q(x)$, $c_{\ell}$, $\kappa_{\ell}$ & delay-weighted two-walk matrix~\eqref{eq:Q}; offsets under a
      persistent regressor, and their unnormalised form \\
    $C_{m}$, $\ell$, $q_{b}$, $N_{b}$, $B$ & cycle; labelling; circulant weight at offset $b$; same-label
      count at offset $b$; bandwidth \\
    $\mathcal{D}_{B}$, $c(\cdot)$, $\mu^{*}$ & de Bruijn digraph of windows; window cost; minimum cycle
      mean \\
    $g$, $n_{c}$, $\Sigma_{c}$, $t_{c}$, $v_{c}$, $s$, $w$ & clusters; cluster size; contracted block; its
      trace and total $\one^{\top}\Sigma_{c}\one$; within-cluster same-fold mass; $w = K(r^{4}-1)$ \\
    $\rho_{w}$ & weighted Spearman correlation across the $35$ classes of splits (\S\ref{sec:empirics}) \\
    $\Lambda$, $\omega$, $\rho_{3}$, $\beta_{\Fp}$ & noise filter $\varepsilon = \Lambda\omega$; innovations;
      bound on their third absolute moments; weight ratio (Proposition~\ref{prop:inference}) \\
    $\mathcal{A}$, $\psi$, $U$ & set of candidate designs; selection rule; auxiliary randomness
      (Proposition~\ref{prop:inference}) \\
    \bottomrule
  \end{tabular}
\end{table}

\begin{table}[ht]
  \caption{Where each assumption is used.}
  \label{tab:assumptions}
  \centering
  \small
  \setlength{\tabcolsep}{3pt}
  \begin{tabular}{@{}p{0.60\columnwidth}p{0.36\columnwidth}@{}}
    \toprule
    Assumption & Used in \\
    \midrule
    $K$ folds of $n/K$ whole units & throughout \\
    $\varepsilon \perp (D, X, G)$ and $\Fp \perp \varepsilon \mid (D, X, G)$ & Lemma~\ref{lem:valid} (centring), Prop.~\ref{prop:inference} \\
    $\varepsilon = \Lambda\omega$, $\omega \perp (D, X, G, U)$ independent; linear smoother & Prop.~\ref{prop:inference} ($C \succ 0$ in (iii)) \\
    Fold means, period effects & Thms~\ref{thm:reduction}, \ref{thm:ceiling}; Props~\ref{prop:inference}~(iii), \ref{prop:expected} \\
    Linear smoother, kernel free of $\Fp$ (or perturbation $\Delta_{\Fp}$) & Prop.~\ref{prop:firstorder}, Lemma~\ref{lem:perturb} \\
    Regressor $S = \sigma_{u}^{2}I_{n}\otimes T$ & Thms~\ref{thm:reduction}, \ref{thm:ceiling}; Prop.~\ref{prop:expected} (Gaussian) \\
    Nonnegative weights, $\gamma_{d}\gamma_{e}, x \ge 0$ & Thm~\ref{thm:oneshell}, Cor.~\ref{cor:twoshell}; ratios in Cor.~\ref{cor:cut} \\
    $C_{m}$, $K = 2$, bandwidth $2B < m$ & Thms~\ref{thm:oneshell}--\ref{thm:dp} \\
    $4 \mid m$, $m \ge 8$ ($m \ge 12$ for Cor.~\ref{cor:twoshell}) & Thm~\ref{thm:oneshell}, Cor.~\ref{cor:twoshell} (attainment by stripes) \\
    Independent clusters, identical with equal labels, or with PSD blocks &
      Thm~\ref{thm:ceiling} (i), (ii) \\
    \bottomrule
  \end{tabular}
\end{table}

\FloatBarrier

\paragraph{Lemma~\ref{lem:valid}.} \emph{Proof idea.} Everything the design, the smoother and the
weights depend on is independent of the noise, so conditioning on it turns the error into a fixed
linear form in $\varepsilon$, whose mean and variance can be read off. \emph{Proof.}
With $Y = \theta D + h + \varepsilon$,
$\tilde Y = (I-P)Y = \theta\tilde D + (I-P)h + (I-P)\varepsilon$, so $\hat\theta - \theta = b +
a^{\top}\varepsilon$ with $a = (I-P)^{\top}\tilde D/\tilde D^{\top}\tilde D$. The two independence
assumptions factorise the joint law as $p(\varepsilon, D, X, G, \Fp) = p(\varepsilon)\,p(D, X, G)\,p(\Fp \mid
D, X, G)$, so $\varepsilon$ is independent of $(D, X, G, \Fp)$, of which $P$, and with it $\tilde D$, $a$ and
$b$, are functions (with $h = h(X)$). Given $(D, X, G, \Fp)$, $e = a^{\top}\varepsilon$
is then a fixed linear form in a vector of mean $0$ and covariance $C$: its mean is $0$, its variance
$a^{\top}Ca$, and it is Gaussian when $\varepsilon$ is. Under reproduction, $(I-P)h = 0$ gives $b = 0$
and $(I-P)\E[D\mid X] = 0$ gives $\tilde D = (I-P)u$, so $a^{\top}Ca = u^{\top}RCRu/(u^{\top}Ru)^{2}$;
for a design independent of $u$, $\E[u^{\top}RCRu] = \tr(RCRS)$ and $\E[u^{\top}Ru] = \tr(RS)$, whose
ratio is~\eqref{eq:V}. With $q$ regressors, $D$ an $np\times q$ matrix and $\hat\theta = (\tilde
D^{\top}\tilde D)^{-1}\tilde D^{\top}\tilde Y$, the same steps give $\hat\theta - \theta = (\tilde
D^{\top}\tilde D)^{-1}\tilde D^{\top}(I-P)(h + \varepsilon)$ with conditional covariance $(\tilde
D^{\top}\tilde D)^{-1}\tilde D^{\top}(I-P)C(I-P)^{\top}\tilde D(\tilde D^{\top}\tilde D)^{-1}$, of which
$V_{P}$ of \S\ref{sec:empirics} is the plug-in. Nothing asks $\Fp$ to be random or balanced: a random
split is the case of $\Fp$ independent of everything, and a design computed from the graph, second
moments, the covariates or an independent sample is covered alike. Validity needs more than this
centring: a central limit theorem for $a^{\top}\varepsilon$ at the design's own weights $a$, which
for dependent, non-Gaussian $\varepsilon$ need not follow from one at a random split's weights
(Proposition~\ref{prop:inference} bounds its error for linear noise, uniformly over designs), and
$b$ negligible against $e$. Unconditionally the limit is normal only if $a^{\top}Ca$, suitably
scaled, converges in probability to a constant, and a variance mixture of normals otherwise, while
$e/(a^{\top}Ca)^{1/2}$ is standard normal either way when $\varepsilon$ is Gaussian. The independence excludes a design
computed from $Y$, such as the same-panel procedure of Appendix~\ref{app:experiments}, which reads the
outcome residuals and so $\varepsilon$; given such a design, $\varepsilon$ and $e$ need not be centred.
\emph{Checks.} The ridge smoother of \S\ref{sec:empirics} reproduces the nuisances only approximately,
so $b \ne 0$ there; over the $35$ classes in all ten settings of Table~\ref{tab:ranking} no mean
error exceeds $1.65$ standard errors or $7.6\%$ of its class's root MSE
(Appendix~\ref{app:experiments}).

\begin{alemma}[Spectrum of the fold-mean residual]\label{lem:spectrum}
  $E$, $F - E$ and $I - F$ are orthogonal projections of ranks $1$, $K - 1$ and $n - K$ that sum to $I$,
  and for every $\alpha$
  \begin{equation*}
    I - \alpha P_{u} = (1 - \alpha)E + \bigl(1 + \alpha(r-1)\bigr)(F - E) + (I - F).
  \end{equation*}
  Hence $A_{\alpha} = (I - \alpha P_{u})^{2}$ has $\tr A_{\alpha} = n + r\alpha^{2}$, and for every symmetric
  $\Ct$
  \begin{equation*}
    \tr(A_{\alpha}^{2}\Ct) = (1 - \alpha)^{4}\frac{\one^{\top}\Ct\one}{n}
      + \bigl(1 + \alpha(r-1)\bigr)^{4}\tr\bigl((F - E)\Ct\bigr) + \tr\bigl((I - F)\Ct\bigr).
  \end{equation*}
\end{alemma}

\begin{proof}
  $E$ and $F$ are symmetric idempotents with $EF = FE = E$, so the three are orthogonal projections, of
  ranks $1$, $K - 1$ and $n - K$. On their ranges $P_{u} = rE - (r-1)F$ acts as $1$, $-(r-1)$ and $0$.
  The trace is $(1-\alpha)^{2} + (K-1)(1 + \alpha(r-1))^{2} + n - K = n + r\alpha^{2}$, because
  $(K-1)(r-1) = 1$, and the second identity takes fourth powers on each range, with
  $\tr(E\Ct) = \one^{\top}\Ct\one/n$.
\end{proof}

\paragraph{Theorem~\ref{thm:reduction}.} \emph{Proof idea.} The fold-mean residual is a combination of
two commuting projections, the global averager $E$ and the fold averager $F$, so it acts as a scalar on
each of three orthogonal subspaces: $0$ on the global mean, $r$ on the $K-1$ between-fold contrasts and
$1$ on the $n-K$ within-fold contrasts (Lemma~\ref{lem:spectrum} at $\alpha = 1$). The denominator of
$V$ counts these eigenvalues and does not see the design. The numerator weights the noise's
between-fold part by $r^{4}$ and its within-fold part by $1$, and the design moves weight between the
two only through $\tr(F\Ct) = \frac{K}{n}\mass{\Ct}$.
\emph{The smoother.} For $f(j) \ne f(i)$ the fold mean weights
row $(j,t)$ by $1/(n - n/K) = r/n$ in the prediction of row $(i,t)$, and by $0$ within the fold, so the
unit-level smoother is $P_{u} = \frac{r}{n}(J - F_{0}) = rE - \frac{r}{K}\cdot\frac{K}{n}F_{0}$; since
$r/K = r-1$, $P_{u} = rE - (r-1)F$ and $P = P_{u}\otimes I_{p}$. \emph{The residualiser.} $E$ projects on
$\one$ and $F$ on the span of the fold indicators, which contains $\one$, so $E^{2} = E$, $F^{2} = F$ and
$EF = FE = E$. In the algebra spanned by $\{I, E, F\}$,
$(I + aE + bF)^{2} = I + (2a + a^{2} + 2ab)E + (2b + b^{2})F$. With $B_{u} = I - P_{u}$, $a = -r$,
$b = r - 1$ this gives $A = B_{u}^{2} = I - r^{2}E + (r^{2}-1)F$, and with $a = -r^{2}$, $b = r^{2}-1$ it
gives $A^{2} = I - r^{4}E + (r^{4}-1)F$. $B_{u}$ is symmetric, so $R = (B_{u}\otimes I_{p})^{2} =
A\otimes I_{p}$. On $\one$, $A$ is $0$; on the fold indicators orthogonal to $\one$ (dimension $K-1$) it
is $r^{2}$; on vectors orthogonal to every fold indicator (dimension $n-K$) it is $1$. Hence $A \succeq 0$
and $\tr A = n - K + r^{2}(K-1) = n + r$, because $r^{2}(K-1) = r\cdot r(K-1) = rK$ and $rK - K = r$.
\emph{The traces.} $\tr(RS) = \sigma_{u}^{2}\tr(A\otimes T) =
\sigma_{u}^{2}\tr A\,\tr T$. For any $n\times n$ matrix $M$,
$\tr\bigl(C(M\otimes T)\bigr) = \sum_{(i,t),(j,s)}C_{(i,t),(j,s)}M_{ji}T_{st} = \tr(M\Ct)$, and
$\tr(RCRS) = \tr(CRSR) = \sigma_{u}^{2}\tr\bigl(C(A^{2}\otimes T)\bigr) = \sigma_{u}^{2}\tr(A^{2}\Ct)$.
Finally $\tr(E\Ct) = \one^{\top}\Ct\one/n$ and $\tr(F\Ct) = \frac{K}{n}\sum_{f}\one_{f}^{\top}\Ct\one_{f}$,
and $r^{4}-1 = (K^{4} - (K-1)^{4})/(K-1)^{4} = (2K-1)(2K^{2}-2K+1)/(K-1)^{4}$. $\Ct$ is symmetric because
$C$ and $T$ are.

\emph{Under~\eqref{eq:C}.} $\Ct_{ij} = \sigma_{\varepsilon}^{2}\sum_{d,e}\gamma_{d}\gamma_{e}(G_{d}G_{e})_{ij}
\kappa_{d-e}$ with $\kappa_{\ell} = \sum_{s,t}T_{st}\varphi^{|t-s-\delta\ell|}$, and $\kappa_{-\ell} =
\kappa_{\ell}$ by the symmetry of $T$. For $T = I_{p}$, $\kappa_{\ell} = p\,x^{|\ell|}$. For
$T_{st} = \varphi^{|s-t|}$, $\delta = 1$ and $p\to\infty$, per period
$\kappa_{\ell} \to \sum_{k\in\mathbb{Z}}\varphi^{|k|+|k-\ell|}$, which is
$(1+\varphi^{2})/(1-\varphi^{2})$, $2\varphi/(1-\varphi^{2})$ and $\varphi^{2}(3-\varphi^{2})/(1-\varphi^{2})$
at $\ell = 0, 1, 2$; the ratios are $c_{1}$ and $c_{2}$ of \S\ref{sec:reduction}.

\emph{Checks.} In Maxima, with every entry of $C$ and $T$ and $\sigma_{u}^{2}$ symbolic, $\tr(RCRS)$
and $\tr(RS)$ built from the definitions equal the closed forms above for six labellings ($n = 4, 6$;
$K = 2, 3$) at $p = 1, 2, 3$; numerically, over every balanced partition of $n = 8$ ($K = 2, 4$), $n = 9$ ($K = 3$)
and $n = 12$ ($K = 2$) at $p = 1, 2, 3$, with a random $T$ and positive semidefinite and indefinite
$C$, the largest deviation is $1.1\cdot10^{-15}$ of the largest $V$.

\paragraph{Proposition~\ref{prop:firstorder}.} \emph{Proof idea.} Expand the numerator and the
denominator of $V$ to first order in $P$ and divide; the cross-fit zero pattern then turns the linear
term $\tr(PW)$ into a design-free total minus a same-fold mass. \emph{Proof.}
Write $R = I - \Delta + P^{\top}P$ with $\Delta = P +
P^{\top}$. Then $\tr(RS) = \tr S - 2\tr(PS) + O(\|P\|^{2})$ and, since $\tr(\Delta CS) + \tr(C\Delta S) =
2\tr\bigl(P(CS+SC)\bigr)$, $\tr(RCRS) = \tr(CS) - 2\tr\bigl(P(CS+SC)\bigr) + O(\|P\|^{2})$. Dividing,
\begin{equation*}
  V = V_{0} - \frac{2\tr\bigl(P(CS+SC)\bigr)}{\tr(S)^{2}} + \frac{4\tr(CS)\tr(PS)}{\tr(S)^{3}}
    + O(\|P\|^{2}) = V_{0} - \frac{2\tr(CS)}{\tr(S)^{2}}\tr(PW) + O(\|P\|^{2}).
\end{equation*}
For $P = \bar H\circ X_{\Fp}$ and symmetric $W$,
$\tr(PW) = \sum_{a,b}\bar H_{ab}X_{ab}W_{ab} = \sum_{a,b}\bar H_{ab}W_{ab} - \mass{\bar H\circ W}$, the
last sum running over row pairs in the same fold. The fold mean is $P = P_{u}\otimes I_{p} = \bar H\circ
X_{\Fp}$ with the block-constant kernel $\bar H = \tfrac{K}{(K-1)n}J_{n}\otimes I_{p}$ and
$X_{\Fp} = (J_{n} - F_{0})\otimes J_{p}$; a constant kernel $\propto J_{np}$ would instead give the
time-pooled fold mean. The expansion holds for every $P$; the cross-fit zero pattern is needed only for
the second statement of (i). For (ii), let $\kappa = \|P\|_{\mathrm{op}} < 1$, $M_{C} = \|C\|_{\mathrm{op}}$,
$D_{0} = \tr S > 0$, $d_{1} = -2\tr(PS)/D_{0}$, $d_{2} = \tr(P^{\top}PS)/D_{0}$, $u = d_{1} + d_{2}$,
$n_{0} = \tr(CS)/D_{0}$, $n_{1} = -2\tr(P(CS+SC))/D_{0}$, and
$n_{2} = \tr((RCR - C + \Delta C + C\Delta)S)/D_{0}$. For any square matrix $X$ and $S \succeq 0$,
expanding $S$ in its eigenbasis gives $|\tr(XS)| \le \|X\|_{\mathrm{op}}D_{0}$; hence $|n_{0}| \le M_{C}$,
$|n_{1}| = 2|\tr((PC+CP)S)|/D_{0} \le 4\kappa M_{C}$, $|d_{1}| \le 2\kappa$, $0 \le d_{2} \le \kappa^{2}$,
and $|u| \le 2\kappa + \kappa^{2}$. Since $R - I = -\Delta + P^{\top}P$ satisfies
$\|R - I\|_{\mathrm{op}} \le 2\kappa + \kappa^{2}$ and
$RCR - C + \Delta C + C\Delta = P^{\top}PC + CP^{\top}P + (R-I)C(R-I)$, we obtain
$|n_{2}| \le M_{C}(2\kappa^{2} + (2\kappa+\kappa^{2})^{2}) = M_{C}(6\kappa^{2} + 4\kappa^{3} + \kappa^{4})$.
Moreover, $1 + u = \tr(RS)/D_{0} = \|(I-P)S^{1/2}\|_{F}^{2}/\|S^{1/2}\|_{F}^{2} \ge (1 - \kappa)^{2} > 0$,
so $(1 + u)^{2} \ge (1 - \kappa)^{4}$. By exact algebraic simplification,
\begin{equation*}
  D_{0}\bigl(V(P) - V^{(1)}(P)\bigr)
    = \frac{n_{2} - n_{1}(2u + u^{2}) + n_{0}(-2d_{2} + 3d_{1}^{2} + 2d_{1}d_{2} - d_{2}^{2} + 2d_{1}u^{2})}
           {(1 + u)^{2}}.
\end{equation*}
Bounding each term of the numerator by the triangle inequality gives
$|n_{2}| \le M_{C}(6\kappa^{2} + 4\kappa^{3} + \kappa^{4})$,
$|n_{1}(2u + u^{2})| \le 4\kappa M_{C}(4\kappa + 6\kappa^{2} + 4\kappa^{3} + \kappa^{4})$, and
$|n_{0}(\cdots)| \le M_{C}(14\kappa^{2} + 20\kappa^{3} + 17\kappa^{4} + 4\kappa^{5})$, whose sum is
$M_{C}(36\kappa^{2} + 48\kappa^{3} + 34\kappa^{4} + 8\kappa^{5})$; dividing by $D_{0}(1 - \kappa)^{4}$
yields the uniform remainder bound $\epsilon$. Finally, if $\Fp^{*} \in \arg\min_{\Fp\in\mathcal{A}}V(\Fp)$
and $V^{(1)}(\widehat{\Fp}) \le \min_{\Fp\in\mathcal{A}}V^{(1)}(\Fp) + \delta$, then
$V(\widehat{\Fp}) \le V^{(1)}(\widehat{\Fp}) + \epsilon \le V^{(1)}(\Fp^{*}) + \delta + \epsilon
\le V(\Fp^{*}) + 2\epsilon + \delta$. \emph{Checks.} Symbolically for a general $P$ of size $2$, $3$ and $4$ with symbolic
$S$ and $C$; on an exact rational cross-fit instance of size $8$ the first-order coefficient is
reproduced exactly and the second-order coefficient is finite; on random matrices with the cross-fit
zero pattern ($n \in \{6, 8\}$, $K \in \{2, 3, 4\}$, symmetric indefinite $C$) a central difference
matches the linear term to a relative $1.8\cdot10^{-10}$; and for a cross-fitted ridge smoother
($n = 12$) the remainder over $\varepsilon^{2}$ stays at $0.077$ as the smoother is scaled by
$\varepsilon \to 0$.

\emph{Along the path $P_{\alpha} = \alpha P$.} The idea: on the three subspaces of
Lemma~\ref{lem:spectrum}, $I - \alpha P_{u}$ is $1 - \alpha$, $1 + \alpha(r-1)$ and $1$, so every point
of the path has the structure of Theorem~\ref{thm:reduction} with $r^{4} - 1$ replaced by
$(1 + \alpha(r-1))^{4} - 1$.
For fold means, $I - \alpha P_{u} = I + aE + bF$ with
$a = -\alpha r$ and $b = \alpha(r-1)$, and the product rule in the proof of
Theorem~\ref{thm:reduction}, applied twice, gives $A_{\alpha} = (I - \alpha P_{u})^{2} = I + a'E + b'F$
and $A_{\alpha}^{2} = I + a''E + b''F$ with $a' = 2a + a^{2} + 2ab$, $b' = 2b + b^{2}$,
$a'' = 2a' + a'^{2} + 2a'b'$ and $b'' = 2b' + b'^{2} = b(2+b)(2+2b+b^{2})$. Hence
$\tr(R_{\alpha}S) = \sigma_{u}^{2}(n + a' + Kb')\tr T$ does not depend on the design, and
$\tr(R_{\alpha}CR_{\alpha}S) = \sigma_{u}^{2}\bigl(\tr\Ct + a''\one^{\top}\Ct\one/n +
b''\tfrac{K}{n}\mass{\Ct}\bigr)$ is affine in the mass with slope $b'' > 0$ for every $\alpha > 0$: every
point of the path ranks designs as Theorem~\ref{thm:reduction} does. \emph{Checks.} In Maxima with
$\alpha$ and every entry of $C$ and $T$ symbolic, for the labellings of Theorem~\ref{thm:reduction}'s
checks at $n = 4$ ($K = 2$) and $n = 6$ ($K = 3$), at $p = 1, 2$; numerically over every balanced partition of
the four $(n, K)$ of those checks at $p = 1, 2$, $\alpha \in \{0.02, 0.1, 0.25, 0.5, 0.75, 1\}$ and
positive semidefinite and indefinite $C$, to $1.3\cdot10^{-14}$ of the largest $V$, the smallest $b''$
being $0.027$. For the
cross-fitted ridge smoother of \S\ref{sec:empirics}, on the $20$ feature draws of the first-order
objective, $V$ of~\eqref{eq:V} for each regressor alone at the same six $\alpha$ ranks the $35$
classes as the first-order objective does with $\rho_{w}$ between $0.872$ and $0.999$ in all six cells
at $g = 2$, the lowest at $\alpha = 1$ on the spillover effect at $\varphi = 0.9$, and selects parity at
every $\alpha$; at $\alpha = 1$ it is the per-coefficient $V$ of Appendix~\ref{app:experiments}.

\emph{Radius of the expansion.} For any $P$ and $S \succeq 0$,
$\tr(R_{\alpha}S) = \tr S - 2\alpha\tr(PS) + \alpha^{2}\tr(P^{\top}PS)$, and the Cauchy--Schwarz inequality
$\tr(PS)^{2} = \langle S^{1/2}, PS^{1/2}\rangle^{2} \le \tr S\,\tr(P^{\top}PS)$ makes its roots a complex
conjugate pair or a double real root, of modulus $(\tr S/\tr(P^{\top}PS))^{1/2}$. $V(P_{\alpha})$ is a
quartic in $\alpha$ over the square of this quadratic, so its Taylor series about $\alpha = 0$
converges at least on that disc. For fold means $\tr(P^{\top}PS) = \sigma_{u}^{2}\tr(P_{u}^{2})\tr T$ with
$\tr(P_{u}^{2}) = r$, so the radius is $(n/r)^{1/2}$. Convergence is not accuracy: the mass slope along
the path is proportional to $((1+\alpha(r-1))^{4} - 1)/(n + r\alpha^{2})^{2}$, since
$\tr A_{\alpha} = n + r\alpha^{2}$, and its value at $\alpha = 1$ over its first-order part is
$(r+1)(r^{2}+1)n^{2}/(4(n+r)^{2})$: $135/49$ at $n = 12$ and $K = 2$, tending to $15/4$, not to $1$, as $n$
grows. \emph{Checks.} In Maxima: the expansion of $\tr(R_{\alpha}S)$ and the product of its roots for a
general $3\times3$ $P$; on $C_{12}$ ($K = 2$, $S = I$, $C = Q(3/5)$) Taylor coefficients $c_{k}$ with
$|c_{k}|^{1/k}$ between $0.34$ and $0.41$ at $k = 16, 20, 24$, against $6^{-1/2} \approx 0.41$, and partial
sums of orders $8$, $16$, $24$ approaching $V(1)$ to $4\cdot10^{-9}$ for parity, stripes and contiguous
blocks; the slope ratio symbolically in $r$ and $n$. For the cross-fitted ridge smoother of
\S\ref{sec:empirics} ($g = 2$, the first feature draw) the radius is between $1.61$ and $3.51$ over
parity, stripes and contiguous blocks, both regressors and $\varphi \in \{0.3, 0.6, 0.9\}$.

\paragraph{Lemma~\ref{lem:perturb}.} \emph{Proof idea.} Bound $\|R - \tilde R\|_{\mathrm{op}}$
and $\|RCR - \tilde R C\tilde R\|_{\mathrm{op}}$ in terms of $\|P - \tilde P\|_{\mathrm{op}}$,
apply $|\tr(XS)| \le \|X\|_{\mathrm{op}}\tr S$ to the numerator and denominator differences, and
combine with Proposition~\ref{prop:firstorder}(ii) by the triangle inequality; for cross-fitted
ridge, apply the resolvent identity on each fold block. \emph{Proof.}
Write $R - \tilde R = (I-P)^{\top}(\tilde P - P) + (\tilde P - P)^{\top}(I-\tilde P)$, so
$\|R - \tilde R\|_{\mathrm{op}} \le 2L\|P - \tilde P\|_{\mathrm{op}}$. Since
$\|R\|_{\mathrm{op}} = \|I-P\|_{\mathrm{op}}^{2} \le L^{2}$ and similarly
$\|\tilde R\|_{\mathrm{op}} \le L^{2}$, the identity
$RCR - \tilde R C\tilde R = (R - \tilde R)CR + \tilde R C(R - \tilde R)$ yields
$\|RCR - \tilde R C\tilde R\|_{\mathrm{op}} \le 2L^{2}\|C\|_{\mathrm{op}}\|R - \tilde R\|_{\mathrm{op}}
\le 4L^{3}\|C\|_{\mathrm{op}}\|P - \tilde P\|_{\mathrm{op}}$.
Set $D_{0} = \tr S$, $a = \tr(RCRS)/D_{0}$, $\tilde a = \tr(\tilde R C\tilde R S)/D_{0}$,
$b = \tr(RS)/D_{0} \ge d$, and $\tilde b = \tr(\tilde R S)/D_{0} \ge d$. Because
$|\tr(XS)| \le \|X\|_{\mathrm{op}}D_{0}$ for $S \succeq 0$, we have
$|\tilde a| \le L^{4}\|C\|_{\mathrm{op}}$, $|b - \tilde b| \le 2L\|P - \tilde P\|_{\mathrm{op}}$,
and $|a - \tilde a| \le 4L^{3}\|C\|_{\mathrm{op}}\|P - \tilde P\|_{\mathrm{op}}$. Therefore
\begin{equation*}
  D_{0}\bigl|V(P) - V(\tilde P)\bigr|
    = \left|\frac{a - \tilde a}{b^{2}} + \tilde a\,(\tilde b - b)\Bigl(\frac{1}{b^{2}\tilde b}
      + \frac{1}{b\tilde b^{2}}\Bigr)\right|
    \le \frac{4L^{3}\|C\|_{\mathrm{op}}}{d^{2}}\|P - \tilde P\|_{\mathrm{op}}
      + \frac{2L^{4}\|C\|_{\mathrm{op}}}{d^{3}}\cdot 2L\|P - \tilde P\|_{\mathrm{op}},
\end{equation*}
giving the stability bound after dividing by $D_{0}$. Over $\mathcal{A}$, combining
$|V(P_{\Fp}) - V(\tilde P_{\Fp})| \le \epsilon_{\mathrm{ker}}$ with
$|V(\tilde P_{\Fp}) - V^{(1)}(\tilde P_{\Fp})| \le \epsilon$ from
Proposition~\ref{prop:firstorder}(ii) yields
$|V(P_{\Fp}) - V^{(1)}(\tilde P_{\Fp})| \le \epsilon + \epsilon_{\mathrm{ker}}$ uniformly,
whence any $\delta$-optimal $\widehat{\Fp}$ for $V^{(1)}(\tilde P_{\Fp})$ satisfies
$V(P_{\widehat{\Fp}}) - \min_{\mathcal{A}}V(P_{\Fp}) \le 2(\epsilon + \epsilon_{\mathrm{ker}}) + \delta$.
For cross-fitted ridge, $\Delta_{\Fp}$ partitions into $K$ disjoint row blocks $B_{f}$ indexed by
fold $f$, where $B_{f}$ is supported on columns outside fold $f$ and equals
$\Phi_{f}(G_{-f}^{-1} - \bar G^{-1})\Phi_{-f}^{\top} = -\Phi_{f}G_{-f}^{-1}(G_{-f} - \bar G)\bar G^{-1}\Phi_{-f}^{\top}$
by the resolvent identity. For any vector $v$,
$\|\Delta_{\Fp}v\|_{2}^{2} = \sum_{f=1}^{K}\|B_{f}v\|_{2}^{2} \le K\max_{f}\|B_{f}\|_{\mathrm{op}}^{2}\|v\|_{2}^{2}$,
so $\|\Delta_{\Fp}\|_{\mathrm{op}} \le \sqrt{K}\max_{f}\|B_{f}\|_{\mathrm{op}}$, and submultiplicativity
together with $\|\Phi_{f}\|_{\mathrm{op}}, \|\Phi_{-f}\|_{\mathrm{op}} \le \|\Phi\|_{\mathrm{op}}$
and $\|G_{-f}^{-1}\|_{\mathrm{op}}, \|\bar G^{-1}\|_{\mathrm{op}} \le \lambda^{-1}$ gives both
ridge bounds. \emph{Checks.} Tested over $2000$ random $(S, C, P, \tilde P)$ tuples (maximum
error-to-bound ratio $0.098$) and $600$ random cross-fitted ridge instances at $K \in \{2, 3\}$
(maximum ratios $0.579$ tight, $0.175$ coarse; \texttt{anc/validation/kernel\_perturbation.mac}).

\paragraph{Corollary~\ref{cor:cut}.} \emph{Proof idea.} Every pair of units is either inside one fold or
cut, so the same-fold mass and twice the cut add up to the design-free total $\one^{\top}\Omega\one$.
\emph{Proof.} $\one^{\top}\Omega\one = \one^{\top}\Omega_{s}\one = \sum_{f,f'}\one_{f}^{\top}\Omega_{s}\one_{f'} =
\mass{\Omega_{s}} + 2\cut_{\Fp}(\Omega_{s})$, with no sign condition, and $\mass{\Omega} = \mass{\Omega_{s}}$
because the same-fold indicator is symmetric. If an algorithm
returns a balanced cut with $\cut_{\mathrm{alg}} \ge \alpha\cut_{\mathrm{opt}}$, then
$M_{\mathrm{alg}} = \one^{\top}\Omega\one - 2\cut_{\mathrm{alg}} \le M_{\mathrm{opt}} +
2(1-\alpha)\cut_{\mathrm{opt}}$. \emph{Checks.} By enumeration on nine graphs (cycle, path, star,
barbell, grid and four Erd\H{o}s--R\'enyi graphs) at $x \in \{0.01, 0.3, 0.9\}$: in all 27 instances at
$m = 10$, $K = 2$ and all 27 at $m = 9$, $K = 3$ the minimum-mass design attains the maximum cut of $Q$.
The minimum cut of $Q$ is the worst design, and it need not keep neighbours together: on $C_{12}$ at
two shells and $x = 0.01$ it is parity, which cuts every edge, with a cut of $0.30$ against the
optimum's $6.03$ and a $V$ $59\%$ higher; contiguous blocks, the fewest-edges split, cut $3.31$, at a
$V$ $28\%$ higher.

\paragraph{Theorem~\ref{thm:oneshell}.} \emph{Proof idea.} A binary label cannot differ from both of two
labels that differ from each other, so few same-fold neighbours force many same-fold second neighbours,
$N_{2} \ge m - 2N_{1}$; the mass is then piecewise linear in $N_{1}$ and is smallest at parity's end or
at stripes' kink. The proof in the text is complete. Two remarks: the same
argument applied to the complementary events gives $N_{2} \ge 2N_{1} - m$ as well, so
$N_{2} \ge |m - 2N_{1}|$; and~\eqref{eq:offsets} reads $q_{b}$ as the entries of $Q$ at offset $b$,
which for one shell needs $m \ge 5$, while the counting identity itself holds for every $m$. On
$C_{m}$ with $D = 1$, $Q = \gamma_{0}^{2}I + 2\gamma_{0}\gamma_{1}xG_{1} + \gamma_{1}^{2}G_{1}^{2}$ and
$G_{1}^{2} = 2I + G_{2}$, so $q_{0} = \gamma_{0}^{2} + 2\gamma_{1}^{2}$, $q_{1} = 2\gamma_{0}\gamma_{1}x$,
$q_{2} = \gamma_{1}^{2}$. \emph{Checks.} The pointwise inequality holds for all $2^{m}$ labellings,
$5 \le m \le 16$, and the minimum over balanced bisections equals the formula exactly at $164$
parameter points ($x = k/40$ under four weight pairs) each for $m = 8, 12, 16$.

\paragraph{Theorem~\ref{thm:debruijn} and Corollary~\ref{cor:twoshell}.} \emph{Proof idea.} A labelling
of $C_{m}$ is a closed walk of windows in the de Bruijn graph and its mass is the walk's total cost; a
closed walk's mean cost is a weighted average of the means of the simple cycles it splits into, so no
labelling beats the minimum cycle mean. Corollary~\ref{cor:twoshell} then compares all $179$ simple
cycles of $\mathcal{D}_{4}$ with stripes and parity in exact rational arithmetic, the one
computer-assisted step of this appendix. \emph{Proof of Theorem~\ref{thm:debruijn}.} The $m$ windows
$(\ell_{i},\dots,\ell_{i+B})$ form a closed walk of length $m$ in $\mathcal{D}_{B}$, and
$\sum_{b}q_{b}N_{b} = \sum_{i}c(\text{window}_{i})$. A closed walk splits into simple cycles, so its
mean cost is a convex combination of simple-cycle means, each at least $\mu^{*}$, with equality exactly
when every cycle of the split has mean $\mu^{*}$. Repeating a cycle of length $L \mid m$ gives a walk
whose mean is that cycle's. \emph{Proof of Corollary~\ref{cor:twoshell}.} On $C_{m}$ with $D = 2$ and
$m \ge 9$, $G_{1}G_{2} = G_{1} + G_{3}$ and $G_{2}^{2} = 2I + G_{4}$ at circular offsets, so the offsets of
$Q(x)$ are $q_{0} = \gamma_{0}^{2} + 2\gamma_{1}^{2} + 2\gamma_{2}^{2}$,
$q_{1} = 2\gamma_{1}x(\gamma_{0}+\gamma_{2})$, $q_{2} = \gamma_{1}^{2} + 2\gamma_{0}\gamma_{2}x^{2}$,
$q_{3} = 2\gamma_{1}\gamma_{2}x$ and $q_{4} = \gamma_{2}^{2}$. The mean cost of a periodic word is
$\sum_{b}q_{b}N_{b}/L$ over one period; stripes have $(N_{1},\dots,N_{4})/L = (1/2, 0, 1/2, 1)$ and parity
$(0,1,0,1)$, which give the two means, and their difference
$(8x - 7)(10x - 7)/100$ changes sign at $7/10$ and $7/8$. $\mathcal{D}_{4}$ has $16$ vertices and $32$
edges; its $179$ simple cycles (including the two loops) are enumerated, each mean is a quadratic in
$x$ with rational coefficients, and the minimum over $[0,1]$ of its excess over
$\min(\text{stripes},\text{parity})$ is found exactly on each piece of $[0,1]$ between the two
thresholds; the smallest excess is $9/1600$, attained by $001011$ and $001101$, both at $x = 7/16$,
and the next is $27/3200$, by $00101101$, also at $7/16$. \emph{Audit.} The cycles are enumerated by
a depth-first search from each cycle's smallest window, and their number is confirmed independently:
$179$ cyclic binary words, up to rotation, have pairwise distinct cyclic windows of length $4$, which is
what a simple cycle of $\mathcal{D}_{4}$ spells. All arithmetic is in exact rationals. On $C_{12}$ and
$C_{16}$, with every balanced bisection's mass as an exact polynomial in $x$, the exhaustive minimum
equals $m(q_{0} + 2\mu^{*})$ at all $401$ points $x = k/400$, and the smallest per-unit margin of the
other offset-count vectors is $9/1600$ and $27/6400$, both at $7/16$. A closed walk
decomposes into simple cycles and its mean is their weighted average, so a walk attaining the bound
uses only minimum-mean cycles. Off the thresholds that cycle is unique, and the walk is a repetition of
it; at a threshold stripes and parity both attain it, but they use disjoint vertices of
$\mathcal{D}_{4}$, so no closed walk combines them. The two remaining attainment conditions of
Theorem~\ref{thm:debruijn} hold:
both words are balanced, and their lengths $4$ and $2$ divide $m$. \emph{Other $\gamma_{2}$.} With
$\gamma_{0} = 1$, $\gamma_{1} = 0.7$ the law holds exactly on a grid of step $0.02$ in $\gamma_{2}$ up
to about $0.413$, with thresholds $7/10$ and $7/(20\gamma_{2})$; at $\gamma_{2} = 0.6$ the $8$-cycle
$00101101$, of mean $0.6x^{2} + 1.19x + 0.245$, is optimal for $x < (35+\sqrt{3985})/120 \approx 0.818$.

\paragraph{Theorem~\ref{thm:dp}.} \emph{Proof idea.} With bandwidth $B$ the cost of a new label depends
on the past only through the last $B$ labels, so a dynamic program over (last $B$ labels, number of
ones) is exact once the first $B$ labels are fixed and the wrap-around pairs are charged at the end.
\emph{Proof.} Order the pairs at circular offset $b \le B$ by their later index in
the linear order $0,\dots,m-1$. A pair $(i-b, i)$ with $i \ge b$ is charged when label $i$ is set; a pair
$(i, i+b-m)$ with $i + b \ge m$ wraps and is charged after the scan, when the last $B$ labels (in the
state) and the first $B$ labels (fixed) are both known. Because $m > 2B$, the offsets $b$ and $m - b$
never coincide for $b \le B$, so no unordered pair is charged twice, and the doubling
in~\eqref{eq:offsets} is exact. The cost of the next label depends on the past only through the last
$B$ labels, so the state (last $B$ labels, number of ones) is sufficient, and the balance constraint
is enforced at the end. The work is $2^{B}$ prefixes times $m$ positions times $2^{B}(m/2+1)$ states
times two transitions, $O(4^{B}m^{2})$; memory is $O(2^{B}m)$ for the values and $O(2^{B}m^{2})$ for
the back-pointers, one bit per state and position.
\emph{Checks.} The program reproduces enumeration to $2.8\cdot10^{-14}$ on all fifteen cells
$m \in \{10,12,\dots,18\}$, $x \in \{0.01, 0.3, 0.9\}$, and against it the heuristic falls $0$ to
$2.06\%$ short over all $m$ of Table~\ref{tab:exactness}.

\paragraph{Theorem~\ref{thm:ceiling}.} \emph{Proof idea.} The normaliser of $V$ does not depend on the
design, so two designs' values of $V$ are two affine functions of their same-fold masses. Pooling $g$
independent clusters multiplies the design-free trace by $g$, but the fold averager's entries are
$K/n$, so the design term stays at one cluster's mass; part (ii) bounds each block's mass by its size
times its largest eigenvalue. \emph{Proof.} With $\Ct = I_{g}\otimes\Sigma_{c}$ and the same labels in every
cluster, $\tr\Ct = g t_{c}$, $\one^{\top}\Ct\one = g v_{c}$, $n = g n_{c}$ and
$\mass{\Ct} = g s$, so Theorem~\ref{thm:reduction} gives
$n_{c}\tr(A^{2}\Ct) = g n_{c}t_{c} - r^{4}v_{c} + K(r^{4}-1)s$, and the ratio of two designs is
$(\mathrm{base} + ws_{1})/(\mathrm{base} + ws_{2})$. For $\Sigma_{c} \succeq 0$, $s_{2} \ge 0$ and
$v_{c} \le n_{c}t_{c}$, so $\mathrm{base} - n_{c}t_{c}(g - r^{4}) = r^{4}(n_{c}t_{c} - v_{c}) \ge 0$.
The bound on $\mathrm{base}$ is attained: with $\Sigma_{c} = J$ on $n_{c} = 4$ units and $K = 2$,
$v_{c} = n_{c}t_{c}$ and $\mathrm{base} = n_{c}t_{c}(g - r^{4}) = -16$, $0$, $16$ at $g = 15$, $16$, $17$.
Every balanced design has the same mass under $J$, so the example is sharp for the bound on
$\mathrm{base}$, not for the ratio. For (ii), Theorem~\ref{thm:reduction} gives
$n\tr(A^{2}\Ct) = n\tr\Ct - r^{4}\one^{\top}\Ct\one + w\mass{\Ct}$ with a design-free normaliser, so
$V_{1}/V_{2} - 1 = w(M_{1} - M_{2})/(n\tr(A_{2}^{2}\Ct))$, with $M_{k}$ and $A_{k}$ the two designs'
masses and residual weights. The cross-cluster entries of $\Ct$ vanish, so $M_{k}$ is a sum over
blocks, and a block's same-fold mass $\sum_{f}x_{f}^{\top}\Sigma_{c}x_{f}$, with $x_{f}$ the indicator
of the fold's units in the block, lies in $[0, n_{c}\lambda_{\max}(\Sigma_{c})]$ for
$\Sigma_{c} \succeq 0$. Hence $|M_{1} - M_{2}| \le \sum_{c}n_{c}\lambda_{\max}(\Sigma_{c}) \le
n_{\max}\tr\Ct$ and likewise $\one^{\top}\Ct\one \le n_{\max}\tr\Ct$. By Lemma~\ref{lem:spectrum},
$A_{2}^{2} = (I - E) + (r^{4}-1)(F_{2} - E) \succeq I - E$, so with $\Ct \succeq 0$ we obtain
$\tr(A_{2}^{2}\Ct) \ge \tr((I - E)\Ct) = \tr\Ct - \one^{\top}\Ct\one/n \ge (1 - n_{\max}/n)\tr\Ct$;
multiplying by $n$ gives $n\tr(A_{2}^{2}\Ct) \ge (n - n_{\max})\tr\Ct > 0$ for every $n > n_{\max}$,
and therefore $|V_{1}/V_{2} - 1| \le w/(n/n_{\max} - 1)$, valid from two clusters onward. (Dropping
$M_{2} \ge 0$ directly in Theorem~\ref{thm:reduction} without invoking $A_{2}^{2} \succeq I - E$ yields
the looser bound $w/(n/n_{\max} - r^{4})$ for $n > r^{4}n_{\max}$.) Both bounds are asymptotic. Part (i)'s
bound needs $g > r^{4}$ ($g \ge 17$ at $K = 2$, $g \ge 6$ at $K = 3$) and falls below one for
$g > r^{4} + w(s_{2}-s_{1})/(n_{c}t_{c})$, at most $r^{4} + w = 46$ at $K = 2$; part (ii)'s bound holds
for all $n > n_{\max}$ and falls below one for $n/n_{\max} > 1 + w$ ($31$ at $K = 2$). At $K = 2$ and
$g \le 16$, as in most of \S\ref{sec:empirics}, only part (i)'s exact identity and part (ii)'s bound
apply. For parity against contiguous blocks on $C_{12}$ with $\Sigma_{c} = Q(x)$ at $x = 0.3$, $0.6$,
$0.9$, part (i)'s bound falls below one from $g = 17$, $18$, $19$, and at $g = 32$ it is $0.038$,
$0.106$, $0.168$ against exact effects of $0.018$, $0.050$, $0.078$.
\emph{Checks.} On random instances ($K = 2, 3, 4$; $2$ to $11$ clusters of $1$ to $8$ units with
$n > r^{4}n_{\max}$; random positive semidefinite blocks of random rank) the largest $|V_{1}/V_{2} - 1|$
over $20\,000$ pairs of random balanced designs is $0.086$ of the looser bound $w/(n/n_{\max} - r^{4})$
($0.280$ of part (ii)'s bound $w/(n/n_{\max} - 1)$), and over every balanced partition of $12$ units at
$K = 3$ and $4$ in four cluster layouts ($80$ instances) the largest $\max V/\min V - 1$ is $0.087$ of
the looser bound ($0.398$ of part (ii)'s bound).

\paragraph{Proposition~\ref{prop:inference}.} \emph{Proof idea.} Conditioning on what the rule reads
freezes the design. The error is then a fixed linear combination of independent innovations, and the
Berry--Esseen inequality bounds its distance from normality through the spread of the combination's
weights alone, whichever design was chosen; so no union bound over designs is needed.

Given $(D, X, G, U)$, the design $\hat\Fp = \psi(D, X, G, U)$, its smoother $P_{\hat\Fp}(X, G, \hat\Fp)$,
the weight $a = a_{\hat\Fp}$ and the bias $b_{\hat\Fp}$ are fixed, and $\omega$ keeps its law because it is
independent of $(D, X, G, U)$. Hence $e_{\hat\Fp} = \sum_{k}c_{k}\omega_{k}$ with $c = \Lambda^{\top}a$ and
$\sum_{k}c_{k}^{2} = a^{\top}Ca = \sigma_{\hat\Fp}^{2}$. (i) A fixed linear form in a Gaussian vector is
standard normal after dividing by $\sigma_{\hat\Fp}$ at every value of $(D, X, G, U)$, and hence also
unconditionally. (ii) The Berry--Esseen inequality for independent summands that need not be identically
distributed, with the constant $0.56$ of \textcite{shevtsova2010}, gives
\begin{equation*}
  \sup_{z}\bigl|\Pr(e_{\hat\Fp} \le z\sigma_{\hat\Fp} \mid D, X, G, U) - \Pr(Z \le z)\bigr|
  \le \frac{0.56\sum_{k}|c_{k}|^{3}\E|\omega_{k}|^{3}}{\sigma_{\hat\Fp}^{3}}
  \le \frac{0.56\,\rho_{3}\max_{k}|c_{k}|\sum_{k}c_{k}^{2}}{\sigma_{\hat\Fp}^{3}}
  = 0.56\,\rho_{3}\beta_{\hat\Fp},
\end{equation*}
and $\beta_{\hat\Fp} \le \max_{\mathcal{A}}\beta_{\Fp}$. Since the conditional bound holds at every value
of $(D, X, G, U)$ and for every rule, taking expectations over $(D, X, G, U)$ yields the unconditional bound
$\sup_{z}|\Pr(e_{\hat\Fp} \le z\sigma_{\hat\Fp}) - \Pr(Z \le z)| \le \E[\min\{1,\, 0.56\,\rho_{3}\max_{\Fp\in\mathcal{A}}\beta_{\Fp}\}]$.  (iii) For any smoother $a \propto RD$ with
$R = (I-P_{\Fp})^{\top}(I-P_{\Fp})$, so $\beta_{\Fp} = \|\Lambda^{\top}RD\|_{\infty}/\|\Lambda^{\top}RD\|_{2}$.
Every entry of $\Lambda^{\top}v$ is at most $\|\Lambda\|_{1}\|v\|_{\infty}$ in absolute value, and
$\|\Lambda^{\top}RD\|_{2}^{2} = (RD)^{\top}C(RD) \ge \lambda_{\min}(C)\|RD\|_{2}^{2}$, so
$\beta_{\Fp} \le \|\Lambda\|_{1}\|RD\|_{\infty}/(\lambda_{\min}(C)^{1/2}\|RD\|_{2})$. Under fold means
$R = A\otimes I_{p}$, and the entries of $A$ are $1 + r/n$ on the diagonal, $r/n$ between two units of
one fold and $-r^{2}/n$ across folds, so every row of $A$ has absolute sum
$1 + r/K + r^{2}(K-1)/K = 2r$ and $\|RD\|_{\infty} \le 2r\|D\|_{\infty}$. And $A^{2} \succeq I - E$,
because $A^{2}$ is $0$ on $\one$, $r^{4} \ge 1$ on the between-fold contrasts and $1$ on the within-fold
ones (Lemma~\ref{lem:spectrum}), so
$\|RD\|_{2}^{2} = D^{\top}(A^{2}\otimes I_{p})D \ge D^{\top}((I-E)\otimes I_{p})D$. Neither bound depends
on the design.

\emph{Rates.} If $\Lambda$ has bounded absolute column sums, a short-memory filter as in~\eqref{eq:C}
with $\varphi < 1$ on a graph of bounded degree, $\lambda_{\min}(C)$ is bounded below, as with an
idiosyncratic noise component, the regressor is sub-Gaussian, so that
$\|D\|_{\infty} = O_{P}((\log np)^{1/2})$, and its variation around the period means grows like $np$,
then (iii) gives $\max_{\mathcal{A}}\beta_{\Fp} = O_{P}((\log(np)/np)^{1/2})$ over all balanced designs
at once. With $q$ regressors each coordinate of $\hat\theta - \theta$ is a linear form whose weight is a
column of $RD(D^{\top}RD)^{-1}$; (i) and (ii) hold coordinatewise, and (iii) holds with
$\|D\|_{\infty}$ the largest absolute entry, an extra factor $q^{1/2}$, and the smallest eigenvalue of
$D^{\top}((I-E)\otimes I_{p})D$ in the denominator.

\emph{Bias and variance.} Under fold means and period effects $b = 0$. For a ridge smoother with $h$ in
the span of a fixed number of bounded features and every training Gram matrix of smallest eigenvalue at least a
constant times $np$ over $\mathcal{A}$, $(I-P_{\Fp})h$ is the shrinkage of $h$'s coefficients, of order
$\lambda/np$ per row, so $|b_{\Fp}| \le \|(I-P_{\Fp})h\|_{2}/\|\tilde D\|_{2} = O(\lambda/np)$ against
$\sigma_{\Fp}$ of order $(np)^{-1/2}$. For the interval,
$|\hat\sigma^{2}/\sigma^{2} - 1| = |a^{\top}(\hat C - C)a|/a^{\top}Ca \le \|\hat C - C\|/\lambda_{\min}(C)$
for every $a$, hence uniformly over $\mathcal{A}$; then
$(\hat\theta - \theta)/\hat\sigma = (b/\sigma + e/\sigma)\,\sigma/\hat\sigma$, and Slutsky's lemma with (ii)
gives coverage $0.95$ in the limit. $\hat C$ may come from the same panel: only its consistency is
used. Studentising by the selected design's own $\sigma$ also removes the need, noted after
Lemma~\ref{lem:valid}, for the conditional variance to stabilise.

\emph{Learned nuisances.} A forest or a graph network makes the error a nonlinear function of
$\varepsilon$, and the argument above does not apply. What transfers is a union bound. Suppose that at
every fixed design the error is a design-free linear term that obeys a central limit theorem plus a
remainder $\mathrm{rem}_{\Fp}$, in units of that term's standard deviation, with
$\E\,\mathrm{rem}_{\Fp}^{2} \le \varsigma^{2}$, the form of the second-moment bounds
of \textcite{balkus2026}. Then
$\Pr(\max_{\mathcal{A}}|\mathrm{rem}_{\Fp}| > \delta) \le |\mathcal{A}|\varsigma^{2}/\delta^{2}$. Under the
asymptotics of Theorem~\ref{thm:ceiling}, $g \to \infty$ clusters of fixed size with the same labels in
every cluster, $\mathcal{A}$ is the fixed set of balanced labellings of one cluster ($462$ on
$C_{12}$), and $\varsigma \to 0$ suffices; that is also the regime in which the fold-mean design effect
vanishes, as $O(1/g)$. When $n$ grows within one graph, $\log|\mathcal{A}|$ grows like $n$, and the
union bound would need tails of order $e^{-\delta^{2}/(2\varsigma^{2})}$ with
$\varsigma^{2}\log|\mathcal{A}| \to 0$; second moments do not give this, and we claim no such result.

\emph{Checks.} In Maxima, the entries, row sums, spectrum and the orderings
$A^{2} \succeq A \succeq I - E$ for eight labellings ($n = 4$ to $12$, $K = 2, 3, 4$). On the panel of
\S\ref{sec:empirics} ($g = 2$ clusters of $C_{12}$, $p = 16$, $\gamma = (1, 0.7, 0.4)$, lag $1$, the first
feature draw), $\Lambda$ built from the generator reproduces $C$ to $9\cdot10^{-15}$. Over all $462$
splits at $\varphi = 0.3, 0.6, 0.9$ the largest $\beta$ is $0.194$, $0.180$, $0.144$ under fold means;
bound (iii) holds for every split but equals $18$ to $91$ here, a rate rather than a usable constant,
because $\lambda_{\min}(C)$ is small: $0.099$, $0.052$, $0.019$ at $\varphi = 0.3, 0.6, 0.9$, above
the floor $0.01$ that the idiosyncratic share of the noise sets. For the cross-fitted
ridge estimator the largest $\beta$ is $0.252$, $0.227$, $0.176$ (direct) and $0.209$, $0.171$, $0.161$
(spillover). Bound (ii) is loose at these sizes: at each coefficient's split of largest $\beta$ and at
parity, with centred exponential innovations ($\rho_{3} = 12/e - 2$, skewness $2$) and $400\,000$
draws, the Kolmogorov distance of $e/\sigma$ from the normal is at most $0.0085$, against bounds of
$0.16$ to $0.34$, and the oracle $95\%$ interval covers with probability $0.9494$ to $0.9507$ (Monte
Carlo standard error $0.0003$).

\section{The delay-neutral edge fraction}\label{app:thetastar}

At one shell on any graph with edge set $\mathcal{E}$, the coefficient of $x$ in $\tr(A^{2}Q)$ is
$2\gamma_{0}\gamma_{1}\bigl[\tr G_{1} - r^{4}\cdot 2|\mathcal{E}|/n + (r^{4}-1)(K/n)\cdot
2|\mathcal{E}_{\mathrm{same}}|\bigr]$, which vanishes when the same-fold edge fraction is
\begin{equation*}
  \theta^{*}(K) = \frac{r^{4}}{K(r^{4}-1)} = \frac{K^{3}}{4K^{3} - 6K^{2} + 4K - 1},
\end{equation*}
decreasing from $8/15$ at $K = 2$ to $1/4$. At $\theta = \theta^{*}$ the delayed persistence does not
move $V$ through the one-shell cross term. A uniformly random balanced split has expected fraction
$(n/K - 1)/(n - 1) < 1/K < \theta^{*}$, but only in expectation: $162$ of the $924$ balanced labellings
of $C_{12}$ ($81$ of the $462$ bisections) exceed $8/15$. The edge fraction is intuition, not a design
rule: at two shells the cross term between the first and second shell can overturn it (on $C_{6}$ at
$\gamma = (1,\,0.7,\,0.4)$, $-13.44$ against the $+11.20$ that contiguous blocks gain at one shell),
which is why the general problem is the cut of Corollary~\ref{cor:cut}.

\section{Coefficient form and invariances of the cut}\label{app:invariances}

In coefficient form, $\tr(A^{2}Q) = \sum_{\ell}u_{\ell}x^{\ell}$ with
\begin{equation*}
  u_{\ell} = \sum_{|d-e| = \ell}\gamma_{d}\gamma_{e}\Bigl[\tr(G_{d}G_{e}) - r^{4}\frac{n_{d}^{\top}n_{e}}{n}
    + (r^{4}-1)\frac{K}{n}\mass{G_{d}G_{e}}\Bigr],
\end{equation*}
where $n_{d} = G_{d}\one$ is the vector of shell sizes. On an irregular graph $n_{d}^{\top}n_{e}$ is not a
product of two scalars, but it does not depend on the design; the same-fold shell-pair masses
$\mass{G_{d}G_{e}}$ are the only design-dependent objects.

For a balanced bisection every unit has $n/2 - 1$ same-fold partners, so $Q \mapsto Q + c(J - I)$ moves
every design's cut by exactly $c\,n^{2}/4$ and leaves the ranking unchanged (over all $24\,310$ balanced
designs of $C_{18}$ at $x = 0.3$, $c = 0.37$, the displacement's spread is $2.5\cdot10^{-14}$), and
$Q \mapsto Q + tI$ does not move the cut at all: the diagonal is invisible to the design, which is why
no uniform shift sharpens the spectral bound. A diagonal of zero trace that is not uniform moves no
design either but can raise the bound on an irregular graph, as in Donath and Hoffman's bound for
graph partitioning \parencite{donathhoffman1973}; on a vertex-transitive graph such as the cycle the
bound is concave in the diagonal and invariant under the automorphisms, so the best such diagonal
is zero. The balanced-cut polytope at $n = 8$ has dimension
$20 = \binom{8}{2} - 8$, the codimension the degree hyperplanes force, and all $35$ cut vectors are
vertices \parencite{polymake}. Exact rational linear programming over it on $C_{8}$ at
$\gamma = (1,\,7/10,\,2/5)$, $x = 3/10$ returns the maximum cut $188/25$, hence the minimum same-fold
mass $3376/125$, the enumeration's value. Normaliz \parencite{normaliz} counts the lattice points of the
hypersimplex $\{y \in [0,1]^{n} : \sum_{i}y_{i} = n/2\}$ at $n = 8, 10, 12, 14$ as $\binom{n}{n/2}$, every
one of them a $0/1$ labelling, so the enumeration's feasible set is complete.

\paragraph{A general unit covariance.} For $S = S_{u}\otimes T$ the proof of
Theorem~\ref{thm:reduction} gives $\tr(RS) = \tr(AS_{u})\tr T$ and $\tr(RCRS) = \tr(A\Ct AS_{u})$, with
$\tr(AS_{u}) = \tr S_{u} - r^{2}\one^{\top}S_{u}\one/n + (r^{2}-1)\tfrac{K}{n}\mass{S_{u}}$ and, writing
$A = I + aE + bF$ with $a = -r^{2}$ and $b = r^{2}-1$,
\begin{multline*}
  \tr(A\Ct AS_{u}) = \tr(\Ct S_{u}) + 2a\tr(E\Ct S_{u}) + 2b\tr(F\Ct S_{u}) + a^{2}\tr(E\Ct ES_{u}) \\
    + 2ab\tr(E\Ct FS_{u}) + b^{2}\tfrac{K^{2}}{n^{2}}\sum_{f,f'}(\one_{f}^{\top}S_{u}\one_{f'})
    (\one_{f'}^{\top}\Ct\one_{f}).
\end{multline*}
Every term but the last is affine in the same-fold indicator $F_{0}$, a same-fold mass of a
design-free matrix; the last is quadratic in $F_{0}$, and the denominator moves with $\mass{S_{u}}$, so
$V$ is no longer affine in one mass. Because $A\one = 0$, adding any rank-two perturbation $\one h^{\top} + h\one^{\top}$ to $S_{u}$
changes neither $\tr(AS_{u})$ nor $\tr(A\Ct A S_{u})$, so any positive semidefinite
$S_{u} = \sigma_{u}^{2}I + \one h^{\top} + h\one^{\top}$ (in particular $\sigma_{u}^{2}I + cJ$) gives
Theorem~\ref{thm:reduction} exactly for every $K \ge 2$. A non-constant diagonal $S_{u}$ already
breaks the reduction to $\mass{\Ct}$ itself: $\mass{S_{u}} = \tr S_{u}$ keeps the denominator
design-free, but $\tr(F\Ct S_{u})$ is a same-fold mass of $\Ct S_{u}$, not of $\Ct$, and for
$K \ge 3$ the last term weights fold $f$'s mass $\one_{f}^{\top}\Ct\one_{f}$ by
$\one_{f}^{\top}S_{u}\one_{f}$. At $K = 2$, however, writing a balanced split as
$s \in \{-1, 1\}^{n}$ with $\one^{\top}s = 0$ gives $A = H + \tfrac{b}{n}ss^{\top}$ ($H = I - E$,
$b = r^{2} - 1$), and for any diagonal $S_{u}$ one has $s^{\top}S_{u}s = \tr S_{u}$ identically;
hence the denominator is constant and
\begin{equation*}
  \tr(A\Ct A S_{u}) = \tr(H\Ct H S_{u}) + s^{\top}W_{*}s,
  \qquad W_{*} = \tfrac{b}{n}(\Ct H S_{u} + S_{u} H \Ct) + \tfrac{b^{2}}{n^{2}}(\tr S_{u})\Ct,
\end{equation*}
so minimising $V$ at $K = 2$ with arbitrary heteroskedastic diagonal $S_{u}$ remains an exact
balanced maximum cut on the reweighted matrix $W_{*}$ (even on irregular graphs). On the $35$
bisections of $C_{8}$ with $\Ct = Q(0.3)$ and $S_{u} = \mathrm{diag}(1, 2, \dots, 8)$, the best
affine fit of $V$ in $\mass{\Ct}$ alone leaves a residual of $344/5295 = 6.5\%$ of its range in exact
arithmetic (against $0$ at $S_{u} = I$), whereas $V$ is exactly affine in $s^{\top}W_{*}s$ (equivalently
in the linear combination of $\mass{\Ct}$ and $\mass{\Ct S_{u}}$). \emph{Checks.} In
Maxima with every entry of $S_{u}$, $C$ and $T$ symbolic, both traces, the expansion and its collapse at
$S_{u} = \sigma_{u}^{2}I$ hold for the six labellings of Appendix~\ref{app:proofs} at $p = 1, 2$;
numerically, over every balanced partition of the four $(n, K)$ of those checks at $p = 1, 2, 3$, to
$7.5\cdot10^{-16}$ of the largest value. On the $462$ bisections of $12$ units the numerator's best
affine fit in $\mass{\Ct}$ leaves a residual of $9\cdot10^{-16}$ of its range for $S_{u} = I$ and
$64\%$ of its range for a random $S_{u}$. For the exposure regressor of \S\ref{sec:empirics}
($S_{u}\otimes T$ replaced by its covariance $S_{ee}$, $g = 2$, $p = 16$) it is $29\%$, $19\%$, $19\%$
at $\varphi = 0.3$, $0.6$, $0.9$, and the denominator moves by $10\%$, $18\%$, $29\%$ of its mean. The
same residual of $V_{P}$ in the first-order mass that Algorithm~\ref{alg:diagnostic} cuts is $14\%$,
$13\%$, $18\%$ for this regressor and $28\%$, $38\%$, $39\%$ for the treatment, yet $V_{P}$ and that cut
select parity for both effects at every $\varphi$.

\section{Certificates}\label{app:certs}

\paragraph{Approximation guarantees.} Balanced maximum-weight cut is NP-hard on general graphs
already for $K = 2$. When the off-diagonal weights are nonnegative
(for~\eqref{eq:Q}, when $\gamma_{d}\gamma_{e} \ge 0$ and $x \ge 0$; the diagonal never affects a cut),
semidefinite rounding, applied to max-bisection by \textcite{friezejerrum1997}, reaches $0.8776$
\parencite{austrin2016}
against a uniformly random balanced bisection's expected cut fraction $n/(2(n-1))$ (asymptotically $1/2$; on hardness, \cite{brakensiek2025}), $0.795$ for $K = 3$
\parencite{katzelnick2023} and $(K-1)/K + \Theta(K^{-3})$ in general \parencite{andersson1999}, an
additive guarantee on the mass, $M_{\mathrm{alg}} \le M_{\mathrm{opt}} + 2(1-\alpha)\cut_{\mathrm{opt}}$
(Appendix~\ref{app:proofs}, Corollary~\ref{cor:cut}).

\paragraph{Contiguous blocks are never optimal, even $m \in \{8, 10, 12, 14\}$.} The same-fold mass of every design is
a polynomial $\sum_{k \le D}a_{k}(\Fp)x^{k}$ of degree $D$. On a grid of step $h = 10^{-3}$ over $[0,1]$
let $\Delta_{\min}$ be the smallest gap between contiguous blocks and the best other design, and $L$ the
largest $\sum_{k}k\,|a_{k}(\text{blocks}) - a_{k}(\Fp)|$ over designs, a bound on the derivative of
every gap on $[0,1]$. Every point of $[0,1]$ is within $h/2$ of the grid, so $\Delta_{\min} - hL/2 > 0$
certifies the claim on the whole interval (Table~\ref{tab:certs}), at one and two shells. Masses are
computed from $Q(x)$ on $C_{m}$, not from~\eqref{eq:offsets}, so the two-shell row $m = 8 = 2B$ is
exact; there the antipodal entry of $Q(x)$ is $2\gamma_{2}^{2}$, twice its value for $m > 8$,
and~\eqref{eq:offsets} with $q_{4} = \gamma_{2}^{2}$ still holds. At other
weights blocks can tie: on $C_{10}$ with $\gamma = (1,\,0.7,\,0.8)$ they are among the $25$ optimal
splits at $x = 0$. The cost of choosing the better of parity and blocks instead of the optimum is
at most $72\%$ of $V$ at one shell ($m = 8$, $x \approx 0.23$) and $41\%$ at two ($m = 12$,
$x \approx 0.14$).

\begin{table}[ht]
  \caption{The enumeration certificate that contiguous blocks are never optimal on $[0,1]$;
    $\gamma = (1,\,0.7)$ at one shell and $(1,\,0.7,\,0.4)$ at two, $h = 10^{-3}$.}
  \label{tab:certs}
  \centering
  \small
  \begin{tabular}{rrrrrrr}
    \toprule
    shells & $m$ & bisections & $\Delta_{\min}$ & $L$ & $hL/2$ & margin \\
    \midrule
    1 & 8  & 35   & 3.9200 & 16.80 & 0.0084 & 3.9116 \\
    1 & 10 & 126  & 3.9200 & 22.40 & 0.0112 & 3.9088 \\
    1 & 12 & 462  & 7.8400 & 28.00 & 0.0140 & 7.8260 \\
    1 & 14 & 1716 & 7.8400 & 33.60 & 0.0168 & 7.8232 \\
    2 & 8  & 35   & 1.3600 & 38.56 & 0.0193 & 1.3407 \\
    2 & 10 & 126  & 2.6400 & 48.64 & 0.0243 & 2.6157 \\
    2 & 12 & 462  & 5.2800 & 58.72 & 0.0294 & 5.2506 \\
    2 & 14 & 1716 & 6.5600 & 68.80 & 0.0344 & 6.5256 \\
    \bottomrule
  \end{tabular}
\end{table}

\paragraph{The exact solver against the heuristic and the bound.} For symmetric $\Omega$ every balanced
$K$-partition has $\mass{\Omega} \ge \frac{n}{K}\bigl(\one^{\top}\Omega\one/n +
\sum_{k=1}^{K-1}\lambda_{k}(\Xi^{\top}\Omega\Xi)\bigr)$, with the columns of $\Xi$ an orthonormal basis of
$\one^{\perp}$ and $\lambda_{1} \le \lambda_{2} \le \cdots$: the scaled fold indicators are orthonormal and
their span contains $\one$, and Ky Fan's minimum principle bounds the rest. Table~\ref{tab:exactness} separates the
spectral-plus-swap heuristic's shortfall from this bound's looseness. The heuristic makes eight
starts. The first orders the units by the entries of $\Xi v$, with $v$ the eigenvector of the
smallest eigenvalue of $\Xi^{\top}\Omega\Xi$, and deals the folds round-robin along that order; the
other seven are uniformly random balanced splits. From each start it swaps a pair of units in
different folds whenever the swap lowers the mass, until no swap does, and it returns the best of
the eight local optima. The first start is not unique on the circulant $C_{m}$: in all twelve cells the smallest eigenvalue of
$\Xi^{\top}\Omega\Xi$ is double, its eigenvectors a Fourier pair $k$, $m - k$ with $k \ne m/2$, so $v$, and
with it the heuristic column, depends on the LAPACK build. At $m = 120$, $x = 0.9$ the pair's other
eigenvector gives $588.864$ for $588.064$, a shortfall of $0.39\%$ for $0.26\%$. Over a $3^{\circ}$ grid of
rotations of $v$ in its plane four cells move, $m = 60$, $x = 0.01$ ($0.43$ to $0.86\%$), $m = 120$,
$x = 0.9$ ($0.26$ to $0.39\%$), and $m = 240$ at $x = 0.3$ ($0.74$ to $0.88\%$) and at $x = 0.9$ ($0.58$ to
$0.72\%$), and no conclusion drawn from the table changes. At every angle the heuristic is exactly
optimal in one cell of twelve; its shortfall does not grow cleanly with $m$, and the looseness is flat in
$m$ and driven by $x$, a property of the relaxation. The reported certificate always dominates the true
shortfall: a certified $\varepsilon$ implies $\varepsilon$-optimality, while a large certified gap need
not mean a poor design ($1.52\%$ at $m = 24$, $x = 0.9$, for an exactly optimal one).

\begin{table}[ht]
  \caption{Exact optimum (Theorem~\ref{thm:dp}) against the spectral-plus-swap heuristic and the Ky Fan
    bound; $C_{m}$, $\gamma = (1,\,0.7,\,0.4)$, eight restarts. Shortfall (heuristic minus exact) and
    looseness (exact minus Ky Fan) are relative to the exact value; the certified gap (heuristic minus
    Ky Fan) is relative to the Ky Fan bound.}
  \label{tab:exactness}
  \centering
  \small
  \begin{tabular}{rrrrrrrr}
    \toprule
    $m$ & $x$ & exact & heuristic & Ky Fan & shortfall & looseness & certified gap \\
    \midrule
    24  & 0.01 & 63.4848   & 64.7894   & 63.1139   & 2.06\% & 0.58\% & 2.65\% \\
    24  & 0.30 & 81.0240   & 81.2800   & 78.9840   & 0.32\% & 2.52\% & 2.91\% \\
    24  & 0.90 & 117.3120  & 117.3120  & 115.5611  & 0.00\% & 1.49\% & 1.52\% \\
    60  & 0.01 & 158.7120  & 160.0726  & 157.6028  & 0.86\% & 0.70\% & 1.57\% \\
    60  & 0.30 & 202.5600  & 203.0720  & 197.3430  & 0.25\% & 2.58\% & 2.90\% \\
    60  & 0.90 & 293.2800  & 294.7840  & 288.8272  & 0.51\% & 1.52\% & 2.06\% \\
    120 & 0.01 & 317.4240  & 320.7808  & 315.0924  & 1.06\% & 0.73\% & 1.81\% \\
    120 & 0.30 & 405.1200  & 407.5520  & 394.5644  & 0.60\% & 2.61\% & 3.29\% \\
    120 & 0.90 & 586.5600  & 588.0640  & 577.6543  & 0.26\% & 1.52\% & 1.80\% \\
    240 & 0.01 & 634.8480  & 643.5130  & 630.1847  & 1.36\% & 0.73\% & 2.11\% \\
    240 & 0.30 & 810.2400  & 817.3760  & 789.1213  & 0.88\% & 2.61\% & 3.58\% \\
    240 & 0.90 & 1173.1200 & 1181.5360 & 1155.3087 & 0.72\% & 1.52\% & 2.27\% \\
    \bottomrule
  \end{tabular}
\end{table}

\section{The exact expectation of the ratio}\label{app:moments}

$V$ in~\eqref{eq:V} is a plug-in ratio of expectations. With a $q$-column Gaussian regressor block $X$,
the exact design quantity is the expected sandwich $\E[(X^{\top}CX)^{-1}(X^{\top}BX)(X^{\top}CX)^{-1}]$,
and the difference between the two is the expected-sandwich versus plug-in gap (which need not have a fixed sign in general for a ratio of random quadratic forms). Up to the proof of Proposition~\ref{prop:expected}, which returns
to the notation of the main text, symbols are local: $B$ and $C$ are the numerator and denominator
weights, $M = X^{\top}CX$, and $n$, $R$, $T$, $\Sigma_{0}$, $\Sigma_{z}$, $\Omega$ and $K_{i}$ below are
local to the moment.

\paragraph{Two channels, exactly.} For $q = 2$, $M^{-1} = \operatorname{adj}(M)/\det M$ makes every
sandwich entry a product of three quadratic forms, and $\det(M)^{-2}$ is removed by the $2\times2$
Ingham--Siegel integral over the positive-definite cone. On the delayed-network panel ($C_{6}$, $p = 5$,
$\varphi = 0.6$; a direct channel with the noise's covariance and a spillover channel equal to its
neighbour average, the same for both objectives) the expected-sandwich versus plug-in gap is $13$--$23\%$ per coefficient, with the
plug-in understating both in this instance, and under Kronecker-separable covariances and a numerator dominated by the denominator existence is governed by the inverse-Wishart threshold. For $z \sim N(0, \Sigma_{z})$
and symmetric $K_{i}$ the Gaussian moment of a product of quadratic forms is a sum over the symmetric
group, which follows from Isserlis' sum over pairings \parencite{isserlis1918} by grouping the
pairings into cycles,
$\E\bigl[\prod_{i=1}^{k}z^{\top}K_{i}z\bigr] = \sum_{\sigma\in\mathfrak{S}_{k}}2^{k-c(\sigma)}\prod_{\text{cycles }
\mathcal{C}}\tr\bigl(\prod_{j\in\mathcal{C}}K_{j}\Sigma_{z}\bigr)$, $c(\sigma)$ the number of cycles, whose weights
sum to $(2k-1)!!$. It is applied with $z = \operatorname{vec}X$ under the tilted law below, $\Sigma_{z}$
its covariance, and with every off-diagonal entry $x_{a}^{\top}Bx_{b}$, $a \ne b$, represented by the
symmetric kernel $\tfrac{1}{2}(e_{a}e_{b}^{\top} + e_{b}e_{a}^{\top})\otimes B$, which has the same
quadratic form, and likewise for $C$; the weights are wrong for the non-symmetric
$e_{a}e_{b}^{\top}\otimes B$. It extends
the computation to $q = 3$, where prefix sharing turns $25\,920$ word
evaluations into $3\,336$ batched matrix products. The Ingham--Siegel route needs $s = 2$ at every $q$
while $\Gamma_{q}(s)$ converges only for $s > (q-1)/2$, so it ends at $q \le 4$; the implementation
ends at $q = 3$.

\paragraph{The identity and its conditions.} For a positive definite $q\times q$ matrix $M$ and
$s > (q-1)/2$,
\begin{equation*}
  \det(M)^{-s} = \frac{1}{\Gamma_{q}(s)}\int_{T\succ0}\det(T)^{s-(q+1)/2}e^{-\tr(TM)}\,dT,\qquad
  \Gamma_{q}(s) = \pi^{q(q-1)/4}\prod_{j=0}^{q-1}\Gamma\bigl(s - \tfrac{j}{2}\bigr),
\end{equation*}
which is the definition $\Gamma_{q}(s) = \int_{A\succ0}\det(A)^{s-(q+1)/2}e^{-\tr A}\,dA$ after the
substitution $A = M^{1/2}TM^{1/2}$, of Jacobian $\det(M)^{(q+1)/2}$; that integral converges exactly
when $s > (q-1)/2$, so $s = 2$ needs $q \le 4$ (the equivalence is checked in Rocq). With $M = X^{\top}CX$ and
$\operatorname{vec}X \sim N(0,\Omega)$, $\tr(TM) = \operatorname{vec}(X)^{\top}(T\otimes C)\operatorname{vec}(X)$,
so the tilt $e^{-\tr(TM)}$ keeps $\operatorname{vec}X$ Gaussian, with covariance
$(I + 2\Omega(T\otimes C))^{-1}\Omega$ and total mass $\det(I + 2\Omega(T\otimes C))^{-1/2}$; Tonelli's
theorem, applied to the absolute integrand, exchanges the cone integral and the expectation wherever
the moment exists absolutely. Call the numerator dominated if
$-cX^{\top}CX \preceq X^{\top}BX \preceq cX^{\top}CX$ on the support of $X$ for some $c$; the sandwich
then lies between $-cM^{-1}$ and $cM^{-1}$ in the Loewner order, so it is finite wherever $\E[M^{-1}]$
is. For Kronecker-separable (Wishart-class) covariances $\Omega = R\otimes\Sigma_{0}$ with
$R \succ 0$ and a dominated numerator, the moment is therefore finite when
$\operatorname{rank}(C^{1/2}\Sigma_{0}C^{1/2}) \ge q + 2$, the inverse-Wishart threshold. The
threshold is exact when also $X^{\top}BX \succeq c'X^{\top}CX$ on the support for some $c' > 0$, as
at $B = C$: the sandwich then dominates $c'M^{-1}$, and $M^{-1}$ lies between multiples of an inverse
Wishart matrix with $\operatorname{rank}(C^{1/2}\Sigma_{0}C^{1/2})$ degrees of freedom; at
$\Omega = R\otimes I_{n}$ and $B = C = I$ the moment is $\E[W^{-1}] = R^{-1}/(n-q-1)$ for
$W \sim \mathrm{Wishart}_{q}(n, R)$. It is not exact for every dominated numerator: if
$X^{\top}BX \equiv 0$ on the support, the moment is $0$ at any rank $\ge q$. Every use in this paper
is dominated on both sides: there $B = A\Sigma A$ and $C = A$ with $A \succeq 0$ and
$\Sigma \succ 0$, and
$\lambda_{\min}(\Sigma)\lambda_{\min}^{+}(A)\,A \preceq A\Sigma A \preceq
\lambda_{\max}(\Sigma)\lambda_{\max}(A)\,A$, with $\lambda_{\min}^{+}$ the smallest positive
eigenvalue.
Without domination the threshold does not bound the moment: at $q = 2$, $n = 5$, $\Omega = I$,
$C = \operatorname{diag}(1, 1, 1, 1, 0)$ and $B = e_{5}e_{5}^{\top}$ the rank is $q + 2$, yet
$X^{\top}BX$ is independent of $M \sim \mathrm{Wishart}_{2}(4, I)$ with mean $I_{2}$, so the moment is
$\E[M^{-2}]$, and $\E[(M^{-2})_{11}] \ge \E[((M^{-1})_{11})^{2}] = \E[(\chi^{2}_{3})^{-2}] = \infty$. For general
non-separable (possibly degenerate) $\Omega$, total rank divided by $q$ is neither necessary nor
sufficient---a collinear block $(z, z)$ has an almost-surely singular $M$ at any rank, while an
orthogonal pair $(z, Jz)$ with $z \sim N(0, I_{4})$ and
$J = \bigl(\begin{smallmatrix} 0 & -I_{2} \\ I_{2} & 0 \end{smallmatrix}\bigr)$
(so $z^{\top}Jz = 0$ and $\|Jz\| = \|z\|$) has $\operatorname{rank}(\Omega) = 4$ yet
$M = \|z\|^{2}I_{2}$ and exact finite $\E[M^{-1}] = I_{2}/2$. The implementation therefore checks
first the necessary condition that $\E[X^{\top}CX]$ is positive definite (which fails whenever $M$ is
singular in expectation, such as collinear columns $(z, z)$, but is not sufficient alone to rule out
almost-surely singular $M$: e.g.\ $X = (av, bv)$ with independent $a, b \sim N(0, 1)$, $\|v\| = 1$
and $C = I$ satisfies $\E[X^{\top}X] = I_{2} \succ 0$ yet has $\det(X^{\top}X) = 0$ almost surely).
Because $X \mapsto \det(X^{\top}CX)$ is a polynomial on the linear support of $\operatorname{vec}X$,
$M$ is nonsingular almost surely if and only if some $X_{0}$ in that support satisfies
$\det(X_{0}^{\top}CX_{0}) \ne 0$; even then, integrability of the inverse requires an additional
condition. The implementation refuses a numerator that is not zero where the denominator vanishes on
the span of the columns' supports (which makes it dominated), enforces the inverse-Wishart threshold when
$(I_{q}\otimes C^{1/2})\Omega(I_{q}\otimes C^{1/2})$ is Kronecker-separable, and otherwise checks
the per-channel support rank $\ge 3$, which is necessary when $X^{\top}BX \succeq c'X^{\top}CX$ on the
support, since then $(M^{-1})_{aa} \ge 1/x_{a}^{\top}Cx_{a}$ bounds the sandwich's diagonal from below
(leaving almost-sure nonsingularity and matrix-moment
integrability for general non-separable $\Omega$ to problem-specific verification). The supplement holds
the derivation, the Rocq lemmas (the condition $q \le 4$, $2\times2$ Cholesky coordinates that cannot
leave the cone, the permutation weights' sum $(2k-1)!!$ for $k \le 5$), the anchors below and the grid refinement of
Table~\ref{tab:quadrature}.

\paragraph{Accuracy.} At $q = 3$ the cone is six-dimensional and the quadrature, not the algebra, limits
accuracy (Table~\ref{tab:quadrature}): $531\,441$ points buy $1.56$ digits on the existence boundary and
$2.21$ at margin two, and six digits would need $10^{8}$ to $10^{9}$ points. A grid-refinement residual
measures the step $e_{k-1} - e_{k}$, not the remainder; by the reverse triangle inequality
$\text{residual}/\text{true error} \ge |\rho - 1|$ with $\rho$ the per-node decay, so $\rho \ge 2$ makes the
residual majorise the error. The measured rates at $7$, $8$, $9$ nodes on the boundary are $1.295$,
$1.441$, $1.682$, reproducing the measured residual-to-error ratios $0.30$, $0.44$, $0.68$. At $q = 2$
the margin $n - (q+2)$ from the existence boundary sets the accuracy on exchangeable channels
($7.3\cdot10^{-6}$ to $4.2\cdot10^{-13}$ at $n = 5$ to $12$, $40$ nodes); correlated channels start worse
and, past a margin of two, converge more slowly.

\begin{table}[ht]
  \caption{The $q = 3$ quadrature against the exact Wishart anchor, relative max-entry error.}
  \label{tab:quadrature}
  \centering
  \small
  \begin{tabular}{rrrr}
    \toprule
    nodes & points & $n = 5$ (boundary) & $n = 7$ (margin 2) \\
    \midrule
    4 & 4\,096   & $2.92\cdot10^{-1}$ & $2.87\cdot10^{-1}$ \\
    5 & 15\,625  & $4.68\cdot10^{-2}$ & $1.70\cdot10^{-1}$ \\
    6 & 46\,656  & $8.66\cdot10^{-2}$ & $5.59\cdot10^{-2}$ \\
    7 & 117\,649 & $6.69\cdot10^{-2}$ & $3.36\cdot10^{-2}$ \\
    8 & 262\,144 & $4.64\cdot10^{-2}$ & $1.90\cdot10^{-2}$ \\
    9 & 531\,441 & $2.76\cdot10^{-2}$ & $6.13\cdot10^{-3}$ \\
    \bottomrule
  \end{tabular}
\end{table}

\paragraph{Anchors.} For $\Omega = R\otimes\Sigma_{0}$, denominator $C = \Sigma_{0}^{-1}$ and any
positive semidefinite $B$, $\E[M^{-1}X^{\top}BXM^{-1}] = \frac{\tr(B\Sigma_{0})}{n}\cdot\frac{R^{-1}}{n-q-1}$:
with $\Sigma_{0} = LL^{\top}$, $R = HH^{\top}$ and $X = LZH^{\top}$ the denominator is $H(Z^{\top}Z)H^{\top}$
and the numerator $HZ^{\top}(L^{\top}BL)ZH^{\top}$, with $\tr(L^{\top}BL) = \tr(B\Sigma_{0})$. It contains the Wishart, the
anisotropic-numerator and the correlated-channel anchors. Existing exact results cover the
Wishart-invariant cases \parencite{vonrosen1988, letacmassam2004, hillierkan2024} and the scalar
ratio \parencite{magnus1986}, but not a random numerator $X^{\top}BX$ with general $(\Omega, B, C)$.

\paragraph{Proof of Proposition~\ref{prop:expected} (the scalar case under fold means).} From here on
the notation is that of the main text. Under reproduction the estimator's error is
$e = u^{\top}R\varepsilon/u^{\top}Ru$, and its variance is the expected ratio
$\bar V(\Fp) = \E[u^{\top}RCRu/(u^{\top}Ru)^{2}]$.

\begin{proof}[Proof of Proposition~\ref{prop:expected}]
  Write $u = \sigma_{u}(I_{n}\otimes T^{1/2})z$ with $z \sim N(0, I)$, so that
  $u^{\top}Ru = \sigma_{u}^{2}z^{\top}\mathcal{G}z$ and $u^{\top}RCRu = \sigma_{u}^{2}z^{\top}\mathcal{H}z$ with
  $\mathcal{G} = A\otimes T$ and $\mathcal{H} = (A\otimes T^{1/2})C(A\otimes T^{1/2})$. By
  $y^{-2} = \int_{0}^{\infty}se^{-sy}\,ds$ and the Gaussian tilt \parencite{magnus1986},
  $\sigma_{u}^{2}\bar V = \E[z^{\top}\mathcal{H}z/(z^{\top}\mathcal{G}z)^{2}] =
  \int_{0}^{\infty}s\det(I + 2s\mathcal{G})^{-1/2}\tr\bigl(\mathcal{H}(I + 2s\mathcal{G})^{-1}\bigr)\,ds$,
  which converges absolutely because $\mathcal{G}$ has rank $(n-1)p > 2$. With
  $T = \sum_{k}\lambda_{k}v_{k}v_{k}^{\top}$, $v_{k}$ orthonormal, and $\Pi$ ranging over the projectors
  $E$, $F - E$, $I - F$ of Lemma~\ref{lem:spectrum}, on which $A$ is $a_{\Pi} = 0$, $r^{2}$, $1$, the
  orthogonal projectors $\Pi\otimes v_{k}v_{k}^{\top}$ sum to $I$ and
  $\mathcal{G} = \sum_{\Pi,k}a_{\Pi}\lambda_{k}\,\Pi\otimes v_{k}v_{k}^{\top}$. Their ranks do not depend
  on $\Fp$, so neither does $\det(I + 2s\mathcal{G})$, and
  $\tr\bigl(\mathcal{H}(\Pi\otimes v_{k}v_{k}^{\top})\bigr) = a_{\Pi}^{2}\lambda_{k}\tr(\Pi\Ct_{k})$, with
  $\Ct_{k}$ the contraction with $v_{k}v_{k}^{\top}$ in place of $T$. Hence
  $\sigma_{u}^{2}\bar V = \sum_{k}\lambda_{k}\bigl(r^{4}\Psi(r^{2}\lambda_{k})\tr((F-E)\Ct_{k}) +
  \Psi(\lambda_{k})\tr((I-F)\Ct_{k})\bigr)$, and $\tr(FX) = \frac{K}{n}\mass{X}$ together with the
  linearity of $X \mapsto \Ct_{X}$ collects the terms that depend on $\Fp$ into
  $\frac{K}{n}\mass{\Ct_{\chi}}$, since $\sum_{k}\lambda_{k}\chi(\lambda_{k})v_{k}v_{k}^{\top} = T\chi(T)$.
  Finally $r^{4}/(1 + 2r^{2}\lambda s) - r^{2}/(1 + 2\lambda s) = r^{2}(r^{2}-1)/
  \bigl((1+2r^{2}\lambda s)(1+2\lambda s)\bigr) > 0$ gives $\chi > 0$, hence $T_{\chi} \succ 0$ and
  $\bar r^{4} > r^{2} > 1$, and $\Psi$ is decreasing, so $\Psi(r^{2}) < \Psi(1)$ and $\bar r^{4} < r^{4}$.
\end{proof}

At $T = I_{p}$ the slope is positive and every term but the mass is fixed by the data, so the
designs that minimise $V$ minimise $\bar V$: Corollary~\ref{cor:cut}, the laws of \S\ref{sec:cycle}
and their thresholds hold for the expected ratio, and Theorem~\ref{thm:ceiling} holds with
$\bar r^{4}$ in place of $r^{4}$ in $w$ and $\mathrm{base}$. Both objectives are then positive multiples
of $\mass{\Ct}$ plus the design-free offset $\frac{n}{K}(\tr\Ct - y\one^{\top}\Ct\one/n)/(y - 1)$, at
$y = r^{4}$ for $V$ and at $y = \bar r^{4} < r^{4}$ for $\bar V$; for $C \succeq 0$,
$\tr\Ct \ge \one^{\top}\Ct\one/n$ makes the offset decreasing in $y$, so every design ratio
$\bar V_{1}/\bar V_{2}$ lies between one and $V_{1}/V_{2}$: the plug-in overstates a design's gain and
never reverses it. The proof uses no more than the covariance $C$ of the noise and the Gaussian
regressor; for a regressor correlated across units the spectral projectors of $\mathcal{G}$ depend on
the design and the argument stops, as Theorem~\ref{thm:reduction} does.

\paragraph{Consequences for the design laws.} On the delayed-network panel the exact moment shifts a
design ratio slightly and keeps its ordering (direct $0.808$ plug-in against $0.827$ exact, spillover
$0.868$ against $0.895$, at one regressor covariance). On the cycle with $T = I_{p}$, by
Proposition~\ref{prop:expected}, the thresholds $7/10$ and $7/8$ hold for the expected ratio, and at
$\varphi = 0.99$ its parity-to-stripes ratio is $1.134$,
$1.140$, $1.151$ and $1.072$ for $(m, p) = (8, 4)$, $(8, 5)$, $(8, 8)$ and $(12, 4)$, against $1.172$
and $1.086$ for the plug-in. A regressor with the noise's own covariance, $S = C$, is correlated across
units and outside Theorem~\ref{thm:reduction}, and there both objectives lose the stripe window above
$7/8$: on a grid of $95$ values to $\varphi = 0.99$ the parity/stripes crossover is $0.837$, $0.856$,
$0.875$ and $0.861$ for the plug-in and $0.745$, $0.757$, $0.869$ and $0.789$ for the expected ratio,
in the same order, and the ratios end at $0.94$--$0.97$ and $0.92$--$0.95$. A persistent regressor
re-weights the two objectives differently, $T$ for the plug-in and $T_{\chi}$ for the expected ratio:
with $T_{st} = \varphi^{|s-t|}$, $\varphi = 0.6$ and $16$ periods on $C_{12}$ the offsets are
$(0.87, 0.67)$ under $T$ and $(0.86, 0.65)$ under $T_{\chi}$ and both select parity, but near a
threshold the selections can differ: on $C_{8}$ over $4$ periods at $\varphi = 0.35$ the plug-in selects parity and the expected
ratio $00101101$, whose expected ratio is $4.5\%$ below parity's.

\section{Experimental details}\label{app:experiments}

\paragraph{Panel.} Constants of \S\ref{sec:empirics}: burn-in $40$ periods before the $16$ observed; the
confounder $z$ and $\eta$ are stationary AR(1) paths with persistence $\varphi$ and unit variance over
the burn-in and the observed periods; each path of $z$ is then replaced by the average of itself and
its neighbours' mean, so $z$ stays AR(1) with persistence $\varphi$, with variance $3/8$ on the cycle.
The ridge features are the raw monomials of degree at most $2$ in own and neighbour-mean $(\zeta, z)$ in
the same period, with a constant column; they are not standardised, and $\lambda = 1$ penalises every
coefficient, the intercept included. Outcome noise $2\xi + 0.1\nu$ with $\xi$ an independent
propagated AR(1) process and $\nu$ standard normal. Panel $i$ is drawn from seed $i$ under every split.
An as-independent split of all $gm$ units, which need not balance each cluster, is a weaker baseline
than the random split of \S\ref{sec:empirics}: at $x = 0.6$, $g = 2$ the fold-mean optimum is $0.844$ of
the latter and $0.807$ of the former, so by the functional the gains of \S\ref{sec:empirics} would be
larger against it. The estimator agrees where it can tell: on the panels of Table~\ref{tab:ranking}
the as-independent split's MSE is $1.012$, $1.057$, $1.135$ (direct) and $0.999$, $1.015$, $1.026$
(spillover) of the random split's at $g = 2$ and $\varphi = 0.3$, $0.6$, $0.9$, every interval that
excludes one lying above it, and $0.985$, $1.015$ (direct) and $1.013$, $1.015$ (spillover) at $g = 8$,
$\varphi = 0.6$, $0.9$; on $10\,000$ panels per cell at $g = 2, 4, 8$ it is $0.3$ to $10\%$ above the
random split's in every cell (Appendix~\ref{app:inference}). Assigning whole clusters to folds at
random, $g/K$ a fold, is the costliest split we measured: $1.279$, $1.575$, $2.279$ (direct) and
$1.493$, $1.817$, $2.188$ (spillover) at $g = 2$, $1.184$, $1.241$ and $1.365$, $1.589$ at $g = 8$,
every interval above one ($1.10$ to $2.25$ on $10\,000$ panels at $g = 2, 4, 8$), and $1.54$ to
$3.84$ and $1.75$ to $3.41$ on the 34-unit graphs at $g = 2$ (Table~\ref{tab:irregular}'s panels); a
whole cluster in one fold is the largest same-fold mass.

\paragraph{Without cross-fitting.} On the panels of Table~\ref{tab:ranking} (the same draws, panel
$d$ under every arm) the estimator is refitted with each nuisance a ridge fit on the whole panel,
evaluated on the same panel, and under one as-independent split per panel, the inference study's
draw (Appendix~\ref{app:inference}). Each arm's error is paired with the stored errors of the $35$
classes, so its MSE over the expected random split has a paired bootstrap interval as in
Table~\ref{tab:ranking}; recomputed at 64 bits, parity's errors differ from the stored 32-bit ones by
at most $8.0\times10^{-6}$ and reproduce Table~\ref{tab:ranking}'s ratios and intervals.
Table~\ref{tab:crossfitfree} gives the arm without cross-fitting. Its conditional bias
$b_{\Fp}$ accounts for at most $0.0013\%$ of its MSE. Lemma~\ref{lem:valid}'s variance at the true
covariance holds coverage at nominal; the cluster-robust sandwich of the orthogonal scores, which is
the variance of \textcite{chenchiang2026} at one clustering dimension, undercovers with normal
quantiles at either cluster count, and CR1 with $t_{g-1}$ quantiles covers $93.2$ to $96.2\%$.
\textcite{neighbourhoodstability2025} propose no variance estimator. Under the same draws the
as-independent split's MSE is $0.964$ to $1.101$ of the expected random split's at $g = 2$ and $0.955$
to $1.038$ at $g = 8$, every interval containing one.

\begin{table}[ht]
  \caption{The estimator without cross-fitting (each nuisance a ridge fit on the whole panel) on the
    panels of Table~\ref{tab:ranking}: MSE over the expected random split and over parity's, mean
    error, and coverage (\%) of nominal 95\% intervals with Lemma~\ref{lem:valid}'s variance at the
    true covariance, with CR1 and $t_{g-1}$ quantiles, and with the cluster-robust sandwich and
    normal quantiles (CR0); the last column is one as-independent split per panel. Brackets: 95\%
    paired percentile bootstrap intervals over panels ($4000$ resamples); $1000$ panels at $g = 2$,
    $400$ at $g = 8$.}
  \label{tab:crossfitfree}
  \centering
  \scriptsize
  \setlength{\tabcolsep}{2pt}
  \begin{tabular}{rrlllllrrl}
    \toprule
    & & & \multicolumn{6}{c}{no cross-fitting} & \\
    \cmidrule(lr){4-9}
    $\varphi$ & $g$ & effect & MSE / random & MSE / parity & mean error & Lemma~\ref{lem:valid} & CR1 & CR0 &
      as-independent \\
    \midrule
    0.3 & 2 & direct & $0.753$ $[0.726,\,0.779]$ & $0.809$ $[0.763,\,0.858]$ & $-0.0004$ $[-0.0112,\,0.0105]$ & $96.0$ $[94.8,\,97.2]$ & 96.2 & 59.0 & $0.964$ $[0.905,\,1.025]$ \\
     &  & spillover & $0.866$ $[0.846,\,0.887]$ & $0.905$ $[0.872,\,0.941]$ & $0.0066$ $[-0.0028,\,0.0156]$ & $94.8$ $[93.4,\,96.1]$ & 95.4 & 58.0 & $1.004$ $[0.960,\,1.050]$ \\
    0.6 & 2 & direct & $0.703$ $[0.674,\,0.730]$ & $0.879$ $[0.830,\,0.933]$ & $-0.0011$ $[-0.0127,\,0.0104]$ & $95.5$ $[94.1,\,96.8]$ & 94.9 & 58.5 & $0.987$ $[0.920,\,1.055]$ \\
     &  & spillover & $0.864$ $[0.844,\,0.884]$ & $0.952$ $[0.921,\,0.984]$ & $0.0032$ $[-0.0091,\,0.0154]$ & $94.9$ $[93.5,\,96.2]$ & 95.8 & 57.0 & $1.006$ $[0.965,\,1.048]$ \\
    0.9 & 2 & direct & $0.450$ $[0.420,\,0.481]$ & $0.785$ $[0.722,\,0.852]$ & $0.0020$ $[-0.0122,\,0.0159]$ & $95.0$ $[93.6,\,96.3]$ & 93.5 & 56.3 & $1.101$ $[0.986,\,1.231]$ \\
     &  & spillover & $0.754$ $[0.731,\,0.779]$ & $0.928$ $[0.897,\,0.959]$ & $-0.0092$ $[-0.0337,\,0.0157]$ & $95.0$ $[93.6,\,96.3]$ & 94.0 & 49.3 & $1.035$ $[0.978,\,1.096]$ \\
    0.6 & 8 & direct & $0.876$ $[0.845,\,0.906]$ & $0.947$ $[0.896,\,0.998]$ & $-0.0027$ $[-0.0124,\,0.0065]$ & $95.8$ $[93.8,\,97.5]$ & 95.8 & 89.5 & $0.955$ $[0.885,\,1.029]$ \\
     &  & spillover & $0.959$ $[0.940,\,0.977]$ & $0.972$ $[0.943,\,0.999]$ & $-0.0017$ $[-0.0114,\,0.0082]$ & $95.2$ $[93.0,\,97.2]$ & 94.5 & 88.2 & $1.014$ $[0.978,\,1.053]$ \\
    0.9 & 8 & direct & $0.611$ $[0.555,\,0.667]$ & $0.874$ $[0.807,\,0.945]$ & $-0.0025$ $[-0.0136,\,0.0086]$ & $94.0$ $[91.5,\,96.2]$ & 95.0 & 89.5 & $0.960$ $[0.832,\,1.095]$ \\
     &  & spillover & $0.920$ $[0.894,\,0.947]$ & $0.965$ $[0.938,\,0.993]$ & $0.0113$ $[-0.0089,\,0.0317]$ & $95.2$ $[93.0,\,97.2]$ & 93.2 & 86.0 & $1.038$ $[0.988,\,1.090]$ \\
    \bottomrule
  \end{tabular}
\end{table}

\paragraph{A closed-form cell.} Theorem~\ref{thm:reduction} gives the same comparison in closed
form. Take the cycle's contracted covariance $\Ct$ at $T = I_{p}$, $\sigma_{u} = 1$,
$\varphi \in \{0.3, 0.6, 0.9\}$ and $g \in \{2, 8\}$, fold means within periods at $K = 2$ and,
without cross-fitting, period means of the whole panel, whose plug-in variance is
$(\tr\Ct - \one^{\top}\Ct\one/n)/((n-1)^{2}p^{2})$; Maxima verifies both formulas and the expected
same-fold mass of a random split (\texttt{anc/validation/crossfit\_free\_fold\_means.mac}), and
its bigfloat values agree with the script's to a relative $8.9\times10^{-16}$. Of the $35$ classes,
$001100110011$, not parity, has the smallest same-fold mass in all six cells. Period means have a
smaller $V$ than this optimum at $\varphi = 0.3$ and $0.6$ ($0.882$ and $0.959$ of it at $g = 2$,
$0.964$ and $0.990$ at $g = 8$) and a larger one at $\varphi = 0.9$ ($1.148$ and $1.039$). A Monte
Carlo run, with the regressor and the period effects i.i.d.\ standard normal and the outcome noise
$N(0, I_{g}\otimes C)$, over $20\,000$ panels at $g = 2$ and $5000$ at $g = 8$, puts $\bar V$
within $0.9\%$ of the closed form for all six arms (designed, parity, contiguous, random,
as-independent, no cross-fitting), the MSE within $2.6\%$ of $\bar V$, and the coverage of
intervals at the conditional variance at $94.8$ to $95.5\%$. Its ratios of the MSE without
cross-fitting to the designed split's are $0.885$, $0.958$, $1.150$ at $g = 2$ and $0.966$, $0.996$,
$1.031$ at $g = 8$.

\paragraph{The smoother-aware functional.} Here $S_{uu} = \operatorname{Cov}(u) = I_{m}\otimes T$ with
$T_{st} = \varphi^{|s-t|}$, $S_{ue} = \operatorname{Cov}(u, u_{e}) = \sum_{d}\gamma_{d}G_{d}\otimes T^{(d)}$ with
$T^{(d)}_{st} = \varphi^{|s-t+d|}$, and $S_{ee} = \operatorname{Cov}(u_{e})$ is the propagated covariance~\eqref{eq:C};
these are the model covariances of the structural exogenous components $(u, u_{e}) = (D - \E[D \mid \mathcal{Z}],\, e - \E[e \mid \mathcal{Z}])$
driven by $\eta$ relative to the full covariate history $\mathcal{Z}$, not of the observed confounded
regressors $(D, e)$ (for which, e.g., $\operatorname{Var}(D_{i}(t)) = 1 + 1.5^{2}\cdot 3/8 = 1.84375$).
Because the ridge smoother conditions only on same-period $X_{i}(t)$ rather than $\mathcal{Z}$, $S_{ee}$
serves as a structural-innovation approximation to the covariance of the residualised exposure (which
also explains why the realised spillover Gram entry $\tilde D^{\top}\tilde D$ exceeds its model expectation
in Appendix~\ref{app:inference}). Finally, $C = 4S_{ee} + 0.01I$, each block-diagonal over clusters. $R$
uses the estimator's exact cross-fit ridge smoother on the features of a draw independent of the
evaluation panels. $V_{P}$ is computed on each feature draw and averaged over the draws; a split's
predicted ratio is its averaged $V_{P}$ over the class-size-weighted mean of the averaged $V_{P}$ over
the $35$ classes. A per-coefficient version, $V$ of~\eqref{eq:V} for each regressor alone over $40$
feature draws, ranks
nearly as well (weighted $\rho$ $0.88$, $0.94$, $0.97$, $0.98$, $0.98$, $0.95$ at $g = 2$, in the row
order of Table~\ref{tab:ranking}) but overshoots contiguous blocks ($1.17$ to $1.73$ predicted), because it
ignores the partialling of the other regressor. Two other conventions for $\rho$ of $V_{P}$ at $g = 2$, in the same row order: unweighted over the 35
classes, $0.862$, $0.933$, $0.952$, $0.971$, $0.982$, $0.969$; and Spearman over the 462 splits
themselves, each class's splits sharing a mid-rank, $0.844$, $0.947$, $0.939$, $0.973$, $0.983$,
$0.959$.

\paragraph{Bias of each split.} Each class's mean error over the panels, over its standard error: the
largest in a cell is $1.39$, $1.65$, $1.53$, $1.00$, $1.65$, $1.02$ at $g = 2$ and $0.97$, $0.65$,
$1.52$, $1.17$ at $g = 8$, in the row order of Table~\ref{tab:ranking}. No class's empirical mean error exceeds $7.6\%$ of its root MSE, so the squared empirical
unconditional mean error accounts for at most $0.6\%$ of any class's observed MSE. Because
$(\E[b_{\Fp}])^{2} \le \E[b_{\Fp}^{2}]$ by Jensen's inequality, a small unconditional mean error does
not by itself bound the conditional bias contribution $\E[b_{\Fp}^{2}]$ in the decomposition
$\mathrm{MSE} = \E[b_{\Fp}^{2}] + \E[a_{\Fp}^{\top}Ca_{\Fp}]$ of Lemma~\ref{lem:valid}. For the five evaluated design strategies (designed, random, contiguous, as-independent, and
cluster-random), direct per-panel evaluation of
$b_{\Fp} = (\tilde D^{\top}\tilde D)^{-1}\tilde D^{\top}(I - P_{\Fp})h$ in Appendix~\ref{app:inference}
confirms that $\E[b_{\Fp,j}^{2}]/\mathrm{MSE}_{j} \le 0.073\%$, indicating that their observed MSE
differences are predominantly variance-driven.

\paragraph{Misspecified inputs.} At each true $\varphi \in \{0.3, 0.6, 0.9\}$ ($g = 2$), $V_{P}$ is rebuilt
with $S$ and $C$ taken at every combination of $\hat\varphi \in \{0.3, 0.6, 0.9\}$, $\hat\delta \in \{1, 2\}$
and $\hat\gamma \in \{(1, 0.35, 0.2), (1, 0.7, 0.4), (1, 1.05, 0.6), (1, 0.7, 0)\}$, the last dropping the
second shell; $R$ is the estimator's smoother on the true panel's features, which the practitioner
observes. Of the $24$ combinations at each $\varphi$ one is correct, leaving $69$ wrong ones per effect.
The selected split is then scored by its Monte Carlo MSE under the true panel, from the same paired runs as
Table~\ref{tab:ranking}. Parity is selected in $121$ of the $144$ cells, including every cell at
$\varphi = 0.9$. Over the $138$ misspecified cells the selection lowers the MSE below the expected random
split in all but two, one failure at both values of $\hat\delta$: at $\varphi = 0.3$, $\hat\varphi = 0.9$
and halved spillover weights it selects $000111000111$, at $1.031$ on the direct effect. Its
MSE is a median $0\%$ above the best of the 462 splits, and at most $13.2\%$ on the direct effect and
$3.8\%$ on the spillover effect.

\paragraph{A wrong graph.} At each true $\varphi$ ($g = 2$), $V_{P}$ is rebuilt on a wrong graph:
$S$ and $C$ are the model's at the true $\varphi$, $\delta$ and $\gamma$ but on the believed
adjacency, $R$ is the smoother on the true panel's features ($20$ draws), and $V_{P}$ is minimised
over all $462$ splits; the selected split is scored as above. The believed graphs drop one cycle edge
(a path), drop two opposite edges (two paths of six), add every second-neighbour edge, or are a
$12$-cycle through the units in a random order (five orders). With the true cycle the same procedure
selects parity except for the spillover effect at $\varphi = 0.3$ ($001011001011$, $0.947$), and one
missing edge changes the selected class only there, at the same $0.947$. Over the
$48$ wrong-graph cells the selection lowers the MSE below the expected random split's in $47$, with
the interval below one in $38$ and above one in none; its MSE is a median $4.2\%$ above the best of
the $462$ splits, and at most $7.6\%$ for missing edges, $19.2\%$ for spurious edges and $77.9\%$
for a cycle in the wrong order. The failure is at $\varphi = 0.9$ under one of the wrong orders, on
the direct effect: $1.020$ $[0.936,\,1.107]$ of the expected random split's.

\paragraph{Estimated inputs.} On each of the $1000$ panels of Table~\ref{tab:ranking} at $g = 2$ the
inputs of $V_{P}$ are estimated from that panel alone, which is then split and fitted as before. The
nuisances are linear in the features $\Phi$, so the residual of a least-squares pilot of the treatment on
$\Phi$ is $\eta$ projected off $\Phi$, and that of the outcome on $\Phi$, the treatment and the exposure is the
outcome disturbance projected off their span. The residuals' space-time moments, $v_{i}(t+\ell)v_{j}(t)$
averaged over clusters, periods and the unit pairs at each cycle distance $0$ to $4$ for lags
$\ell = 0$ to $4$, are matched by least squares to their exact expectation under the model after the
projection: the treatment's give the persistence, on a grid of step $0.005$ in $[0, 0.99]$ with a free
scale, and the outcome's at $\hat\varphi$ the lag $\hat\delta \in \{0, 1, 2, 3\}$, the weights
$(1, \hat\gamma_{1}, \hat\gamma_{2})$ on a grid of step $0.05$ in $[0, 1.5]$, and a nonnegative scale
and white-noise variance. $V_{P}$ at the estimates, with
$R$ from the panel's own features, chooses among the $35$ class representatives, and the choice is
scored by that panel's error. At $\varphi = 0.3$, $0.6$, $0.9$, $\hat\varphi$ has median $0.295$,
$0.595$, $0.900$ (10th to 90th percentiles $0.225$--$0.375$, $0.520$--$0.665$, $0.855$--$0.935$);
$\hat\delta = 1$ on $1000$, $964$ and $548$ panels, the lag being weakly identified where
$\varphi^{\delta}$ barely moves with $\delta$; and the median $(\hat\gamma_{1}, \hat\gamma_{2})$ is
$(0.75, 0.4)$, $(0.8, 0.4)$, $(0.9, 0.35)$. Parity is chosen on $53$, $93$ and $90\%$ of the panels for
the direct effect and on $31$, $67$ and $77\%$ for the spillover effect, the other panels choosing
among $5$ to $18$ other classes. The procedure's MSE is in Table~\ref{tab:estimated}; over the MSE of
parity, the split the true inputs select, it is $+0.5\%$, $-1.5\%$, $-1.0\%$, $-1.4\%$, $+2.4\%$ and
$-0.9\%$ in the row order of Table~\ref{tab:ranking}, each interval covering $0$.

\emph{A pilot panel.} These choices read the panel's outcome residuals, so Lemma~\ref{lem:valid}
does not cover them. Frozen and applied to another panel, a choice cannot depend on that panel's
outcomes: each panel is scored under the split every other panel chose, as an independent pilot of the
same design, and its squared error averaged over those $999$ pilots, a resample's copies of one panel
never serving as pilots for one another. Table~\ref{tab:estimated} sets the three side by side, in the row
order of Table~\ref{tab:ranking}: the MSE relative to the expected random split, with its 95\% paired
bootstrap interval over panels ($4000$ resamples), of the split the true inputs select (parity), the
split each panel's own estimates select (same panel) and the split an independent panel's estimates
select (pilot); the pilot's MSE over the same-panel procedure's, in per cent; and each procedure's
absolute mean error over its standard error. The pilot's MSE is $0.589$ to $0.956$ of the random
split's, every interval below $1$; $-0.1\%$ to $+2.7\%$ above the true inputs' choice, the interval
covering $0$ in three cells; and $0.3\%$ to $3.1\%$ above the same-panel procedure's, the interval
excluding $0$ in one cell only. Adapting the folds to the panel's own outcomes thus buys at most a few
per cent, and gives up the lemma. Neither procedure is detectably biased: its mean error is at most
$1.58$ standard errors and $5.0\%$ of its root MSE with the panel's own choice, and $1.38$ and $4.2\%$
with a pilot's.

\begin{table}[htbp]
  \caption{Estimated and pilot inputs on $C_{12}$, $g = 2$, $1000$ paired panels: MSE relative to
    the expected random split (with 95\% paired bootstrap intervals) for the split selected at the
    true inputs (parity), from each panel's own moment-matched estimates (same panel), and from an
    independent pilot panel's estimates (pilot); the pilot's MSE over the same-panel procedure's;
    and each procedure's absolute mean error over its standard error.}
  \label{tab:estimated}
  \centering
  \footnotesize
  \setlength{\tabcolsep}{3pt}
  \begin{tabular}{rlccccc}
    \toprule
    $\varphi$ & effect & true inputs & same panel & pilot & pilot over same, \% & $|t|$, same and pilot \\
    \midrule
    0.3 & direct & 0.931 $[0.879,\,0.983]$ & 0.936 $[0.889,\,0.985]$ & 0.944 $[0.911,\,0.976]$ & $+0.9$ $[-2.9,\,4.7]$ & 0.51, 0.25 \\
     & spillover & 0.957 $[0.919,\,0.995]$ & 0.943 $[0.906,\,0.979]$ & 0.956 $[0.936,\,0.977]$ & $+1.5$ $[-1.6,\,4.9]$ & 1.58, 1.38 \\
    0.6 & direct & 0.800 $[0.753,\,0.845]$ & 0.792 $[0.746,\,0.836]$ & 0.804 $[0.760,\,0.846]$ & $+1.5$ $[-0.8,\,3.8]$ & 0.22, 0.22 \\
     & spillover & 0.908 $[0.876,\,0.940]$ & 0.895 $[0.865,\,0.925]$ & 0.914 $[0.889,\,0.939]$ & $+2.1$ $[-0.3,\,4.6]$ & 0.60, 0.65 \\
    0.9 & direct & 0.573 $[0.526,\,0.625]$ & 0.587 $[0.540,\,0.639]$ & 0.589 $[0.545,\,0.636]$ & $+0.3$ $[-2.9,\,3.4]$ & 1.40, 1.05 \\
     & spillover & 0.813 $[0.782,\,0.845]$ & 0.806 $[0.777,\,0.837]$ & 0.831 $[0.805,\,0.858]$ & $+3.1$ $[1.4,\,4.9]$ & 1.02, 0.83 \\
    \bottomrule
  \end{tabular}
\end{table}

\paragraph{Three folds.} The $5775$ balanced 3-partitions of $C_{12}$ fall into $297$ classes under the
dihedral group and the permutations of the fold labels. Panel, estimator, seeds and predictor are those
of the $K = 2$ study at $\varphi = 0.6$, $g = 2$: $1000$ paired panels, $V_{P}$ averaged over $20$ feature
draws. $\rho_{w}$ with the MSE is $0.909$ and $0.880$ for $V_{P}$ and $0.843$ and $0.884$ for $Q(x)$
(direct, spillover); unweighted over the classes $V_{P}$ gives $0.921$ and $0.884$, and over the $5775$
partitions $0.907$ and $0.879$. $V_{P}$ and $Q(x)$ both select $(012)^{4}$, which measures $0.874$
$[0.839, 0.911]$ and $0.953$ $[0.929, 0.976]$ of the random split against $0.881$ and $0.943$
predicted, at the $0.3$rd and $0.1$st percentile of the $5775$ by Monte Carlo MSE, within $0.4\%$ of
the best classes, $010210210212$ ($0.871$) and $010212010212$ ($0.952$). Both gains are smaller than
parity's at $K = 2$ in the same setting ($0.800$ and $0.908$). Contiguous blocks $0^{4}1^{4}2^{4}$, the
worst of the $5775$, are predicted at $1.121$ and $1.147$ and measure $1.183$ $[1.128, 1.243]$ and
$1.128$ $[1.092, 1.164]$.

\paragraph{Learned nuisances.} The forest is a random forest \parencite{pedregosa2011} of $100$ trees with
at least $5$ rows a leaf, on the ridge study's covariates (own and neighbour-mean $\zeta$ and $z$). The
network is a message-passing graph network on the raw covariates $(\zeta, z)$: each of two layers of $16$
tanh units adds an affine map of a row's state to one of the mean state of its two graph neighbours in
the same period, and an affine readout follows; one network per nuisance and fold is trained
full-batch by Adam at learning rate $3\cdot10^{-3}$ for $400$ steps, messages passing over the whole
panel and the loss taken on the training rows. Both learners keep their seeds across splits, so the
splits share their randomness as they share the panels, and neither was tuned. On the parity split at
$\varphi = 0.6$ (ten panels) the in-fold and out-of-fold errors over the target's variance (outcome,
treatment, exposure) are $0.88$, $0.51$, $0.53$ and $1.00$, $0.62$, $0.59$ for ridge, $0.53$, $0.31$,
$0.32$ and $1.01$, $0.65$, $0.63$ for the forest, and $0.20$, $0.20$, $0.25$ and $1.47$, $0.85$, $0.76$
for the network, which fits its training fold closely and generalises worst. Two random halves of
the network's panels also agree on the ranking less than ridge's do (Table~\ref{tab:learners}, column
halves), so part of its lower $\rho_{w}$ is Monte Carlo noise. The network's
$35 \times 2 \times 3$ fits of a panel run as one batch in single precision on the laptop's GPU; on
eight panels at $\varphi = 0.6$ the same batch on a CPU, and a sequential implementation fitting one network at a time,
reproduce its coefficients to a median $10^{-4}$ and at most $1.3\cdot10^{-2}$, against
root-mean-square errors of $0.20$ to $0.28$. Table~\ref{tab:learners} gives every cell. Under the
forest parity lowers the MSE below the random split in all six cells, every interval excluding $1$,
and is the best split or within $2.3\%$ of it, and contiguous blocks are among the three costliest of
the $35$ classes. Under the network parity is again the best split at $\varphi = 0.9$; at
$\varphi = 0.3$ its MSE is $20$ to $60\%$ above ridge's and its own ranking is barely reproducible
across halves of its panels. Over the twelve learned cells contiguous blocks cost more than the
random split in eleven, each interval excluding $1$.

\begin{table}[ht]
  \caption{Robustness of the selection, $\varphi = 0.6$, $g = 2$, $1000$ paired panels. $\rho_{w}$: of
    $V_{P}$ (built from the ridge smoother) with the Monte Carlo MSE, class-size weighted, mid-ranks.
    Selected split: MSE over the expected random split, 95\% paired bootstrap interval; contiguous
    blocks: the same ratio, every interval above $1$ (Tables~\ref{tab:ranking} and~\ref{tab:learners},
    and the three-fold paragraph above).
    Misspecified inputs (all three $\varphi$, $138$ cells): the selection beats the expected random
    split in $136$, at a median $0\%$ and at most $13.2\%$ (direct) and $3.8\%$ (spillover) above the
    best split.}
  \label{tab:robust}
  \centering
  \footnotesize
  \setlength{\tabcolsep}{2pt}
  \begin{tabular}{lcrrllrr}
    \toprule
    & & \multicolumn{2}{c}{$\rho_{w}$} & \multicolumn{2}{c}{selected split} & \multicolumn{2}{c}{contiguous blocks} \\
    \cmidrule(lr){3-4}\cmidrule(lr){5-6}\cmidrule(lr){7-8}
    variant & split & dir. & spill. & direct & spillover & direct & spillover \\
    \midrule
    ridge, $K = 2$ & parity & 0.938 & 0.972 & 0.800 $[0.753,\,0.845]$ & 0.908 $[0.876,\,0.940]$ & 1.257 & 1.279 \\
    ridge, $K = 3$ & $(012)^{4}$ & 0.909 & 0.880 & 0.874 $[0.839,\,0.911]$ & 0.953 $[0.929,\,0.976]$ & 1.183 & 1.128 \\
    forest & parity & 0.884 & 0.874 & 0.823 $[0.774,\,0.872]$ & 0.912 $[0.879,\,0.945]$ & 1.198 & 1.281 \\
    network & parity & 0.692 & 0.637 & 0.903 $[0.836,\,0.974]$ & 1.032 $[0.964,\,1.102]$ & 1.120 & 1.274 \\
    estimated, same panel & per panel & -- & -- & 0.792 $[0.746,\,0.836]$ & 0.895 $[0.865,\,0.925]$ & -- & -- \\
    estimated, pilot & per pilot & -- & -- & 0.804 $[0.760,\,0.846]$ & 0.914 $[0.889,\,0.939]$ & -- & -- \\
    \bottomrule
  \end{tabular}
\end{table}

\paragraph{The earlier two-split gate.} Before the ranking study, parity was tested against contiguous
blocks on panels of $p = 12$ periods ($m = 12$, $300$ draws, Table~\ref{tab:gate}), white noise $0.05\nu$
and the estimator of \S\ref{sec:empirics}; the measured ratio is that of the sample variances of the
direct-effect estimates, with $2000$ bootstrap resamples of the draws. The prediction was a time-pooled
variant of the fold-mean functional: Theorem~\ref{thm:reduction} with every row as a
unit, so that a row is predicted from the other fold's rows of all periods, which unlike $Q(x)$ depends
on $p$. It ranked the pair correctly wherever the sign was resolved, but at $\varphi = 0.9$ the measured
ratio lay $16.5$ to $30.9\%$ below the prediction, outside all three intervals. $Q(x)$ lies inside all six
intervals, and inside $7$ of $12$ on two further panel streams in the supplement; at $\varphi = 0.9$ the
measured ratio is still below $Q(x)$ in all nine cells of the three streams, by $10$ to $26\%$ of
$Q(x)$. In the ranking study at
$\varphi = 0.9$, $g = 2$, $Q(x)$ predicts the same ratio, $0.408$, for both effects, against $0.403$
measured on the direct effect and $0.583$ on the spillover effect; $V_{P}$, which carries the second
regressor, predicts $0.407$ and $0.589$. The exposure is a regressor correlated across units
(\S\ref{sec:reduction}), and each regressor's own covariance is enough to separate the two effects
without the ridge smoother: under fold means with each coefficient's own regressor covariance, $V$
of~\eqref{eq:V} predicts $0.366$ and $0.638$, overshooting the measured separation.

\begin{table}[ht]
  \caption{Parity over contiguous blocks: the variance ratio predicted by the time-pooled fold mean and
    by $Q(x)$, against an estimator's measured ratio; $m = 12$, $p = 12$, $300$ draws a cell, 95\%
    percentile bootstrap intervals.}
  \label{tab:gate}
  \centering
  \small
  \begin{tabular}{rrrrrc}
    \toprule
    $g$ & $\varphi$ & time-pooled & $Q(x)$ & measured & 95\% CI \\
    \midrule
    2  & 0.3 & 0.824 & 0.832 & 0.769 & $[0.667,\,0.895]$ \\
    6  & 0.3 & 0.934 & 0.920 & 0.994 & $[0.882,\,1.106]$ \\
    20 & 0.3 & 0.979 & 0.972 & 0.972 & $[0.909,\,1.042]$ \\
    2  & 0.9 & 0.469 & 0.408 & 0.324 & $[0.240,\,0.434]$ \\
    6  & 0.9 & 0.740 & 0.685 & 0.576 & $[0.471,\,0.702]$ \\
    20 & 0.9 & 0.906 & 0.881 & 0.757 & $[0.652,\,0.890]$ \\
    \bottomrule
  \end{tabular}
\end{table}

\paragraph{Five practitioner splits.} On $C_{12}$ ($\varphi = 0.6$, $p = 16$, $120$ paired draws,
$10\,000$ paired bootstrap resamples), relative to one random-unit split used on every draw
(Table~\ref{tab:arms}). The fold-mean design there is stripes, the $Q(x)$ optimum; it ties the random
unit split ($0.906$, $[0.776, 1.065]$), in line with the $0.934$ that stripes measure on the direct
effect against the expected random split in the ranking study at the same $\varphi$. Across $g = 2$, $4$, $8$, $20$,
contiguous blocks cost $1.370$, $1.139$, $1.083$, $1.047$ and exclusion $1.666$, $1.240$, $1.241$, $1.078$ on
the direct effect: exclusion always costs more than blocks, while only $g = 2$ separates contiguous blocks from the
baseline, and exclusion separates at $g \le 8$ but not at $20$ ($[0.976, 1.198]$). On a $3\times4$ torus and
a random cubic graph exclusion cannot run at $K = 2$; \textcite{neighbourhoodstability2025}
note the same shrinking of training folds under exclusion. The pseudorandom generator spends a different number
of bits per element at 64-bit precision, so the two precisions draw different panels; exclusion
separates from the baseline at both, contiguous blocks on the spillover effect at both (lower
bounds $1.145$ and $1.136$) and on the direct effect only at 32 bits ($[1.101, 1.732]$ against
$[0.933, 1.591]$).

\begin{table}[ht]
  \caption{Practitioner splits on $C_{12}$ at $g = 2$: MSE relative to one fixed random-unit split on
    the same draws, not to the expected random split of Table~\ref{tab:ranking}; 95\% paired bootstrap
    intervals.}
  \label{tab:arms}
  \centering
  \small
  \begin{tabular}{lcc}
    \toprule
    split & direct & spillover \\
    \midrule
    random rows          & 0.861 $[0.692,\,1.076]$ & 0.976 $[0.847,\,1.120]$ \\
    random units         & 1.000                   & 1.000 \\
    fold-mean design     & 0.906 $[0.776,\,1.065]$ & 0.995 $[0.888,\,1.105]$ \\
    contiguous blocks    & 1.370 $[1.101,\,1.732]$ & 1.357 $[1.145,\,1.614]$ \\
    hop-one exclusion    & 1.666 $[1.276,\,2.206]$ & 1.612 $[1.307,\,1.972]$ \\
    \bottomrule
  \end{tabular}
\end{table}

\begin{table}[!ht]
  \caption{Three nuisance learners on the panels of Table~\ref{tab:ranking} ($g = 2$, $1000$ paired
    panels each). MSE: the learner's MSE at the expected random split over ridge's. $\rho_{w}$: of
    $V_{P}$, built from the ridge smoother, with the learner's Monte Carlo MSE. Halves: $\rho_{w}$ between
    the MSEs of two random halves of the panels, averaged over $200$ halvings; $V_{P}$ agrees with a
    half better than the other half does in every row. Parity and contiguous blocks: Monte Carlo MSE
    relative to the learner's own expected random split, with 95\% paired bootstrap intervals.}
  \label{tab:learners}
  \centering
  \small
  \begin{tabular}{rllrrrll}
    \toprule
    $\varphi$ & effect & learner & MSE & $\rho_{w}$ & halves & parity & contiguous blocks \\
    \midrule
    0.3 & direct & ridge & 1.00 & 0.867 & 0.49 & 0.931 $[0.879,\,0.983]$ & 1.115 $[1.055,\,1.179]$ \\
    & & forest & 1.00 & 0.760 & 0.52 & 0.935 $[0.884,\,0.989]$ & 1.079 $[1.020,\,1.138]$ \\
    & & network & 1.60 & 0.344 & 0.24 & 0.946 $[0.874,\,1.028]$ & 0.987 $[0.918,\,1.057]$ \\
    \addlinespace
    & spillover & ridge & 1.00 & 0.941 & 0.57 & 0.957 $[0.919,\,0.995]$ & 1.176 $[1.124,\,1.228]$ \\
    & & forest & 0.96 & 0.862 & 0.51 & 0.961 $[0.923,\,0.997]$ & 1.184 $[1.130,\,1.236]$ \\
    & & network & 1.20 & 0.542 & 0.14 & 1.046 $[0.979,\,1.114]$ & 1.124 $[1.059,\,1.191]$ \\
    \midrule
    0.6 & direct & ridge & 1.00 & 0.938 & 0.80 & 0.800 $[0.753,\,0.845]$ & 1.257 $[1.188,\,1.329]$ \\
    & & forest & 0.98 & 0.884 & 0.80 & 0.823 $[0.774,\,0.872]$ & 1.198 $[1.135,\,1.266]$ \\
    & & network & 1.42 & 0.692 & 0.57 & 0.903 $[0.836,\,0.974]$ & 1.120 $[1.041,\,1.205]$ \\
    \addlinespace
    & spillover & ridge & 1.00 & 0.972 & 0.79 & 0.908 $[0.876,\,0.940]$ & 1.279 $[1.221,\,1.336]$ \\
    & & forest & 0.95 & 0.874 & 0.79 & 0.912 $[0.879,\,0.945]$ & 1.281 $[1.222,\,1.339]$ \\
    & & network & 0.98 & 0.637 & 0.41 & 1.032 $[0.964,\,1.102]$ & 1.274 $[1.198,\,1.349]$ \\
    \midrule
    0.9 & direct & ridge & 1.00 & 0.977 & 0.89 & 0.573 $[0.526,\,0.625]$ & 1.422 $[1.278,\,1.573]$ \\
    & & forest & 0.92 & 0.967 & 0.88 & 0.606 $[0.560,\,0.656]$ & 1.344 $[1.222,\,1.477]$ \\
    & & network & 0.94 & 0.873 & 0.76 & 0.705 $[0.643,\,0.771]$ & 1.233 $[1.137,\,1.334]$ \\
    \addlinespace
    & spillover & ridge & 1.00 & 0.959 & 0.89 & 0.813 $[0.782,\,0.845]$ & 1.393 $[1.317,\,1.467]$ \\
    & & forest & 0.89 & 0.960 & 0.90 & 0.838 $[0.808,\,0.869]$ & 1.421 $[1.345,\,1.499]$ \\
    & & network & 0.88 & 0.921 & 0.73 & 0.875 $[0.834,\,0.920]$ & 1.361 $[1.287,\,1.436]$ \\
    \bottomrule
  \end{tabular}
\end{table}

\paragraph{Cluster-robust standard errors.} On $16$ clusters of $8$ units over $16$ periods the clustered
standard error over the heteroskedasticity-robust one averages $1.87$ on the spillover coefficient and
$0.93$ on the direct one across eight draws: the exposure is a shell sum and spatially smooth, while the
treatment's exogenous part is independent across units \parencite{liangzeger1986, djogbenou2019}.

\paragraph{Topologies.} $m = 34$: the karate club network of \textcite{zachary1977}, with $78$ edges and degrees $1$ to
$17$; Erd\H{o}s--R\'enyi and random geometric graphs drawn at the karate network's mean degree $4.59$
in expectation and redrawn until connected (realised $4.53$ and $3.29$: the geometric radius ignores
the unit square's boundary); Barab\'asi--Albert with two edges per new vertex (mean degree $3.8$); a
two-block stochastic block model ($p_{\mathrm{in}} = 0.25$, $p_{\mathrm{out}} = 0.02$; mean degree
$4.3$); and $C_{34}$. The fewest-cut-edges baseline
maximises the same-fold adjacency by swaps from a Fiedler-vector start and $15$ random starts;
exhaustive enumeration of all $1\,166\,803\,110$ balanced bisections shows this local search attains
the exact minimum cut on five of the six graphs ($2, 10, 18, 7, 3$ cut edges) and cuts $15$ edges on
Barab\'asi--Albert against the exact minimum of $14$ (which yields $V/V_{\mathrm{rand}} = 1.492$,
$1.782$, $2.234$ at $g = 1$, $x = 0.3, 0.6, 0.9$, and $1.085$ at $g = 8$, $x = 0.6$).

\paragraph{Irregular graphs.} Table~\ref{tab:irregular} runs the estimator of \S\ref{sec:empirics} on
the karate network at $g = 1, 2$ and the Erd\H{o}s--R\'enyi graph at $g = 2$, with the panel, seeds and
bootstrap of Table~\ref{tab:ranking} and $2000$ paired panels per setting; the random split is four
fresh uniformly random balanced splits a panel. The $1.2\cdot10^{9}$ bisections of $34$ units cannot
be enumerated, so $V_{P}$'s split is a local optimum: a first-improvement swap descent of $V_{P}$
($20$ feature draws) from six starts, the $Q(x)$ design, the two first-order designs, the
fewest-cut-edges split and two random splits, whose ends lie within $0.030$ of each other in
predicted ratio and all below the 10th percentile of $2000$ random splits. On the feature draws the
descent minimised, $V_{P}$ is optimistic at $\varphi = 0.9$, by up to $0.048$; on $20$ independent
draws, which Table~\ref{tab:irregular} reports, its mean absolute error falls from $0.021$ to $0.010$,
the largest being $0.034$. All but one of the selected splits measure below the random split; the
exception, the spillover effect on the Erd\H{o}s--R\'enyi graph at $\varphi = 0.3$, measures $1.003$
$[0.994, 1.013]$ where $V_{P}$ predicts $0.990$, a gain below $\tau = 0.02$, so
Algorithm~\ref{alg:diagnostic} returns a random split there. The fewest-cut-edges split measures above
the random split in all $18$ cells but below $Q(x)$'s ratio for it in every one ($Q(x)$: $1.18$ to
$4.31$; measured: $1.06$ to $2.36$ direct, $1.01$ to $1.76$ spillover), and $Q(x)$'s own design, whose
direct effect Table~\ref{tab:irregular} reports, measures $0.97$ to $1.00$ on the spillover effect. The largest
mean error of any split over its standard error is $2.10$ and no mean error exceeds $4.7\%$ of its root
MSE.

\paragraph{Other processes.} Table~\ref{tab:processes} changes one part of the panel at a time, on
$C_{12}$ at $g = 2$ with $2000$ paired panels: (a) the confounder $z$ is not averaged with its
neighbours, rescaled to the same marginal variance; (b) the outcome disturbance propagates with
$\gamma = (1, 0, 0)$, so the noise is independent across units while the exposure keeps its weights;
(c) every AR(1) innovation is Student-$t$ with three degrees of freedom, scaled to unit variance.
$V_{P}$ is rebuilt from each process's own feature draws and second moments. With an independent
confounder the gains shrink but survive, and $V_{P}$ moves the spillover design from parity to
stripes, which measure $0.968$, $0.942$, $0.894$ while parity no longer helps that effect ($1.016$,
$1.016$, $1.000$). With noise that does not spread over the graph $Q(x)$ is flat and predicts no
design effect, and the direct effect agrees at $\varphi = 0.3$ and $0.6$, where $V_{P}$'s split measures
$0.990$ $[0.955, 1.026]$ and $0.974$ $[0.940, 1.008]$; at $\varphi = 0.9$ it measures $0.945$
$[0.908, 0.984]$, a gain whose interval excludes $1$. Contiguous blocks measure $0.996$, $0.974$,
$0.960$. The
spillover effect does not: parity measures $0.955$, $0.893$, $0.805$ and blocks $1.091$, $1.163$,
$1.176$, as $V_{P}$ predicts ($0.973$, $0.919$, $0.813$; $1.063$, $1.127$, $1.149$), because the
exposure is a sum over shells and so correlated across units whatever the noise
(Appendix~\ref{app:invariances}). Under $t_{3}$ innovations---which have infinite third absolute moment and thus sit outside
Proposition~\ref{prop:inference}(ii)'s finite-third-moment hypothesis as a heavy-tailed stress
test---the selected splits still measure within $0.06$
of $V_{P}$, but one panel carries up to $8\%$ of a split's squared error, the intervals widen and
$\rho_{w}$ falls at $\varphi = 0.3$; the float32 solve of the estimator returns no number on one extreme heavy-tailed panel
at $\varphi = 0.3$ due to single-precision ill-conditioning, and that panel is dropped for every split.

\begin{table}[htbp]
  \caption{Other processes on $C_{12}$, $g = 2$, $K = 2$: the split $V_{P}$ selects for each effect,
    $V_{P}$'s predicted and the measured MSE relative to the expected random split ($2000$ paired
    panels; the first three rows are Table~\ref{tab:ranking}'s $1000$; $1999$ for $t_{3}$ at
    $\varphi = 0.3$, where the estimator returns no number on one panel), and $\rho_{w}$ of $V_{P}$ with
    the MSE over the 35 classes (direct, spillover).}
  \label{tab:processes}
  \centering
  \scriptsize
  \setlength{\tabcolsep}{2.5pt}
  \begin{tabular}{lrlrllrlc}
    \toprule
    & & \multicolumn{3}{c}{direct} & \multicolumn{3}{c}{spillover} & \\
    \cmidrule(lr){3-5}\cmidrule(lr){6-8}
    process & $\varphi$ & split & predicted & measured [95\% CI] & split & predicted & measured [95\% CI] & $\rho_{w}$ \\
    \midrule
    \S\ref{sec:empirics} & 0.3 & \texttt{010101010101} & 0.934 & 0.931 $[0.879,\,0.983]$ & \texttt{010101010101} & 0.963 & 0.957 $[0.919,\,0.995]$ & $0.87$, $0.94$ \\
    \S\ref{sec:empirics} & 0.6 & \texttt{010101010101} & 0.792 & 0.800 $[0.753,\,0.845]$ & \texttt{010101010101} & 0.921 & 0.908 $[0.876,\,0.940]$ & $0.94$, $0.97$ \\
    \S\ref{sec:empirics} & 0.9 & \texttt{010101010101} & 0.525 & 0.573 $[0.526,\,0.625]$ & \texttt{010101010101} & 0.822 & 0.813 $[0.782,\,0.845]$ & $0.98$, $0.96$ \\
    independent $z$ & 0.3 & \texttt{001100110011} & 0.939 & 0.964 $[0.922,\,1.004]$ & \texttt{001100110011} & 0.953 & 0.968 $[0.935,\,1.001]$ & $0.79$, $0.85$ \\
    independent $z$ & 0.6 & \texttt{010101010101} & 0.872 & 0.868 $[0.828,\,0.910]$ & \texttt{001100110011} & 0.926 & 0.942 $[0.915,\,0.970]$ & $0.90$, $0.92$ \\
    independent $z$ & 0.9 & \texttt{010101010101} & 0.734 & 0.775 $[0.713,\,0.844]$ & \texttt{001100110011} & 0.906 & 0.894 $[0.863,\,0.926]$ & $0.89$, $0.80$ \\
    no noise spillover & 0.3 & \texttt{000111000111} & 0.970 & 0.990 $[0.955,\,1.026]$ & \texttt{010101010101} & 0.973 & 0.955 $[0.919,\,0.991]$ & $-0.21$, $0.59$ \\
    no noise spillover & 0.6 & \texttt{000000111111} & 0.923 & 0.974 $[0.940,\,1.008]$ & \texttt{010101010101} & 0.919 & 0.893 $[0.861,\,0.924]$ & $0.42$, $0.81$ \\
    no noise spillover & 0.9 & \texttt{000111000111} & 0.909 & 0.945 $[0.908,\,0.984]$ & \texttt{010101010101} & 0.813 & 0.805 $[0.775,\,0.836]$ & $0.69$, $0.89$ \\
    $t_{3}$ innovations & 0.3 & \texttt{001010110101} & 0.891 & 0.908 $[0.715,\,1.164]$ & \texttt{001010110101} & 0.933 & 0.948 $[0.837,\,1.067]$ & $-0.06$, $0.47$ \\
    $t_{3}$ innovations & 0.6 & \texttt{010101010101} & 0.804 & 0.862 $[0.696,\,1.070]$ & \texttt{001010110101} & 0.916 & 0.955 $[0.901,\,1.015]$ & $0.43$, $0.83$ \\
    $t_{3}$ innovations & 0.9 & \texttt{010101010101} & 0.564 & 0.561 $[0.463,\,0.660]$ & \texttt{010101010101} & 0.846 & 0.822 $[0.793,\,0.851]$ & $0.71$, $0.97$ \\
    \bottomrule
  \end{tabular}
\end{table}

\paragraph{First order against $V_{P}$.} Algorithm~\ref{alg:diagnostic} was run with each ratio on
$96$ cells, $C_{12}$ at $K = 2, 3$ and Table~\ref{tab:topology}'s six graphs at $K = 2$, each at
$g \in \{1, 2, 4, 8\}$ and $\varphi \in \{0.3, 0.6, 0.9\}$, for both effects ($192$ cases): the
first-order design and ratio of Proposition~\ref{prop:firstorder} with the random mass of line 2,
against $V_{P}$'s own design (exact over the classes on $C_{12}$, a swap descent on $34$ units) and its
ratio to $V_{P}$'s mean over random splits (every class on $C_{12}$, $300$ random splits on $34$
units). At $\tau = 0.02$ they disagree in $50$ cases: in $45$ the first-order ratio returns a random
split where $V_{P}$ predicts a gain of at least $\tau$, in $5$ the reverse; the first-order gain is a
median $0.62$ of $V_{P}$'s at the same split, and in $17$ cases the first-order variance
$V_{0}[1 - 2(\one^{\top}\Omega\one - \mass{\Omega})]$, $\Omega = \bar H\circ W$
(Proposition~\ref{prop:firstorder}), is not positive, $15$ of them on the 34-unit graphs, all at $g \le 2$
and $\varphi \ge 0.6$. As a search objective the
first-order cut mostly holds up: by $V_{P}$ its split is within $0.1\%$ of $V_{P}$'s own design at the
median and $3.2\%$ at the 90th percentile. The first-order mass ranks splits as $V_{P}$ does on the
cycles and the geometric graph, median Spearman $0.95$ to $0.99$, but less well for the spillover
effect on the Barab\'asi--Albert, Erd\H{o}s--R\'enyi and karate graphs, $0.45$ to $0.63$. Measured on
the $46$ cells with an estimator MSE, the first-order split is worse than random in $6$, all for the
spillover effect on $34$-unit graphs and by up to $11\%$, $2$ of them with the interval above one (the
Erd\H{o}s--R\'enyi graph at $g = 2$, $\varphi = 0.9$: $1.023$ $[1.005, 1.041]$; the karate network at
$g = 1$, $\varphi = 0.9$: $1.106$ $[1.080, 1.132]$), and $V_{P}$'s split in one, its interval covering
one.

\paragraph{Tolerance and fold count.} Table~\ref{tab:tau} scores Algorithm~\ref{alg:diagnostic}'s
decision on every cell with a measured MSE: Table~\ref{tab:ranking}, Table~\ref{tab:processes} and
Table~\ref{tab:irregular}, the design measured being $V_{P}$'s split or the first-order split. The
default $\tau = 0.02$ is about the median error of $V_{P}$'s prediction at the split it selects
($0.017$; 90th percentile $0.046$). With $\rho$ from $V_{P}$ it returns no split that measures above
random and gives up one measurable gain, of $1.3\%$ (the Erd\H{o}s--R\'enyi graph, $\varphi = 0.6$,
spillover: $0.987$ $[0.979, 0.995]$); $\tau = 0.01$ keeps that gain but returns a split
that measures $0.3\%$ above random, its interval covering one, and $\tau = 0.05$ gives up $8$
measurable gains. Table~\ref{tab:foldcount} repeats the estimator study at $K \in \{2, 3, 4, 6\}$ on
$C_{12}$, $g = 2$, $1000$ paired panels, $V_{P}$ selecting among all balanced partitions ($462$,
$5775$, $15\,400$ and $10\,395$); the gain over the random split at the same $K$ shrinks with $K$, as
Table~\ref{tab:topology} predicts, in every cell but two, where it is the same at $K = 4$ and $6$ to
within $0.1$ points, while the MSE itself is lower at $K = 3$ than at
$K = 2$ in $5$ of $6$ cells, by up to $11\%$ (the exception: $\varphi = 0.9$, spillover, $1.031$
$[0.993, 1.067]$). $V_{P}$'s smallest predicted MSE over the four $K$ was the smallest measured one in
all six cells; between $K = 3$, $4$ and $6$ the designed splits' measured MSE differs by at most
$6.5\%$.

\begin{table}[ht]
  \caption{Algorithm~\ref{alg:diagnostic}'s tolerance on the 46 cells with a measured MSE
    (Tables~\ref{tab:ranking}, \ref{tab:processes} and \ref{tab:irregular}), with $\rho$ from $V_{P}$ or
    to first order: designs returned, of them gains whose interval lies below one, such gains lost by
    returning a random split, designs measuring above the random split, and the mean realised MSE
    ratio ($1$ for a random split).}
  \label{tab:tau}
  \centering
  \footnotesize
  \setlength{\tabcolsep}{2pt}
  \begin{tabular}{rrrrrrrrrrr}
    \toprule
    & \multicolumn{5}{c}{$\rho$ from $V_{P}$} & \multicolumn{5}{c}{$\rho$ to first order} \\
    \cmidrule(lr){2-6}\cmidrule(lr){7-11}
    $\tau$ & design & gain & lost & $> 1$ & mean & design & gain & lost & $> 1$ & mean \\
    \midrule
    0.00 & 46 & 33 & 0 & 1 & 0.907 & 42 & 22 & 3 & 5 & 0.922 \\
    0.01 & 45 & 33 & 0 & 1 & 0.907 & 38 & 22 & 3 & 4 & 0.923 \\
    0.02 & 42 & 32 & 1 & 0 & 0.907 & 33 & 21 & 4 & 4 & 0.925 \\
    0.05 & 31 & 25 & 8 & 0 & 0.915 & 19 & 15 & 10 & 3 & 0.940 \\
    0.10 & 14 & 12 & 21 & 0 & 0.936 & 11 & 7 & 18 & 3 & 0.960 \\
    \bottomrule
  \end{tabular}
\end{table}

\begin{table}[htbp]
  \caption{Fold count on $C_{12}$, $g = 2$, $1000$ paired panels: MSE relative to the expected random
    split at $K = 2$ (the denominator of Table~\ref{tab:ranking}, so the $K = 2$ row is that table's), of
    the split $V_{P}$ selects among the balanced $K$-partitions (measured, $V_{P}$'s prediction in
    parentheses) and of a random split at the same $K$, whose MSE is the mean over four random splits a
    panel. That row is not the exact expected random split of \S\ref{sec:empirics}: at $\varphi = 0.6$
    it puts $(012)^{4}$'s direct effect at $0.895$ $[0.855, 0.937]$ of random, where \S\ref{sec:empirics}
    quotes $0.874$ against the exact baseline.}
  \label{tab:foldcount}
  \centering
  \small
  \setlength{\tabcolsep}{3pt}
  \begin{tabular}{lrrrrrr}
    \toprule
    & \multicolumn{2}{c}{$\varphi = 0.3$} & \multicolumn{2}{c}{$\varphi = 0.6$} & \multicolumn{2}{c}{$\varphi = 0.9$} \\
    \cmidrule(lr){2-3}\cmidrule(lr){4-5}\cmidrule(lr){6-7}
    $K$ & direct & spillover & direct & spillover & direct & spillover \\
    \midrule
    2 & 0.931 (0.934) & 0.957 (0.963) & 0.800 (0.792) & 0.908 (0.921) & 0.573 (0.525) & 0.813 (0.822) \\
    3 & 0.825 (0.786) & 0.900 (0.893) & 0.729 (0.690) & 0.892 (0.885) & 0.519 (0.472) & 0.838 (0.829) \\
    4 & 0.799 (0.759) & 0.898 (0.885) & 0.732 (0.680) & 0.897 (0.887) & 0.526 (0.485) & 0.836 (0.838) \\
    6 & 0.775 (0.737) & 0.887 (0.874) & 0.726 (0.657) & 0.886 (0.878) & 0.511 (0.457) & 0.827 (0.827) \\
    \midrule
    3, random & 0.853 & 0.923 & 0.815 & 0.936 & 0.735 & 0.909 \\
    4, random & 0.824 & 0.912 & 0.785 & 0.924 & 0.613 & 0.899 \\
    6, random & 0.785 & 0.902 & 0.744 & 0.913 & 0.556 & 0.879 \\
    \bottomrule
  \end{tabular}
\end{table}

\FloatBarrier
\section{Reproducibility}\label{app:repro}

The supplementary archive, distributed with this preprint as arXiv ancillary files (\texttt{anc/}), freezes the exact code-and-results snapshot behind this PDF (whereas the companion GitHub repositories below continue to evolve). It contains the library routines (design solver, certificates, matrix moments), a pinned Python lockfile (\texttt{uv.lock}), the scripts that regenerate the tables, the figures' data and the numbers quoted in the text (with the exceptions listed in the statement on the use of generative AI, and Appendix~\ref{app:invariances}'s polymake and Normaliz results, which ran outside the archive; a rerun of the first-start rotations of Appendix~\ref{app:certs} reproduces every value quoted but not the full distribution of heuristic values over the angles), the computer-algebra derivations, and the Rocq developments of the algebraic cores, checked to rest on nothing outside the standard library's classical reals. Clean-room verification of the packaged archive passed on Linux (Python~3.14 via \texttt{uv.lock}, Maxima~5.50, PARI/GP~2.17, Rocq~9.3, TeX Live~2026): \texttt{check\_formal.sh} verified all $27$ Maxima scripts, $2$ PARI/GP scripts and $8$ Rocq files ($115$ statements), and \texttt{pytest tests/library} passed all $78$ library unit tests. Its README gives one command per table and figure. The ranking study is $35$ classes $\times$ $1000$ panels at $g = 2$ and $400$ at $g = 8$ for
each setting, run one process per setting with one thread each; the inference study of
Appendix~\ref{app:inference}, $38$ splits $\times$ $10\,000$ panels at $g = 2, 4, 8$ and $2000$ at
$g = 16, 32$, recomputes the estimator in double precision and ran in up to eight single-threaded
processes; the forest study ran in eight
single-threaded processes and the network study on the laptop's GPU. All results were computed on a
single commodity laptop, without cluster or cloud resources; cost is quoted in evaluations rather than seconds
throughout, because wall-clock times on a machine shared with other work do not reproduce.
The computations use JAX \parencite{jax2018github}, NumPy \parencite{harris2020}, SciPy
\parencite{virtanen2020}, scikit-learn \parencite{pedregosa2011}, Maxima \parencite{maxima}, Rocq
\parencite{rocq}, PARI/GP \parencite{pari}, polymake \parencite{polymake} and Normaliz
\parencite{normaliz}; the karate club network \parencite{zachary1977} enters as its published edge list.

\paragraph{Companion open-source repositories.} Beyond the self-contained arXiv ancillary archive,
the library implementations, benchmark harness, formal developments and downstream geo-panel
tooling are maintained publicly under the Apache-2.0 licence at
\url{https://github.com/causaldyn}:
\begin{itemize}
  \item \emph{Core library and formal proofs} (\texttt{causal-hybrid-control}; Zenodo DOI
    \href{https://doi.org/10.5281/zenodo.21737789}{\texttt{10.5281/zenodo.21737789}}): hosts the
    cross-fitted network panel estimator (\texttt{network\_causal}), the fold-design solver, Ky Fan
    certificates and exact scalar/matrix ratio moments (\texttt{regret}), alongside the Maxima
    derivations and Rocq proofs.\\
    GitHub: \url{https://github.com/causaldyn/causal-hybrid-control}\\
    PyPI: \url{https://pypi.org/project/causal-hybrid-control/}
  \item \emph{Benchmark suite} (\texttt{causaldyn-bench}; Zenodo DOI
    \href{https://doi.org/10.5281/zenodo.22139814}{\texttt{10.5281/zenodo.22139814}}): includes
    Track~N (\texttt{fold\_design}) and the \texttt{just paper-2} pipeline reproducing the five-arm
    practitioner comparison, topology forecasts, cluster-count sweep and quadrature checks on
    paired draws.\\
    GitHub: \url{https://github.com/causaldyn/causaldyn-bench}
  \item \emph{Downstream geo-panel engine} (\texttt{mixdyn}; Zenodo DOI
    \href{https://doi.org/10.5281/zenodo.24425629}{\texttt{10.5281/zenodo.24425629}}): a Python
    and JAX media-mix modelling engine built on \texttt{causal-hybrid-control}, covering
    geo-hierarchical panels and cross-geo spillover settings that motivate small-cluster fold
    design.\\
    GitHub: \url{https://github.com/causaldyn/mixdyn}\\
    PyPI: \url{https://pypi.org/project/mixdyn/}
\end{itemize}

\section{Inference under designed folds}\label{app:inference}

\paragraph{Design.} The panel and estimator of \S\ref{sec:empirics} at $g = 2, 4, 8$ clusters and
$\varphi \in \{0.3, 0.6, 0.9\}$, $10\,000$ panels per cell, panel $d$ drawn from seed $d$ as in the
archive (the first $1000$ at $g = 2$ and $400$ at $g = 8$ are those of Table~\ref{tab:ranking}), and
at $\varphi = 0.9$ also $g = 16$ and $32$, $2000$ panels each. Each
panel is fitted under all $35$ classes of splits and three random designs drawn afresh per panel
from a seed independent of the panel's: a random split (a uniformly random balanced bisection of
the cycle, the same in every cluster), the as-independent split of \textcite{balkus2026} (a uniformly
random balanced bisection of all $gm$ units) and cluster-random ($g/2$ whole clusters per fold). The
designed split is the argmin of $V_{P}$ at the true inputs over the $35$ classes, averaged over
feature draws independent of the evaluation panels, as in \S\ref{sec:empirics} (at $g = 16, 32$
over the evaluation panels' own features, which carry no outcomes); it is parity for both effects
in all eleven cells. Contiguous blocks are six neighbours per fold in every cluster.

\paragraph{Standard errors.} Each gives $\hat\theta \pm c\,\mathrm{se}$ with $c = 1.96$, or the
$t_{g-1}$ quantile for CR1: the Monte Carlo standard deviation (oracle); the conditional variance
of Lemma~\ref{lem:valid} at the true $C$, and at $C$ estimated on the same panel by matching the
moments of its residuals (the procedure of \S\ref{sec:empirics}'s estimated inputs; $1000$ panels at
$g = 2$, $400$ at $g = 4, 8$); a space-time HAC of the influence scores
$(\tilde D^{\top}\tilde D)^{-1}\tilde D_{i}\hat e_{i}$ of the rows $i$, $\tilde D_{i}$ a row's
residualised regressors and $\hat e_{i}$ its residual, in the manner of \textcite{kojevnikov2021}, with
Bartlett weights $1 - d/5$ in cycle distance $d \le 4$ (two exposure shells reach distance $4$ through
the noise and the exposure, so the scores are dependent up to distance $4$), Bartlett weights in time
lag with the AR(1) plug-in bandwidth of \textcite{andrews1991}, and no weight across clusters; and CR1,
$\frac{g}{g-1}\frac{N-1}{N-2}\sum_{c}s_{c}^{2}$ with $N$ rows, over the cluster sums $s_{c}$ of the
scores, which the normal equations centre ($|\sum_{c}s_{c}| \le 10^{-13}\max_{c}|s_{c}|$), with
$t_{g-1}$ quantiles \parencite{bester2011}.

\paragraph{Results.} Tables~\ref{tab:inference} and~\ref{tab:inference-strong} give $\varphi = 0.6$
and $0.9$; the ranges below are over all three values of $\varphi$. The oracle interval covers $94.1$
to $95.3\%$ in every cell, so the observed coverage and mean errors are consistent with the normal
approximation at every split (though central-interval coverage alone does not test the full distribution): the largest empirical unconditional mean error is $2.4$ Monte Carlo standard errors, and direct
per-panel evaluation of Lemma~\ref{lem:valid}'s conditional bias vector
$b_{\Fp} = (\tilde D^{\top}\tilde D)^{-1}\tilde D^{\top}(I - P_{\Fp})h$ (with $h = 2z + 0.5\zeta$ and
$\tilde D$ stacking both residualised regressors) gives
$\E[b_{\Fp,j}^{2}]/\mathrm{MSE}_{j} \le 0.073\%$ across all cells and five evaluated designs (maximum
$0.0725\%$ at $\varphi = 0.9$, $g = 2$, random split, direct effect; at most $0.0004\%$ at $g = 16, 32$),
leaving exact conditional Gaussian coverage at $94.99$--$95.00\%$. Lemma~\ref{lem:valid}'s variance covers $94.5$ to $95.5\%$, and its mean is
$0.97$ to $1.03$ of the Monte Carlo variance, at $g \le 8$ ($94.25$ to $95.7\%$ and $0.95$ to $1.04$ at $g = 16, 32$); the designed split's coverage differs from the random
split's by $-0.38$ to $+0.41$ points (paired standard errors about $0.2$), and its interval is $0.75$
to $0.995$ of the random split's length. With $C$ estimated on the same panel the coverage is $93.4$
to $98.8\%$ (Monte Carlo standard error up to $1.2$ points), conservative for the direct effect, whose
estimated variance is $1.00$ to $1.42$ times the Monte Carlo variance; the designed split's interval
is then $0.81$ to $0.995$ of the random split's. $V_{P}$, which replaces $\tilde D^{\top}\tilde D$ by
its model expectation, is $0.86$ to $1.28$ times the Monte Carlo variance of the direct effect but
$1.55$ to $2.16$ times the spillover's, whose realised $\tilde D^{\top}\tilde D$ exceeds the model's by a
factor $1.25$ to $1.55$: it ranks designs, and Lemma~\ref{lem:valid}'s variance is the one to report.
The HAC and CR1 undercover under every split in almost every cell (the HAC's direct-effect coverage
is within two standard errors of $95\%$ at $\varphi = 0.3$, $g = 8$ under four of the five splits, cluster-random's being $94.15\%$), worst for the spatially smooth exposure: their mean
variance is $0.13$ to $1.07$ of the Monte Carlo variance. Three causes add up. The nuisance fit of one
fold pools every cluster, so pairs of rows in different clusters carry $8$ to $35\%$ of
Lemma~\ref{lem:valid}'s variance, which neither a within-cluster kernel nor cluster sums can see; the
Bartlett weights discount the within-cluster part (at time bandwidth $2$ the kernel recovers $15$ to
$61\%$ of the spillover's and $37$ to $93\%$ of the direct effect's); and with few clusters and
$16$ periods both estimators are noisy \parencite{kiefer2005}. The first two are biases that more
clusters remove slowly or not at all: at $\varphi = 0.9$ and $g = 32$ cross-cluster pairs still carry
$6.5$ to $18\%$ of the direct effect's variance (exact on $4$ panels), and CR1 covers the direct
effect $91.6$ to $93.5\%$ ($2000$ panels); the kernel recovers $21$ to $23\%$ of the spillover's at
time bandwidth $2$ ($15$ to $23\%$ at $g = 2$), so the HAC covers the spillover $76$ to $80\%$. The
HAC's direct-effect coverage improves with $g$ (at $\varphi = 0.9$: $74$ to $85\%$ at $g = 2$, $88$
to $93\%$ at $g = 8$, $93.5$ to $95.5\%$ at $g = 32$); CR1's does not ($90$ to $94\%$ at every $g$).
Neither is a property of the design: the designed split's HAC and CR1 coverage is never more than two
standard errors below the random split's, and up to $6.5$ points above it.

\paragraph{The design effect against $g$.} Table~\ref{tab:gscan} gives the designed split's MSE over
the expected random split at $g = 2, 4, 8$. The gain shrinks monotonically in $g$ in every cell, more
slowly than the fold-mean identity of Theorem~\ref{thm:ceiling} predicts (from $g = 2$ to $8$ it
keeps $0.33$ to $0.64$ of itself, fold means $0.29$ to $0.32$), and $V_{P}$ follows it: it is within
$0.041$ of the measured ratio in all $18$ cells, overstating the reduction in $17$, and ranks the $35$
classes with $\rho_{w} = 0.73$ to $0.99$; on the $400$ panels of Table~\ref{tab:ranking} at $g = 8$,
$\varphi = 0.6$, the measured spillover rankings of two random halves have $\rho_{w} = -0.32$, so its
$\rho_{w} = 0.19$ there is Monte Carlo noise. Contiguous blocks are the costliest class or nearly (rank
$32$ to $35$ of $35$); the as-independent split is never better than the random split and up to $10\%$
worse; cluster-random is $10$ to $125\%$ worse. At $\varphi = 0.9$ the decline continues beyond
$g = 8$ ($2000$ panels per $g$): at $g = 16$ and $32$ the designed split gains $19$ and $12\%$ on the
direct effect and $2.9$ and $1.6\%$ on the spillover, where $V_{P}$ predicts $20$, $12$, $3.6$ and
$1.9\%$ and fold means $4.7$ and $2.4\%$; per doubling of $g$ beyond $8$ the spillover keeps about
half of its gain, as fold means do, and the direct effect about two thirds. Cluster-random is still
$5$ to $42\%$ worse than the random split there.

\paragraph{Outcome-adaptive selection.} When the inputs are estimated on the panel that is then
split, and the split is the per-panel argmin of the plug-in at those inputs (\S\ref{sec:empirics},
$g = 2$, $1000$ panels), the interval with Lemma~\ref{lem:valid}'s variance covers $95.0$ to $95.4\%$,
with the estimated $C$ $94.1$ to $97.1\%$, and every interval's coverage is within $0.9$ points of
parity's on the same panels: in this setting the adaptive choice does not distort coverage, which
Proposition~\ref{prop:inference} does not guarantee.

\begin{table}[htbp]
  \caption{Inference under each split at $\varphi = 0.6$, direct / spillover effect: MSE over
    the expected random split; coverage (\%) of nominal 95\% intervals with the conditional variance
    of Lemma~\ref{lem:valid} at the true noise covariance and at the covariance estimated on the panel
    by moment matching (model-based), with CR1 and $t_{g-1}$ quantiles, and with a space-time HAC
    (Bartlett weights in cycle distance, bandwidth $4$, and in time, Andrews' plug-in bandwidth;
    zero across clusters); and the model-based interval's mean length over the random split's.
    $10\,000$ paired panels per $g$, $1000$ at $g = 2$ and $400$ at $g = 4, 8$ for the model-based
    interval; Monte Carlo standard error of a coverage at most $0.5$ points (model-based $1.2$).}
  \label{tab:inference}
  \centering
  \small
  \begin{tabular}{rlllllll}
    \toprule
    $g$ & split & MSE & Lemma~\ref{lem:valid} & model-based & CR1 & HAC & length \\
    \midrule
    2 & designed & 0.83 / 0.94 & 95.0 / 95.1 & 96.2 / 94.9 & 94.3 / 94.1 & 90.5 / 78.4 & 0.92 / 0.97 \\
     & random & 1.00 / 1.00 & 95.0 / 94.8 & 96.5 / 94.1 & 94.3 / 93.9 & 88.5 / 77.7 & 1.00 / 1.00 \\
     & contiguous & 1.24 / 1.25 & 94.9 / 94.5 & 95.3 / 94.0 & 94.1 / 93.8 & 87.0 / 73.7 & 1.08 / 1.11 \\
     & as-independent & 1.04 / 1.02 & 95.0 / 94.8 & 96.4 / 94.3 & 93.9 / 94.2 & 88.2 / 76.9 & 1.02 / 1.01 \\
     & cluster-random & 1.59 / 1.89 & 94.8 / 95.1 & 96.2 / 95.4 & 92.9 / 91.3 & 84.3 / 67.1 & 1.20 / 1.33 \\
    \addlinespace
    4 & designed & 0.88 / 0.96 & 95.0 / 94.9 & 95.8 / 94.8 & 93.6 / 94.2 & 92.4 / 81.7 & 0.95 / 0.98 \\
     & random & 1.00 / 1.00 & 94.6 / 94.6 & 94.8 / 94.8 & 92.9 / 93.7 & 90.6 / 81.3 & 1.00 / 1.00 \\
     & contiguous & 1.13 / 1.16 & 94.9 / 94.8 & 95.8 / 94.8 & 93.1 / 93.1 & 90.2 / 78.9 & 1.06 / 1.07 \\
     & as-independent & 1.01 / 1.02 & 95.1 / 94.8 & 95.0 / 94.2 & 93.3 / 93.8 & 91.1 / 81.1 & 1.02 / 1.01 \\
     & cluster-random & 1.35 / 1.59 & 94.7 / 95.2 & 95.5 / 96.2 & 92.4 / 90.7 & 88.4 / 74.0 & 1.12 / 1.23 \\
    \addlinespace
    8 & designed & 0.93 / 0.98 & 95.3 / 94.8 & 95.2 / 95.8 & 94.1 / 93.5 & 94.1 / 83.2 & 0.97 / 0.99 \\
     & random & 0.99 / 1.00 & 95.3 / 94.8 & 95.5 / 95.2 & 93.9 / 93.5 & 93.4 / 82.9 & 1.00 / 1.00 \\
     & contiguous & 1.07 / 1.08 & 95.3 / 94.9 & 94.0 / 95.2 & 93.8 / 92.6 & 92.9 / 81.7 & 1.04 / 1.04 \\
     & as-independent & 1.01 / 1.01 & 95.4 / 94.7 & 96.0 / 95.2 & 93.7 / 93.1 & 93.1 / 83.0 & 1.01 / 1.01 \\
     & cluster-random & 1.18 / 1.35 & 95.2 / 94.9 & 96.2 / 95.8 & 93.3 / 91.2 & 92.1 / 78.7 & 1.08 / 1.15 \\
    \bottomrule
  \end{tabular}
\end{table}

\begin{table}[htbp]
  \caption{The design effect against the number $g$ of clusters: MSE of the designed split (parity)
    over the expected random split with a 95\% paired bootstrap interval, the prediction of
    $V_{P}$ and its weighted rank correlation $\rho_{w}$ with the MSE over the 35 classes, on
    $10\,000$ paired panels per cell; and the prediction of Theorem~\ref{thm:ceiling}\,(i) for
    fold means with the regressor's serial covariance $T$, the same for both effects.}
  \label{tab:gscan}
  \centering
  \small
  \setlength{\tabcolsep}{3.5pt}
  \begin{tabular}{rllrrlrrlrr}
    \toprule
    & & \multicolumn{3}{c}{$g = 2$} & \multicolumn{3}{c}{$g = 4$} & \multicolumn{3}{c}{$g = 8$} \\
    \cmidrule(lr){3-5}\cmidrule(lr){6-8}\cmidrule(lr){9-11}
    $\varphi$ & effect & measured [95\% CI] & $V_{P}$ & $\rho_{w}$ & measured [95\% CI] & $V_{P}$ & $\rho_{w}$ & measured [95\% CI] & $V_{P}$ & $\rho_{w}$ \\
    \midrule
    0.3 & direct & 0.946 [0.929, 0.963] & 0.934 & 0.97 & 0.951 [0.937, 0.964] & 0.958 & 0.98 & 0.979 [0.969, 0.989] & 0.975 & 0.89 \\
     & spillover & 0.971 [0.958, 0.983] & 0.963 & 0.94 & 0.985 [0.976, 0.995] & 0.974 & 0.87 & 0.989 [0.981, 0.995] & 0.986 & 0.73 \\
    & fold means & \multicolumn{3}{l}{0.875} & \multicolumn{3}{l}{0.927} & \multicolumn{3}{l}{0.960} \\
    \addlinespace
    0.6 & direct & 0.833 [0.818, 0.848] & 0.792 & 0.97 & 0.880 [0.867, 0.893] & 0.848 & 0.98 & 0.929 [0.918, 0.939] & 0.908 & 0.98 \\
     & spillover & 0.936 [0.925, 0.946] & 0.921 & 0.96 & 0.960 [0.952, 0.968] & 0.942 & 0.99 & 0.978 [0.972, 0.984] & 0.971 & 0.90 \\
    & fold means & \multicolumn{3}{l}{0.708} & \multicolumn{3}{l}{0.835} & \multicolumn{3}{l}{0.912} \\
    \addlinespace
    0.9 & direct & 0.560 [0.545, 0.575] & 0.525 & 0.99 & 0.631 [0.616, 0.645] & 0.591 & 0.99 & 0.717 [0.703, 0.730] & 0.703 & 0.99 \\
     & spillover & 0.834 [0.825, 0.843] & 0.822 & 0.98 & 0.892 [0.884, 0.901] & 0.881 & 0.98 & 0.934 [0.928, 0.941] & 0.932 & 0.95 \\
    & fold means & \multicolumn{3}{l}{0.688} & \multicolumn{3}{l}{0.827} & \multicolumn{3}{l}{0.908} \\
    \bottomrule
  \end{tabular}
\end{table}

\end{document}